# Title

Model-free in situ discovery of limit cycles in high-dimensional spaces for frequency comb design

## Authors

Arunn Suntharalingam[1], Zheming Li[1], Krishna Joshi[1], Lucas J. Fernández-Alcázar[1,2,3], Zin Lin[4], Tsampikos Kottos[1, *]

[1]Wave Transport in Complex Systems Lab, Department of Physics, Wesleyan University, Middletown, CT 06459, United States

[2]Institute for Modeling and Innovative Technology, IMIT (CONICET - UNNE), W3404AAS, Corrientes, Argentina

[3]Physics Department, Natural and Exact Science Faculty, Northeastern University of Argentina, W3404AAS, Corrientes, Argentina

[4]Bradley Department of Electrical and Computer Engineering, Virginia Tech, Blacksburg, VA 24061, United States

[*]Corresponding Author: Tsampikos Kottos (tkottos@wesleyan.edu)

## Abstract

Frequency combs are spectral fingerprints of periodic dynamics, consisting of coherent, equally spaced lines that underpin applications in communications, radar, sensing and clocks. Existing approaches typically shape comb spectra through *a priori* device engineering, including nonlinear elements, resonators, modulation or dispersion control. Here, we depart from these routes by casting comb programming as *in-situ* tailoring of nonlinear attractors emerging in dynamical systems. The hardware realizes high-dimensional phase-space dynamics, while a Bayesian optimizer uses measured comb spectra to navigate the high-dimensional control space towards limit-cycle states with targeted comb envelopes. We demonstrate this approach using reconfigurable nonlinear self-oscillating RF metamolecules, realizing exponential, flat, W- and U-shaped comb envelopes with the same hardware. Noise analysis based on Allan deviation and comb-spacing statistics, together with time-domain coherence analysis, demonstrates stable limit-cycle states and strong mutual phase coherence among the harmonic comb teeth. Our scheme provides a model-free route to programmable comb generation in active nonlinear networks and highlights a general, scalable design principle across electronic, photonic, and phononic platforms.

## Introduction

Frequency combs are phase-coherent spectra composed of discrete lines separated by a well-defined frequency spacing [1][2][3]. Their spectral structure provides a frequency ruler, while the comb envelope encodes how energy is distributed among the generated lines. The ability to generate and control such spectra is important across a broad range of physical platforms [4][5][6][7]. In the RF and microwave domain, for example, frequency combs provide coherent multi-tone sources for communications, radar, sensing, waveform generation, timing and microwave signal processing [5][8][9][10][11][12]. In optics and photonics, they underpin precision metrology, optical clocks, spectroscopy, ranging, communications and integrated frequency synthesis [4][8][13][14][15][16]. Related concepts have also emerged in acoustic, phononic and elastomechanical systems, where nonlinear vibrations and wave dynamics generate equally spaced spectral components for sensing, spectroscopy and signal processing [6][7].

Within electronics, a natural route to RF and microwave comb generation is offered by resonant circuits based on resistive, inductive and capacitive elements [5][10][17][18]. When combined with active gain, loss and nonlinear components, such circuits can become self-oscillating dynamical systems whose periodic states can generate harmonic comb spectra directly in the electrical domain. These native circuit implementations are attractive because they are compact, reconfigurable and compatible with RF front-end architectures, avoiding the need to generate an optical comb and subsequently convert it into the microwave domain.

Existing comb-generation strategies usually rely on engineering a specific physical mechanism into the generator. Optical platforms exploit, for example, mode locking, Kerr nonlinearities or dispersion control [13][14][15][19][20]; RF and microwave implementations use nonlinear electronic components, modulation schemes, frequency multiplication or coupled resonant circuits [5][8][10][11][12][17][18]; and mechanical platforms use nonlinear modal coupling, parametric driving or internal resonances [6][7]. Although powerful, these approaches typically connect the attainable comb spectrum to a predefined device architecture and often require accurate models or platform-specific design rules.

This constraint becomes increasingly restrictive in active nonlinear RF circuits, where many coupled degrees of freedom, gain/loss channels and reconfigurable elements create a high-dimensional phase space with multiple possible attractor states. This viewpoint exposes a more general physical question: whether frequency-comb spectra can be designed by controlling the attractor landscape of a nonlinear dynamical system, rather than by prescribing the microscopic mechanism that generates the comb. In this formulation, the comb envelope becomes a measurable signature of a limit-cycle attractor, and programmable comb synthesis becomes a problem of selecting and tailoring stable periodic nonlinear states in a high-dimensional phase space.

Here we introduce an *in-situ*, *model-free* scheme for comb-programming that relies on tailoring nonlinear limit-cycle attractors in active RF hardware. Rather than specifying or solving equations of motion, the circuit itself realizes high-dimensional phase-space dynamics, while a Bayesian optimization uses the measured comb spectrum to navigate a high-dimensional control space toward limit-cycle states whose spectra match target envelopes. We demonstrate a family of spectral envelopes – including a W-shaped, exponential-decay, flat and U-shaped profile. A noise analysis of the targeted limit-cycle combs shows that they are spectrally and temporally stable, while the comb harmonics reveal a strong phase coherence under experimental noise.

By replacing a priori device-level engineering with model-free navigation of the nonlinear attractor landscape, our approach recasts frequency-comb synthesis as an *in-situ* inverse-design problem in nonlinear dynamics, using the attractors of reconfigurable self-oscillating networks as programmable spectral resources for self-calibrating, task-adaptive operation guided directly by measured physical performance. Because this framework relies neither on a specific circuit model nor on a particular comb-generation mechanism, it is, in principle, transferable to other frequency ranges and nonlinear wave platforms.

## Results

### *Protocol for targeted selection of limit-cycles in high-dimensional control space and its digital twin implementation*

Driven-dissipative, high-dimensional nonlinear dynamical systems can support a rich variety of qualitatively distinct attractor states [21]. Depending on the system parameters and initial conditions, phase-space trajectories may converge to a stable fixed point (see Fig. 1(a) left) or approach an isolated stable periodic orbit known as a limit cycle (Fig. 1(a) middle). They can also evolve quasi-periodically on an invariant torus associated with two or more incommensurate frequencies or settle onto a strange attractor (Fig. 1(a) right), where trajectories remain bounded yet evolve aperiodically and exhibit sensitive dependence on initial conditions. Each of these phase space attractors in Fig. 1(a) leaves distinct signatures in the frequency domain. While a fixed-point corresponds, after transients, to a zero-oscillation state in which the system variables converge to time-independent values, a chaotic attractor generates a dense set of broadened and overlapping spectral components, producing an effectively continuous spectrum. By contrast, a (non-sinusoidal) limit cycle represents sustained periodic motion, described by a discrete spectrum composed of a fundamental frequency set by the orbital period and its harmonics. As such, it is the most natural dynamical attractor suitable for frequency comb generation as it produces evenly spaced spectral peaks. The comb envelope and phase coherence of the comb teeth are set by the distribution of Fourier amplitudes of the periodic orbit and their relative phases, respectively, with the power in each comb tooth being proportional to the squared magnitude of the corresponding harmonic coefficient. The central physical idea is to use the comb spectrum as a measurable fingerprint of a limit-cycle attractor. Comb-envelope design then becomes the *in-situ* selection and control of stable periodic states in a high-dimensional dissipative phase space: the hardware realizes its nonlinear attractors, while Bayesian optimization navigates the control landscape using the measured spectrum, without requiring an offline model of the circuit dynamics.

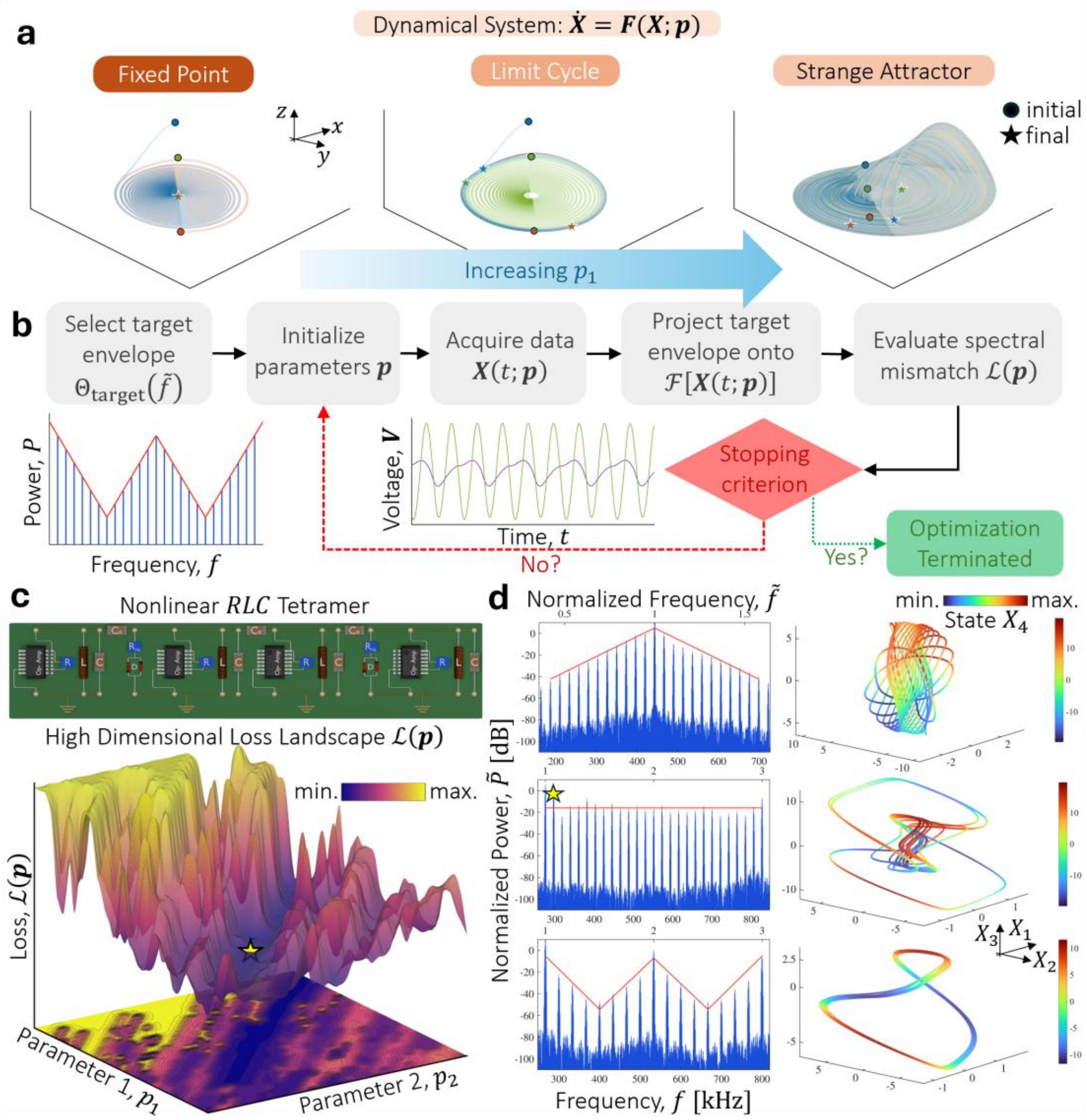

**Figure 1: Frequency comb shaping as nonlinear attractor selection**. **a** Illustrative Rössler system phase space trajectories demonstrating how a single control parameter $p_1$ shifts the nonlinear dynamical system to distinct phase space geometries: fixed-point, limit cycle and strange attractor (left to right). Initial and final states are marked by circles and stars, respectively. **b** Optimization protocol. A target spectral envelope $\Theta_{\text{target}}(\boldsymbol{p})$ is selected, parameters $\boldsymbol{p}$ are initialized, the time-domain response $\boldsymbol{X}(t; \boldsymbol{p})$ is acquired, and its Fourier transform $\mathcal{F}[\boldsymbol{X}(t; \boldsymbol{p})]$ is utilized to obtain the power spectrum, which is then compared with the target envelope via the spectral mismatch loss function $\mathcal{L}(\boldsymbol{p})$. The process is repeated until the stopping criterion is reached. **c** Top: a schematic of a reconfigurable coupled nonlinear $RLC$ tetramer with tunable parameters $\boldsymbol{p}$. All resonators contain gain, while every other resonator contains an additional nonlinear loss element. Bottom: a representative two-parameter slice of the high-dimensional spectral mismatch loss landscape $\mathcal{L}(\boldsymbol{p})$, illustrating the rugged, multi-valleyed response of the coupled nonlinear circuit. The yellow star denotes a local minimum. **d** Three optimized frequency spectra (left) and their corresponding limit cycle phase space geometries (right), obtained numerically. The rows correspond to exponential, flat, and W-shaped envelopes (red solid lines). The flat comb (yellow star) corresponds to the local minimum indicated in **c**.

We implement this principle in a lumped-element RF network composed of $N$ (capacitively) coupled $RLC$ resonant elements connected in parallel, and incorporating nonlinear loss and gain elements (see Methods and Supplementary Notes 1-3). The gain and loss strengths, inter-resonator coupling coefficients, and resonant frequencies collectively define a high-dimensional control space, represented by the parameter vector $\boldsymbol{p}$, that is reconfigured *in-situ* to realize targeted limit-cycle states. For a given control vector $\boldsymbol{p}$, the hardware directly realizes the nonlinear network dynamics $\dot{\boldsymbol{X}}(t;\boldsymbol{p}) = \boldsymbol{F}(\boldsymbol{X}(t;\boldsymbol{p});\boldsymbol{p})$, providing direct access to the evolving $2N$-dimensional state-vector $\boldsymbol{X}(t;\boldsymbol{p}) = [\boldsymbol{V}(t;\boldsymbol{p});\boldsymbol{I}_L(t;\boldsymbol{p})] \equiv \left[V_1(t),\cdots,V_N(t);I_{L_1}(t),\cdots,I_{L_N}(t)\right]^T$ where $V_i$ is the voltage across the $i = 1,\ldots,N$ −th in-parallel $RLC$ resonator and $I_{L_i}$ is the current flowing through each resonant inductor. We define a target envelope $\Theta_{\text{target}}(\tilde{f})$ over a certain frequency window $\mathcal{W}_{\text{opt}} = \left[\tilde{f}_{\min},\tilde{f}_{\max}\right]$ to be optimized for. Here, $\tilde{f} = f/f_c$ where $f_c$ corresponds to the *dominant* spectral component, or the carrier frequency, associated with the largest power tooth in each observed power spectrum. The parameter set $\boldsymbol{p}$ is then randomly initialized and the temporal evolution of $\boldsymbol{V}(t;\boldsymbol{p})$ is recorded. We Fourier transform the measured time-domain voltage signal $\boldsymbol{V}(t;\boldsymbol{p})$ after discarding a transient and perform a background filtering within $\mathcal{W}_{\text{opt}}$ to only capture comb peaks $f_{\text{peak}}$ above a power-spectral baseline defined by the specific target envelope. This cleaned power spectrum is then compared with the target spectral envelope to evaluate the loss function $\mathcal{L}(\boldsymbol{p})$ that characterizes the mismatch between the target envelope and the observed spectrum (see Methods). Then, a Bayesian optimization loop uses the evaluated $\mathcal{L}(\boldsymbol{p})$ to develop a continuously improved surrogate model of the complex $\mathcal{L}(\boldsymbol{p})$ landscape based on repeated updates of the loss function $\mathcal{L}(\boldsymbol{p})$ that is evaluated every time the hardware synthesizes a comb based on the measured $\boldsymbol{V}(t;\boldsymbol{p})$. Via this process the system is guided towards increasingly favorable nonlinear states without requiring knowledge of the nonlinear equations governing the circuit. The optimal configuration $\boldsymbol{p}_{\text{opt}}$ is identified as the set for which the autonomous temporal dynamics of the hardware returned the lowest value of the loss function $\mathcal{L}(\boldsymbol{p})$**.** This process is visually represented in Figure 1(b) (see Methods and Supplementary Note 4).

First, we demonstrate the implementation of this protocol using a digital twin of a nonlinear $RLC$ tetramer that realizes autonomous, nonlinear dynamics. The circuit (see Figure 1(c) top) consists of four capacitively coupled $RLC$ resonators, each with gain provided via a negative impedance converter (NIC) and a nonlinear loss element in two units. The parameter vector $\boldsymbol{p}$ consists of the gain magnitudes in each resonator, the strength of the nonlinear losses, the coupling strengths and the four resonant frequencies. The state space of this circuit is eight-dimensional, and the digital twin was implemented using a circuit simulator which evolves the nonlinear circuit state $\boldsymbol{X}(t;\boldsymbol{p})$ utilizing a circuit-level implementation of the physical platform via component specifications (see Supplementary Notes 1-3). The loss landscape $\mathcal{L}(\boldsymbol{p})$ generated by the nonlinear $RLC$ tetramer, is a high-dimensional object by virtue of its thirteen-dimensional parameter space. A two-dimensional slice reveals a rugged, multi-valleyed, multi-peaked and non-convex landscape, see Figure 1(c). This indicates that the mapping from circuit parameters to the spectral envelope is not straightforwardly invertible. Such complex landscape motivates the use of a non-gradient based algorithm to traverse the full parameter space and justifies our choice of a Bayesian optimization in our protocol to guide the exploration of $\boldsymbol{p}$ in between optimization iterations.

The results of the NGSPICE digital twin for the nonlinear $RLC$ tetramer are shown in Figure 1(d) (see also Supplementary Note 5) for three qualitatively distinct target comb envelopes – exponentially decaying, flat and W-shaped (for an $RLC$ dimer see Supplementary Note 6). Since the optimization of the comb envelopes occurs at different frequency windows for each of these cases, the resulting power spectrum (see Fig. 1(d) left) is plotted versus the rescaled frequency. Furthermore, we have normalized the power spectra to the second tallest peak in the spectrum (discounting the dominant frequency component) $\tilde{P} = P/P_{2\mathrm{nd}}$. The exponential envelope was optimized for $\tilde{f} \in [0.4,1.6]$ and it concentrates the spectral weight around the dominant carrier frequency $\tilde{f} = 1$. The flat spectral envelope, meanwhile, redistributes the spectral weight across the frequency window $\tilde{f} \in [1,3]$, targeting a uniform excitation of the comb teeth. Finally, the W-shaped envelope was optimized over $\tilde{f} \in [1,3]$ centered at $\tilde{f} = 2$. This spectral envelope requires an exponential decay from the central frequency towards its turning points, after which features an exponential growth toward the lower and upper edges at $\tilde{f} = 1$ and $\tilde{f} = 3$, respectively.

Having established that the network can synthesize the prescribed comb envelopes, we now examine the nonlinear dynamical states underlying them. We find that each optimized spectral envelope originates from a distinct stable periodic orbit in the network’s high-dimensional state space, see Fig. 1(d) right. We have checked that nearby trajectories eventually converge to the corresponding periodic orbit (see Supplementary Note 7 for the tetramer and Note 8 for the dimer). Thus, the resulting combs arise from *selected non-sinusoidal limit-cycle states* whose higher Fourier harmonics generate the equally spaced spectral lines of the targeted combs.

## *In-situ optimization of frequency combs*

We next implement the optimization protocol *in-situ* for the synthesis of frequency combs with multiple targeted spectral envelopes by reconfiguring the same hardware network to realize distinct limit-cycle states. We have found that the chain of four coupled $RLC$ resonators, provides a rich attractor landscape for realizing the targeted comb spectra.

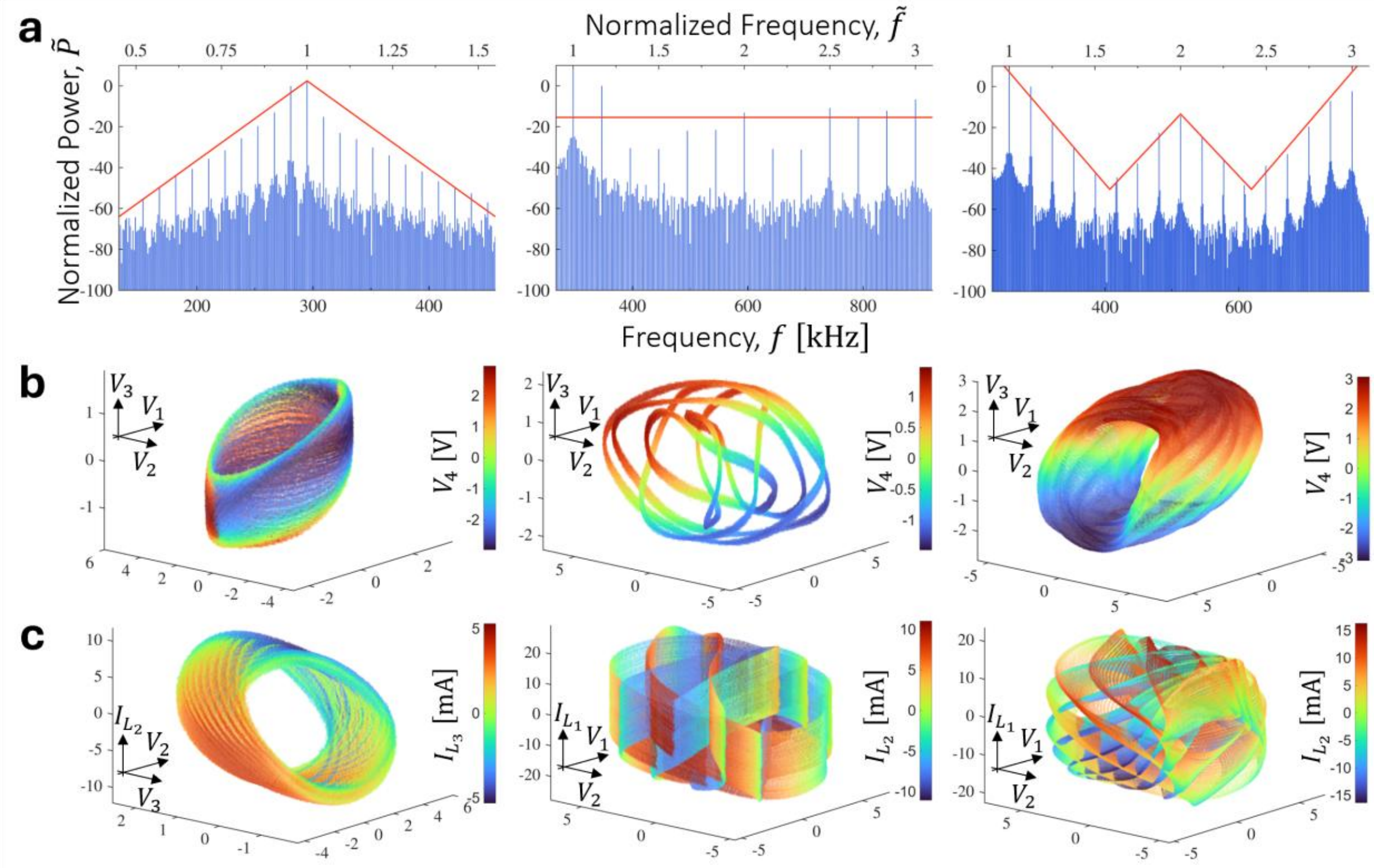

**Figure 2: Experimental frequency combs and phase space projections.** The three columns correspond to three optimized spectral envelopes: exponentially decaying envelope (left), flat envelope (middle) and a W-shaped envelope (right) **a** Experimentally measured power spectra at the output nodes that minimize the spectral mismatch for each target envelope. The lower x-axis shows the frequency $f$ in physical units, while the upper axis shows the normalized frequency $\tilde{f} = f/f_c$ where $f_c$ is the dominant carrier frequency. Power is normalized to the second tallest peak (after the dominant peak) in each spectrum with $\tilde{P} = P/P_{2\mathrm{nd}}$. Red solid lines denote the prescribed target envelopes. The exponential, flat and W-shaped envelopes are obtained from the voltage signal of $RLC$ nodes $i = 3,2,1$, respectively. **b** Voltage-only phase space projections constructed directly from the measured nodal voltages of the nonlinear $RLC$ tetramer, $\boldsymbol{V}(t) = [V_1(t), V_2(t), V_3(t), V_4(t)]^T$. **c** Complementary current-voltage phase space projections incorporating the reconstructed inductor currents $I_{L_n}$, obtained from the constitutive relation $I_{L_i}(t) = L_i^{-1} \int_0^T V_i(t')\, dt'$, where $T$ is the length of the total recorded signal. The phase space projections in **b** and **c** are obtained from the same optimized states shown in **a**. The units of nodal voltages $[V_i]$ and inductor currents $[I_{L_i}]$ are V and mA, respectively.

The tetramer contains tunable resonant frequencies and tunable gain magnitudes via NIC in all four $RLC$ units. Additionally, it features tunable nonlinear loss strengths in $RLC$'s 2 and 4, and tunable coupling strengths between the $RLC$ resonators (see Methods and Supplementary Note 1 for more details). These thirteen distinct parameters enabled the *in-situ* optimization to efficiently explore the high-dimensional parameter space without changing the circuit topology for all three targeted envelopes. In the experiment, only partial access to the full state space was captured via the nodal voltages, $\boldsymbol{V}(t; \boldsymbol{p}) = [V_1(t), \ldots, V_N(t)]^T$ (for $N = 4$) whereas in the NGSPICE simulations (see Supplementary Notes 3, 5-8), the full state vector $\boldsymbol{X}(t;\boldsymbol{p}) = \left[V_1, \ldots, V_N; I_{L_1}, \ldots, I_{L_N}\right]^T$ was accessible.

Figure 2(a) shows the experimentally optimized frequency comb profiles for the same three target envelopes as in Figure 1(d). The exponential envelope was optimized for a target window $\mathcal{W}_{\mathrm{opt}} = [0.5,1.5]$. The flat spectral envelope and the W-shaped envelope were optimized for the range $\mathcal{W}_{\mathrm{opt}} = [1,3]$. All three of these target windows approximately span $1.6$ octaves. For the flat envelope, the spectral content of the power spectrum is within $\tilde{f} \in [1,3]$, yielding a (nearly) uniform frequency comb. The W-shaped envelope required non-trivial spectral engineering as the $\tilde{f} = 1,2,3$ teeth had to be equally excited, whilst suppressing the spectral weight in between them in an exponential fashion. In all cases, the optimization protocol successfully navigated the physical platform to the limit cycle state that matches the targeted spectral profiles $\Theta_{\mathrm{target}}$.

To visualize the nonlinear dynamics, we project the eight-dimensional phase-space trajectories associated with the targeted limit cycles onto selected four-dimensional coordinate subspaces. The experimental phase space projections in Fig. 2(b) utilize the measured voltages $\boldsymbol{V}(t;\boldsymbol{p}) = [V_1(t), V_2(t), V_3(t), V_4(t)]^T$ at the parameter sets $\boldsymbol{p}_{\mathrm{opt}}$, that resulted in the optimal comb envelopes shown in Fig. 2(a). Figure 2(c) provides a complementary view of the eight-dimensional phase space by presenting an alternative projection that involves the inductor currents. Utilizing the fact that the capacitor and the inductor share the same nodal voltage in an in-parallel $RLC$ configuration, and the constitutive relation of an ideal inductor, we evaluate the inductor currents via $L_i^{-1} \int_0^T V_i(t')dt'$ where $T$ is the total length of time of the recorded nodal voltage. Simple inspection of these phase space projections leads to the conclusion that each of the targeted frequency combs shown in Fig. 2(a) corresponds to different limit cycle attractor states of the nonlinear dynamical system (see Supplementary Notes 9-10 for U-shaped and hyperbolic secant squared envelopes, respectively).

### *Noise Analysis: Spectral rigidity, temporal stability and phase coherence*

In the physical implementation, electronic noise, component drift and environmental fluctuations can induce timing jitter, phase diffusion, linewidth broadening and, potentially, deformation or switching of the attractor. This makes the spectral stability, temporal noise and phase coherence analysis of the targeted combs essential.

To quantify the stability of the experimental frequency combs, we analyze two complementary metrics: comb-tooth spacing statistics and Allan deviation. The former quantifies the spectral rigidity of the optimized combs, namely, the reproducibility of their internal spacing structure across repeated acquisitions at the same optimized parameter set $\boldsymbol{p}_{\mathrm{opt}}$ (see Methods). In contrast, the latter characterizes the temporal stability of the comb by quantifying fluctuations of the mean tooth spacings over different averaging times, thereby distinguishing short-term frequency noise from long-term drift.

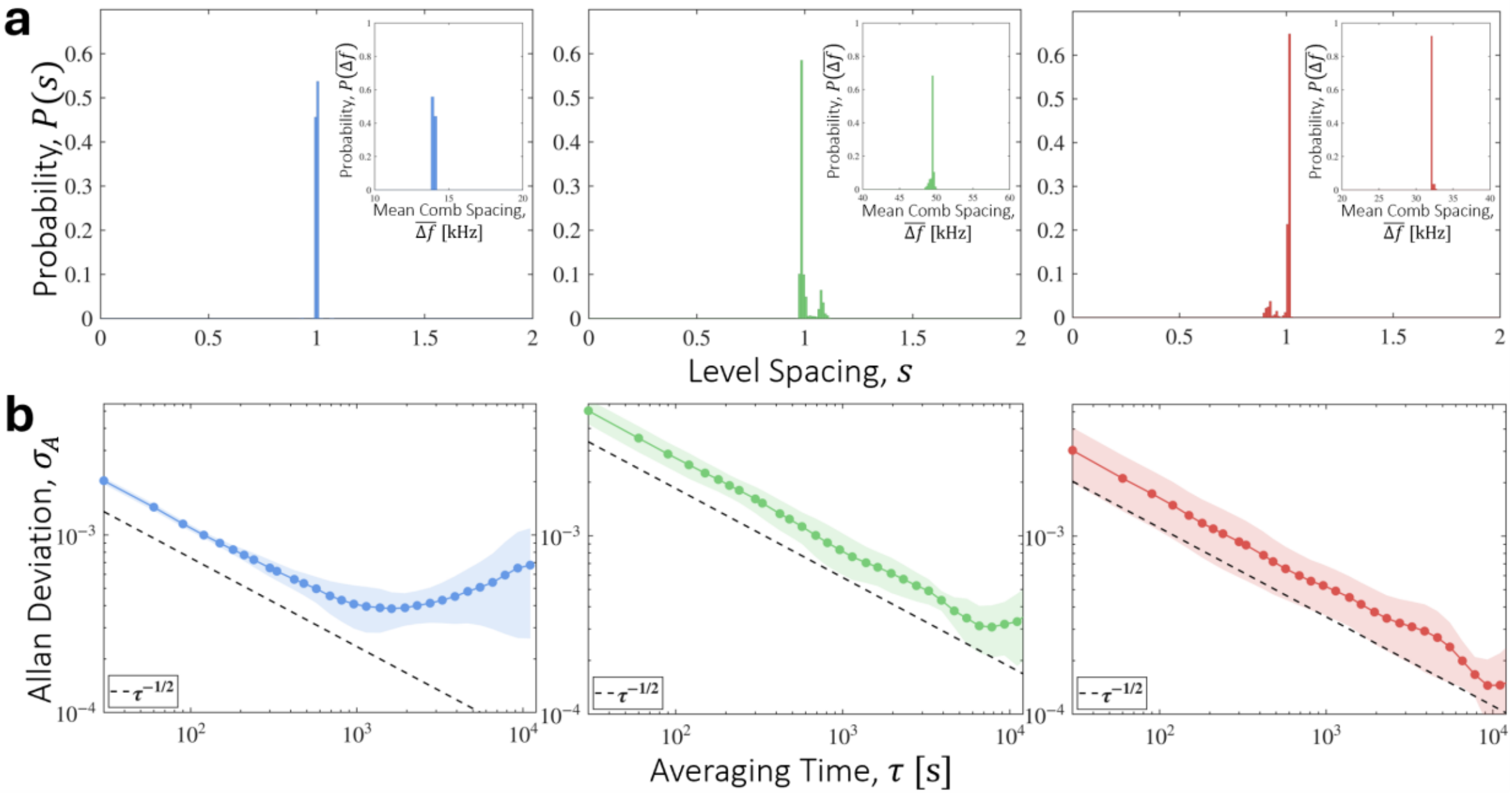

**Figure 3: Level spacing and noise analysis.** The three columns correspond to exponential, flat, and W-shaped envelopes shown in Fig. 2, from left to right. The results for each envelope are acquired from the $RLC$ node $i = 3,2,1$ that are colored by blue, green and red, respectively. **a** Level spacing distribution $P(s)$ of the detected comb spacings obtained from $N_{acq} = 5,000$ repeated acquisitions at the optimized parameter set $\boldsymbol{p}_{opt}$. For each acquisition $r$, there are $N_{peak}^{(r)}$ comb teeth and the adjacent comb spacings $\Delta f_{peak}^{(r,n)} = f_{peak}^{(r,n+1)} - f_{peak}^{(r,n)}$ are normalized by the mean comb spacing $\overline{\Delta f^{(r)}}$, yielding $s = \Delta f_{peak}^{(r,n)} / \overline{\Delta f^{(r)}}$. Inset shows the corresponding distribution of the mean comb spacing $P(\overline{\Delta f})$ across repeated acquisitions $N_{acq}$. **b** Fractional Allan deviation $\sigma_A(\tau)$ of the mean comb spacing reported versus the averaging time $\tau$. It is calculated from the same acquisition ensemble $N_{acq}$, partitioned into $N_b = 5$ sequential measurement batches of $N_q = 1,000$ acquisitions. The black dashed line indicates a $\tau^{-1/2}$ reference scaling (representative of white frequency noise) and the shaded region (in blue, green and red, respectively) indicates a $\pm 1$ standard deviation across all five batches $N_b$.

Figure 3(a) shows the comb-tooth spacing distributions obtained from $N_{\text{acq}} = 5,000$ sequential acquisitions of frequency combs synthesized at fixed control parameters $\boldsymbol{p}_{\text{opt}}$. The spacings $\Delta f_{\text{peak}}^{(r,n)} = f_{\text{peak}}^{(r,n+1)} - f_{\text{peak}}^{(r,n)}$ for each acquisition $r \in \{1, \cdots, N_{\text{acq}}\}$ are normalized by the mean comb spacing of the $r$-th acquisition $\overline{\Delta f^{(r)}}$. A delta-like spacing distribution $\mathcal{P}\left(s = \Delta f_{\text{peak}} / \overline{\Delta f}\right) = \delta(s - 1)$, indicates that the hardware synthesizes combs with robust internal harmonic structure across repeated acquisitions. A quantitative measure of the departure from the ideal equidistant spacing due to experimental noise is provided by the standard deviation $\sigma_s = \sqrt{\langle (s - 1)^2 \rangle}$ of the measured distribution $\mathcal{P}(s)$. All three target spectral envelopes show delta-like tooth spacing distributions that are dominated by a peak near $s = 1$, see Fig. 3(a). Specifically, the exponentially decaying envelope exhibits the narrowest distribution, while the flat and W-shaped envelopes feature a small side lobe around their central peak at $s = 1$. Their corresponding root-mean-square spacing fluctuations are $\sigma_s = 0.005, 0.034$ and $0.029$, respectively. The inset of Fig. 3(a) quantifies the acquisitional fluctuations of the mean comb spacing $\overline{\Delta f}$ over $N_{\mathrm{acq}}$. Across all three envelopes, the distribution of the mean comb spacing $P(\overline{\Delta f})$ are also delta-like. The standard deviation of the mean spacing $\sigma_{\overline{\Delta f}} = \sqrt{\left\langle \left( \overline{\Delta f^{(r)}} - \langle \overline{\Delta f} \rangle_r \right)^2 \right\rangle_r}$ for the three envelopes are found to be $\sigma_{\overline{\Delta f}} = 0.031, 0.252$ and $0.101$ kHz, respectively, demonstrating an exceptionally robust spacing structure.

Figure 3(b) shows the Allan deviation $\sigma_A(\tau)$ of the mean-tooth spacing for each optimized frequency envelope, obtained at the parameter set $\boldsymbol{p}_{\mathrm{opt}}$. The Allan deviation analysis [22][23] utilizes the same $N_{\mathrm{acq}} = 5{,}000$ sequential acquisitions. To check for temporal stability within $N_{\mathrm{acq}}$, we partition it into $N_b = 5$ batches of $N_{\mathrm{q}} = 1{,}000$ recorded time-domain voltages $\boldsymbol{V}(t; \boldsymbol{p}_{best})$. The duration of each record far exceeds the characteristic limit cycle period $T_{LC} = \Delta f^{-1}$ set by the frequency grid. For the $q$-th acquisition of batch $b$, the mean comb spacing $\overline{\Delta f^{(b,q)}}$ is extracted and then utilized to compute the dimensionless mean fluctuation $A^{(b,q)} = \frac{\overline{\Delta f^{(b,q)}} - \mu_b}{\mu_b}$ where $\mu_b = \frac{1}{N_q} \sum_{q=1}^{N_q} \overline{\Delta f^{(b,q)}}$. The value of $A^{(b,q)}$ is then averaged according to progressively longer intervals $\tau = m\tau_0$ where $m \in \mathbb{Z}^+$ is the averaging factor and $\tau_0 \approx 30$ s corresponds to the acquisition interval. The resulting overlapping Allan deviation (see Eq. (2) in Methods) then quantifies how the fluctuations of the mean comb spacing evolve as a function of averaging time $\tau$.

We have found that for all three optimized envelopes, the mean $\sigma_A(\tau)$ decreases proportional to $\tau^{-1/2}$ in the short averaging time regime. This $\sigma_A(\tau) \propto \tau^{-1/2}$ scaling behavior is representative of white frequency noise, indicating that the short-time fluctuations are dominated by effectively uncorrelated (phase diffusion) frequency noise, whose origin could be related to broadband electronic noise. The physical origin of the observed trend is consistent with an NGSPICE analysis that incorporated only Johnson-Nyquist noise (see Supplementary Notes 11-12). The exponential envelope reaches a minimum in the intermediate averaging time – indicative of bias instability noise – before increasing proportional to $\tau^{1/2}$ in the long averaging time. The saturation of $\sigma_A(\tau)$ for the exponential envelope is consistent with the onset of flicker noise, and the subsequent increase at long averaging times is indicative of correlated noise that could be traced to temperature or bias variations that affect component properties. In contrast, the flat and W-shaped envelopes feature a consistent $\tau^{-1/2}$ scaling throughout most of the averaging window, with both having departures from this behavior in the long-time. Comparison between the Allan deviations of the three combs indicates that the exponential envelope has the smallest absolute values in the short-time regime, followed by the W-shaped and flat envelopes, see Fig. 3b. Nevertheless, across all optimized envelopes the values of $\sigma_A(\tau)$ remain in the same order of magnitude.

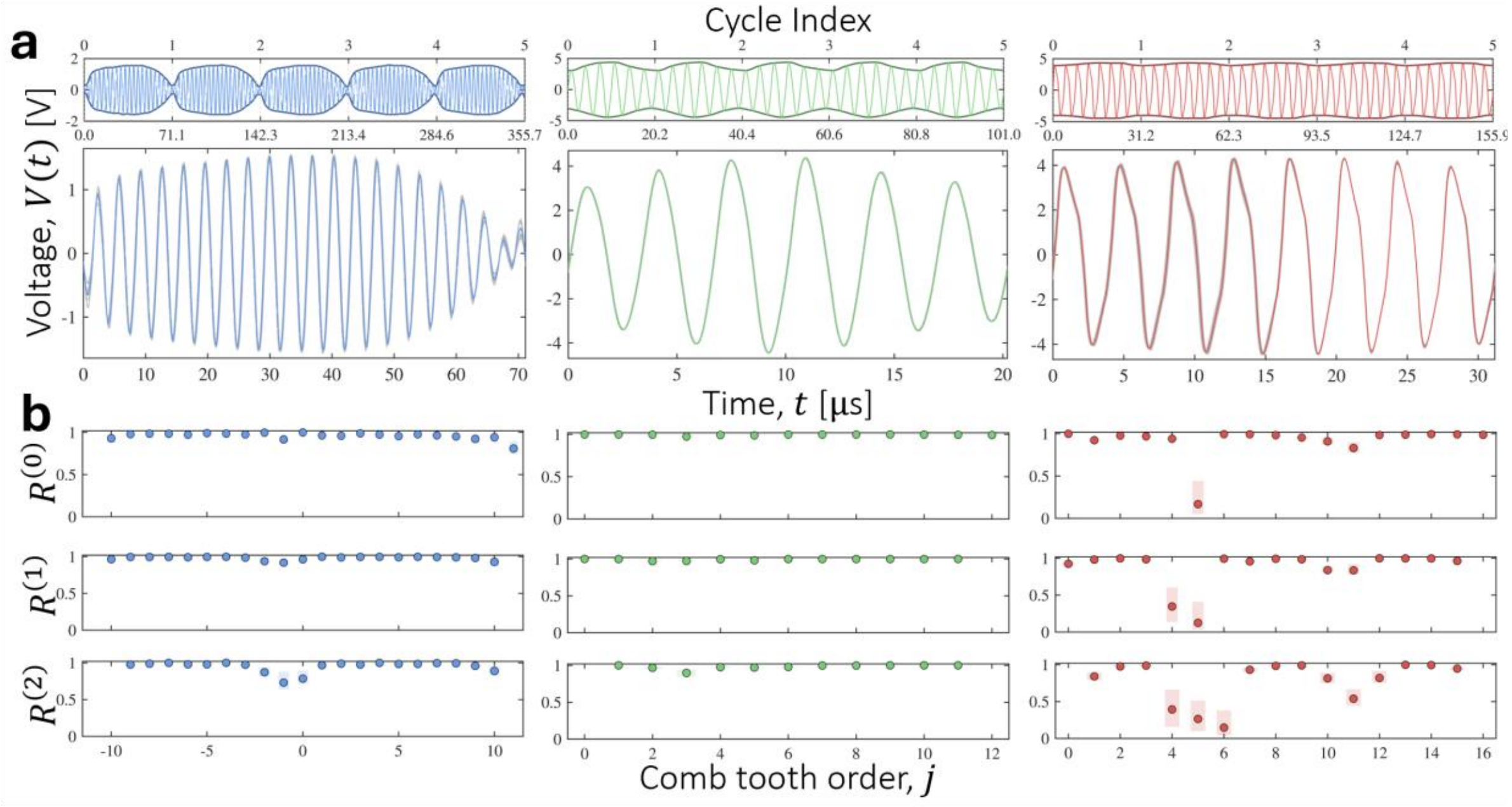

**Figure 4: Time-domain recurrence and mutual phase coherence.** The three columns correspond to the optimized exponential, flat, and W-shaped envelopes shown in Fig. 2, from left to right. The analysis for each envelope is performed on the nodal voltages measured at the $RLC$ node $i = 3,2,1$ that are colored by blue, green and red, respectively. For each optimized state, a limit cycle period $T_{LC}$ (which sets the frequency $f_{LC} = 1/T_{LC}$) is extracted from the recurrence of time-domain voltage signals across all four resonators (see Methods). **a** Top: five consecutive recurrence periods of the measured nodal voltage. The lower axis reports time $t$ in units of $\mu s$ whilst the upper axis reports the corresponding cycle index obtained by normalizing $t$ by the limit cycle period. The dark blue, green and red curves indicate the waveform envelope. Bottom: The full $T = 1\,ms$ measured voltage is partitioned into successive intervals of $T_{LC}$ and folded onto each other. Individual cycles are shown in light gray while their mean is shown in blue, green and red, respectively. **b** Phase coherence order parameters as a function of comb-tooth order $j$ that are averaged across many limit cycle periods. From top to bottom, $R^{(0)}$ describes the cycle-to-cycle reproducibility of each comb tooth’s phase relative to the carrier, $R^{(1)}$ describes the reproducibility of the adjacent comb teeth phase differences, and $R^{(2)}$ describes the reproducibility of the second phase difference across three neighboring comb teeth. Values that approach unity indicate stable phase relationships across limit cycle periods. The shaded blue, green and red represent the 95% confidence intervals. See Methods and Supplementary Note 13 for more details.

The sharply peaked tooth-spacing statistics of the optimized frequency comb demonstrate a robust internal harmonic structure, while the white-noise dominated Allan deviation measurements reveal a temporal robustness of the mean spacing that sets the internal comb grid. Together, these findings support the fact that our *in-situ* optimization protocol identifies stable limit cycle states. In principle, the formation of an *ideal* limit cycle state implies also a phase coherence between its harmonics. Experimental noise, however, can induce diffusion of the common phase without destroying the relative phase coherence, while noise-induced perturbations of the limit cycle waveform can produce bounded fluctuations of the relative harmonic phases resulting in some deterioration of phase coherence.

We examine the mutual phase coherence of the limit-cycle states of Fig. 2(a) by first identifying the limit-cycle period during which the time-domain voltage vector $\boldsymbol{V}(t; \boldsymbol{p}_{\mathrm{opt}})$ repeats. For this purpose, $\boldsymbol{V}(t; \boldsymbol{p}_{\mathrm{opt}})$ is divided into $K$ successive time-segments of duration $T \in \mathcal{T}_{\mathrm{rec}}$, which are then folded onto each other. Inspired by studies on wavefront coherence in scattering media [24][25], we introduce the time-segment reproducibility factor $\eta(T)$ which is used to identify the period $T_{LC}$ of the limit cycle (see Methods and Supplementary Note 13). This quantity compares the mean-squared strength of the waveform obtained by averaging over successive segments with the average mean-squared strength of the individual segments. Features that repeat from segment to segment add coherently in the average, whereas cycle-to-cycle variations tend to cancel. Thus, $\eta(T) \rightarrow 1$ indicates highly reproducible dynamics. A candidate period $T$ that yields the highest degree of waveform overlap $\eta(T)$ is identified as $T_{LC} = \arg\max\limits_{T \in \mathcal{T}_{\mathrm{rec}}} \eta(T)$. Following this procedure we have identified the limit-cycle frequencies $f_{\mathrm{LC}} = T_{\mathrm{LC}}^{-1} = 14.1, 49.5$ and $32.1$ kHz, yielding $\eta = 0.979, 0.999$ and $0.995$, for the exponential, flat and W-shaped envelopes, respectively. The extracted periodicity of the time-signals is visually confirmed in Fig. 4(a). The extracted $f_{\mathrm{LC}}$ values are consistent with the mean comb spacing distribution $P(\overline{\Delta f})$ reported in the inset of Fig. 3(a) (see Supplementary Note 14).

The comb teeth of the optimized envelopes of Fig. 2(a) are described by $f_j = f_c + j\Delta f$ where $j \in \mathbb{Z}$ is the comb tooth order and $f_c$ is the reference frequency. Within each recurrent cycle $k$, we extract the phase of each resolved spectral line $j$ and quantify its cycle-to-cycle phase coherence using three order parameters [26] (see Methods and Supplementary Note 13): $R^{(0)}$ evaluates the reproducibility of the phase of each comb tooth relative to the reference tooth, $R^{(1)}$ measures the reproducibility of relative phase between adjacent comb teeth and, $R^{(2)}$ quantifies the reproducibility of the local phase curvature across three neighboring comb teeth with the second phase difference [27][28]. In all cases, a value approaching unity (zero) indicates highly coherent (incoherent) teeth. Figure 4(b) shows that all three optimized envelopes possess strong phase organization. The median values of the three order parameters are $\left(\tilde{R}^{(0)}, \tilde{R}^{(1)}, \tilde{R}^{(2)}\right) = (0.973, 0.992, 0.979), (0.998, 0.999, 0.998)$ and $(0.98, 0.984, 0.930)$ for the exponential, flat and W-shaped envelopes, respectively, indicating highly coherent combs (see also Supplementary Notes 5-6 for NGSPICE validation). The W-shaped envelope possesses regions of high phase organization in $R^{(0)}$ with noticeable dips below unity for regions in the spectral envelope that corresponds to the dips in spectral power that occur near the turning point of the W-shaped function. This phenomenon can also be observed in the tails (comb teeth furthest away from the reference tooth) of the exponential envelope, and it is associated with the fact that in these domains the envelope profile approaches the noise floor. The applicability of the protocol has also been tested to other comb envelopes such as a U-shaped and hyperbolic secant-squared profiles (see Supplementary Notes 9-10).

# Discussion

We have proposed and demonstrated using RF circuitry, an *in-situ* protocol for programmable comb synthesis through model-free control of limit cycle attractors. While existing schemes mainly tailor a comb spectrum via a predefined device design or an external signal processing [5][19][20][29][30], our *in-situ*, model-free protocol, steers the dynamical system towards limit cycles with a power spectrum profile that matches a prescribed target envelope. The hardware physically realizes candidate nonlinear states, the measured spectrum evaluates their performance, while a Bayesian optimizer assists the exploration of a high-dimensional parameter space towards control settings. These results suggest a shift from comb design as a static hardware-specific problem towards an *in-situ* control of nonlinear attractors. Spacing statistics and Allan deviation measurements of the generated combs confirm their spectral and temporal robustness, consistent with persistent limit-cycle dynamics. Furthermore, a high waveform reproducibility is consistent with mutual phase coherence among the spectral harmonics of the limit cycle oscillation. The proposed method is inherently compatible with higher-dimensional reconfigurable networks, and can be extended beyond RF circuitry to phononics, microwaves and optical frequency combs.

# Methods

## Experimental Circuit Design

The experimental platform used to produce the data seen in Figs. 2-4 consists of a reconfigurable chain of four coupled nonlinear $RLC$ resonators (tetramer). Each resonator consists of an inductor $L_i = 200\ \mu\mathrm{H}$ and a fixed resonant capacitor $C_F^{(i)} = 820\ \mathrm{pF}$ where $i = 1,2,3,4$. Three independently biased pairs of Onsemi MV1403 varactor diodes are connected in parallel to $C_F^{(i)}$ to tune the resonant frequency. One pair of varactor diodes is utilized to couple neighboring $RLC$ resonators. The effective capacitances of the varactor diode pairs are controlled by applied voltages $V_{\mathrm{DAC}}$ from a digital-to-analog converter (DAC). Gain is present in every $RLC$ resonator of the tetramer in the form of a negative impedance converter (NIC) whose positive feedback is tunable by placing an Analog Devices AD5293 digital potentiometer (digipot) between the output and the non-inverting input of the operational amplifier. Nonlinear loss is implemented in resonators $i = 2$ and $i = 4$ of the tetramer by placing a digipot in series to an anti-parallel pair of switching diodes (SMC Diode Solutions BAV99). Altogether, the experimental platform possesses 21 digitally tunable quantities that control 13 effective circuit parameters $\boldsymbol{p}_{\mathrm{exp}} = \left\{\boldsymbol{C}_{VD}^{(i)}; \boldsymbol{C}_{VD}^{(\kappa_{ij})}; \boldsymbol{R}_{\mathrm{G}}^{(i)}, \boldsymbol{R}_{\mathrm{NL}}^{(i=n_{\mathrm{even}})}\right\}$: four tunable resonant frequencies, four tunable gain strengths, three tunable coupling strengths and two tunable nonlinearity strengths. For a more detailed description, see Supplementary Note 1.

## Experimental Data Acquisition

Time series data $\boldsymbol{V}(t_n) = [V_1(t_n), V_2(t_n), V_3(t_n), V_4(t_n)]^T$ where $t_n = ndt$ and $n \in \{0,1,2, \ldots, N_{\text{meas}} - 1\}$, were recorded at every node of the $RLC$ tetramer described in the preceding section using a Tektronix DPO2014B oscilloscope (see Supplementary Fig. S4). Each $RLC$ resonator of the tetramer supports a range of resonant frequencies $f_0^{(i)} \approx 299 - 379\ \text{kHz}$ where $i = 1,2,3,4$. These correspond to a resonant period of $T_0^{(i)} \approx 2.64 - 3.35\ \mu\text{s}$. Due to the nature of the steady-state solutions supported by the circuit, we recorded $N_{\text{meas}} = 125{,}000$ points over an acquisition duration of $T_{\text{meas}} = 1\ \text{ms}$ with a sampling interval of a $dt = 8\ \text{ns}$. This ensured that the recorded signal contained at least $N_{\text{cycle}} = T_0^{(i)}/dt \approx 329 - 419$ sampled points per resonant oscillation period.

## Optimization Protocol for Shaping Frequency Comb Envelopes

To identify the optimal circuit parameters $\boldsymbol{p}$ that yield the target envelope we employ a Bayesian optimization protocol that quantifies spectral mismatch. For each candidate parameter set $\boldsymbol{p}$, the time-domain voltage state $\boldsymbol{V}(t; \boldsymbol{p}) = [V_1(t; \boldsymbol{p}), \ldots, V_N(t; \boldsymbol{p})]^T$ is recorded (for $i = 1, \ldots, N$), transformed into a power spectrum, and reduced to a set of comb peaks before comparison with a target spectral envelope. This optimization pipeline is used for both NGSPICE simulations and experimental measurements.

1. The Fourier transform is applied to the steady-state voltage signal to obtain the power spectrum $P_i(f; \boldsymbol{p}) = |\mathcal{F}[V_i(t; \boldsymbol{p})](f)|^2$ for each resonator $i$ within the network.

2. The dominant spectral component of the raw power spectrum $P_i(f; \boldsymbol{p})$ is identified as $f_{c,i} = \arg\max\limits_{f} P_i(f; \boldsymbol{p})$ in each $RLC$ node $i$. This is utilized to normalize the frequency axis as $\tilde{f} = f/f_{c,i}$ and to define the target window $\mathcal{W}_{\text{opt}} = [a, b]$ where $a, b \in \mathbb{R}^+$. $P_i(f; \boldsymbol{p})$ is filtered to only capture peaks above a spectral baseline determined by the specific target envelope. This cleaned spectrum $P_i^{(\text{clean})}(f; \boldsymbol{p})$ is reduced to the detected comb-peak set $\mathcal{C}_i(\boldsymbol{p}) = \left\{\left(\tilde{f}_{\text{peak}}^{(i,n)} \equiv \widetilde{f_{\text{peak}}^{(i,n)}}, P_{\text{peak}}^{(i,n)}\right)\right\}_{n=1}^{N_{\text{peak}}^{(i)}}$ where $f_{\text{peak}}^{(i,n)}/f_{c,i}$.

3. The parameters $\boldsymbol{\theta}$ of the selected target envelope $\Theta_{\text{target}}$ are fitted to the detected comb peak powers in $\mathcal{C}_i(\boldsymbol{p})$ by least squares. The resulting target powers $P_{\text{target}}^{(i,n)} \equiv \Theta_{\text{target}}(\tilde{f}_{\text{peak}}^{(i,n)}; \boldsymbol{\theta}_i^*)$ are evaluated at the detected comb-tooth frequencies $\tilde{f}_{\text{peak}}^{(i,n)}$. The node-wise loss $\mathcal{L}_i(\boldsymbol{p})$ is defined as the normalized residual

$$\mathcal{L}_i(\boldsymbol{p}) = \frac{\sum_{n=1}^{N_{\text{peak}}^{(i)}} \left[ P_{\text{peak}}^{(i,n)} - P_{\text{target}}^{(i,n)} \right]^2}{\sum_{n=1}^{N_{\text{peak}}^{(i)}} \left[ P_{\text{peak}}^{(i,n)} - \bar{P}_{\text{peak}}^{(i)} \right]^2}, \tag{1}$$

where $\bar{P}_{\text{peak}}^{(i)} = \frac{1}{N_{\text{peak}}^{(i)}} \sum_{n=1}^{N_{\text{peak}}^{(i)}} P_{\text{peak}}^{(i,n)}$.

4. Because no output node is prescribed *a priori*, the scalar loss supplied to the optimizer is the minimum node-wise spectral mismatch $\mathcal{L}(\boldsymbol{p}) = \min\limits_{i=1,\ldots,N} \mathcal{L}_i(\boldsymbol{p})$.

5. Steps 1–4 are repeated for $M$ iterations, and the optimal parameter set is obtained by the smallest observed objective loss $\boldsymbol{p}_{\text{opt}} = \underset{\boldsymbol{p} \in \mathcal{P}_M}{\arg\min}\, \mathcal{L}(\boldsymbol{p})$, where $\mathcal{P}_M$ denotes the $M$ parameter sets evaluated throughout the optimization.

A more detailed description of the optimization protocol is provided in Supplementary Note 4.

## Frequency Spacing Statistics

To quantify the spectral rigidity of the optimized frequency combs, we analyze the adjacent spacings between detected comb teeth over repeated acquisitions at a fixed optimized parameter set $\boldsymbol{p}_{\text{opt}}$. For acquisition $r$, the detected comb teeth $f_{\text{peak}}^{(r,n)}$ are ordered as $f_{\text{peak}}^{(r,1)} < f_{\text{peak}}^{(r,2)} < \cdots < f_{\text{peak}}^{(r,N_{\text{peak}}^{(r)})}$, where $N_{\text{peak}}^{(r)}$ is the total number of detected comb teeth in the $r$-th acquisition, indexed by $n = 1, \ldots, N_{\text{peak}}^{(r)}$. The adjacent comb teeth spacings in acquisition $r$ is defined as $\Delta f_{\text{peak}}^{(r,n)} = f_{\text{peak}}^{(r,n+1)} - f_{\text{peak}}^{(r,n)}$, forming an array of size $N_{\text{peak}}^{(r)} - 1$. The mean comb spacing of the $r$-th acquisition is then calculated via $\overline{\Delta f^{(r)}} = \frac{1}{N_{\text{peak}}^{(r)} - 1} \sum_{n=1}^{N_{\text{peak}}^{(r)} - 1} \Delta f_{\text{peak}}^{(r,n)}$. To characterize the intrinsic spectral rigidity independently of the possible acquisition-to-acquisition variation in the comb teeth spacing, we normalize each adjacent spacing $\Delta f_{\text{peak}}^{(r,n)}$ by the mean spacing $\overline{\Delta f^{(r)}}$. This defines the level spacing for the $n$-th frequency spacing in the $r$-th acquisition as $s^{(r,n)} = \Delta f_{\text{peak}}^{(r,n)} / \, \overline{\Delta f^{(r)}}$. The normalized spacings from all repeated acquisitions $r = 1, \ldots, N_{\text{acq}} = 5{,}000$ are pooled together to construct the empirical level spacing distribution $P(s)$. If the optimized frequency comb is perfectly equidistant, all adjacent comb teeth spacing is equal yielding a value of $s = 1$. This corresponds to delta distribution with $P(s) = \delta(s - 1)$. Deviations from this ideal scenario can thus be characterized by $\sigma_s = \sqrt{\langle (s - 1)^2 \rangle}$ where the average is taken over all normalized spacings $s$ within the distribution. In addition, the distribution of the mean comb spacing $P(\overline{\Delta f})$ is constructed to quantify the fluctuations of the optimized frequency comb spacing across all acquisitions $r$. The acquisition-to-acquisition fluctuations of the mean comb spacing are quantified by the standard deviation $\sigma_{\overline{\Delta f}} = \sqrt{\left\langle \left( \overline{\Delta f^{(r)}} - \langle \overline{\Delta f} \rangle_r \right)^2 \right\rangle_r}$ . The experimental results for the exponential, flat and W-shaped envelopes are reported in Figure 3(a) whilst the results of the NGSPICE simulations are shown in Supplementary Notes 11 and 12 for the tetramer and dimer, respectively.

## Allan Deviation Analysis

To study the temporal stability of the optimized frequency combs, we compute the fractional Allan deviation $\sigma_A$ of the mean frequency comb spacing extracted from repeated acquisitions at the optimized parameter set $\boldsymbol{p}_{\text{opt}}$. The same $N_{\text{acq}} = 5{,}000$ repeated sequential acquisitions used to construct the level spacing and mean comb spacing distributions in Fig. 3(a) is partitioned into $N_b = 5$ sequential measurement batches each containing $N_q = 1{,}000$ acquisitions such that $N_{\text{acq}} = N_b N_q$. The mean comb spacing $\overline{\Delta f^{(b,q)}}$ of the $q$-th spectrum in the $b$-th batch is computed in the same manner as the section above. The mean comb spacing of batch $b$ is then computed using $\mu_b = \frac{1}{N_q} \sum_{q=1}^{N_q} \overline{\Delta f^{(b,q)}}$. Now, we can define the dimensionless fractional fluctuation of the mean comb spacing as $A^{(b,q)} = \frac{\overline{\Delta f^{(b,q)}} - \mu_b}{\mu_b}$. Consecutive acquisitions in $N_q$ are separated in time by an effective sampling interval of $\tau_0 \approx 30 \text{ s}$. To probe the temporal stability of various timescales, an integer averaging factor $m \in \mathbb{Z}^+$ that sets the size of a time window $\tau = m\tau_0$ is utilized. To evaluate how the mean comb spacing fluctuates over the timescale set by $m$, we average $m$-consecutive measurements of $A^{(b,q)}$, yielding $\bar{A}_m^{(b,q)} = m^{-1} \sum_{l=0}^{m-1} A^{(b,q+l)}$. The fractional Allan deviation $\sigma_A^{(b)}(\tau)$ of batch $b$ is then evaluated using the overlapping estimator prescribed by

$$\sigma_A^{(b)}(\tau) = \sqrt{\frac{1}{2(N_q - 2m + 1)} \sum_{q=1}^{N_q - 2m + 1} \left( \bar{A}_m^{(b,q+m)} - \bar{A}_m^{(b,q)} \right)^2}, \tag{2}$$

With $2m < N_q$. Equation (2) can be intuitively understood as a comparison between two neighboring time windows. The first term in the summand contains the average of $m$-consecutive fractional spacing fluctuations of a future time window of $q + m, q + m + 1, \ldots, q + 2m - 1$ while the second term in the summand contains the $m$-consecutive measurements of the current time window of $q, q + 1, \ldots, q + m - 1$. Upon performing the like-for-like term subtraction, each block therefore spans the same averaging factor of $m$. Therefore, the estimator $\sigma_A^{(b)}(\tau)$ measures how much the averaged comb spacing changes between neighboring time windows of duration $\tau = m\tau_0$. Once $\sigma_A^{(b)}(\tau)$ is calculated, the mean across all $N_b$ is computed via $\sigma_A(\tau) =$ $\frac{1}{N_b}\sum_{b=1}^{N_B} \sigma_A^{(b)}(\tau)$. These fractional Allan deviation computations and their corresponding standard deviation across the batches is represented by the shaded regions in Fig. 3(b). This process was repeated for the numerical simulations reported in Supplementary Notes 11 and 12 for the tetramer and dimer, respectively.

## Time Domain Recurrence and Phase Coherence

To perform the mutual phase coherence analysis of the optimized comb envelopes reported in Fig. 2(a), we examine whether the detected comb teeth maintain reproducible relative phases over successive measurements of the temporal signal. Since a temporal shift of the waveform introduces a spectral phase that varies linearly with frequency, we first extract the recurrence period over which the signal reproduces itself. For each optimized parameter set $\boldsymbol{p}_{\mathrm{opt}}$ the full measured voltage vector $\boldsymbol{V}(t; \boldsymbol{p})$ across all $N$ resonators is analyzed simultaneously. Each nodal voltage of the $RLC$ network is standardized to bring the differing nodal amplitudes onto the same statistical scale by deducting each by its mean and normalizing by its standard deviation yielding $\widetilde{\boldsymbol{V}}(t; \boldsymbol{p})$. The recurrence measure can now search for candidate periods $T \in \mathcal{T}_{\mathrm{rec}}$, for which all nodal voltages return simultaneously to the same state. It is important to note that this search requires no prior knowledge of the comb teeth spacing $\Delta f$ reported in Fig. 3(a). For each recurrence period candidate $T \in \mathcal{T}_{\mathrm{rec}}$, the standardized voltage is partitioned into $K$ consecutive cycles $\widetilde{\boldsymbol{V}}_k(t; T; \boldsymbol{p})$, each of duration $T$, where $0 \leq t' < T$. The quality of the recurrence candidate $T$ is evaluated by introducing a reproducibility factor

$$\eta(T) = \frac{\langle \| \langle \widetilde{\boldsymbol{V}}_k(t'; T) \rangle_k \|_2^2 \rangle_{t'}}{\langle \| \widetilde{\boldsymbol{V}}_k(t'; T) \|_2^2 \rangle_{t',k}}. \tag{3}$$

The numerator of Eq. (3) measures the mean-squared strength of the multi-nodal voltage waveform obtained by first averaging over $K$ consecutive cycles. The denominator, on the other hand, measures the average of the mean-squared strengths of the individual cycles. Consequently, features of the waveform that repeat from cycle-to-cycle add coherently in the averaged waveform, whereas cycle-to-cycle deviations tend to cancel. Following the variance decomposition derived in Supplementary Note 13, the ratio $\eta(T)$ quantifies the fraction of the mean-squared standardized voltage signal that is reproducible across successive cycles. Thus, $\eta(T) \rightarrow 1$ indicates highly reproducible dynamics across all nodes of the nonlinear network. The candidate period $T$ that yields the highest degree of waveform overlap $\eta(T)$ is determined to be the limit cycle period,

$$T_{LC} = \arg \max_{T \in \mathcal{T}_{\mathrm{rec}}} \eta(T) \tag{4}$$

where the limit cycle frequency $f_{LC} = 1/T_{LC}$.

With the limit cycle period $T_{LC}$ identified the phase relationships between successive cycles $k$ of the comb teeth can be studied. For the optimized envelopes, we define a frequency lattice $f_j = f_c + j\Delta f$ where $j \in \mathbb{Z}$ is the comb tooth order and $f_c$ is the reference frequency. The reference frequency is centered at $j = 0$. At a specific $RLC$ node $i$, and within each cycle $k$, the complex Fourier coefficient of the comb tooth $j$ is given by $C_{j,k}^{(i)} = \left|C_{j,k}^{(i)}\right| e^{i\phi_{j,k}^{(i)}}$ gives us the phase information in its argument as $\phi_{j,k}^{(i)} = \arg C_{j,k}^{(i)}$. We assess the phase coherence of the comb teeth using three complementary metrics. Firstly, the phase of each comb tooth relative to the reference frequency is defined as

$$\Delta\phi_{j,k}^{(0,i)} = \phi_{j,k}^{(i)} - \phi_{0,k}^{(i)} = \arg\left[C_{j,k}^{(i)} C_{0,k}^{(i)*}\right]. \tag{5}$$

Next, the first phase difference between neighboring comb teeth is acquired via

$$\Delta\phi_{j,k}^{(1,i)} = \phi_{j+1,k}^{(i)} - \phi_{j,k}^{(i)} = \arg\left[C_{j+1,k}^{(i)} C_{j,k}^{(i)*}\right]. \tag{6}$$

However, variations in temporal shifts between individual recurrence cycles can alter the first phase difference $\Delta\phi_{j,k}^{(1,i)}$, thereby reducing its corresponding phase-coherence order parameter. We therefore consider the time-invariant second phase difference [27][28]

$$\begin{aligned} \Delta\phi_{j,k}^{(1,i)} - \Delta\phi_{j-1,k}^{(1,i)} &= \left(\phi_{j+1,k}^{(i)} - \phi_{j,k}^{(i)}\right) - \left(\phi_{j,k}^{(i)} - \phi_{j-1,k}^{(i)}\right) \\ &= \phi_{j+1,k}^{(i)} - 2\phi_{j,k}^{(i)} + \phi_{j-1,k}^{(i)} \end{aligned} \tag{7}$$

that spans three neighboring comb teeth, centered on tooth $j$, and it measures the local phase curvature. The wrapped version of Eq. (7) can then be expressed as

$$\Delta\phi_{j,k}^{(2,i)} = \arg\left[e^{i\left(\phi_{j+1,k}^{(i)} - 2\phi_{j,k}^{(i)} + \phi_{j-1,k}^{(i)}\right)}\right]. \tag{8}$$

For an equidistant frequency comb lattice, $\Delta\phi_{j,k}^{(2,i)}$ removes the linear in time phase contributions that arise from temporal shifts in the signal. With these three phase differences defined, their corresponding phase coherence order parameters [26] can then be defined by calculating the mean resultant lengths

$$R_j^{(p,i)} = \left|\frac{1}{K}\sum_{k=1}^{K} e^{i\Delta\phi_{j,k}^{(p,i)}}\right|, \tag{9}$$

where $p = 0,1,2$. For each $p$, $R_j^{(p,i)} \in [0,1]$. Values that approach unity indicate that the corresponding phase relationships between the comb teeth are repeatedly recovered across successive recurrence cycles, whereas values approaching zero indicate phase dispersion. The order parameters $R_j^{(0,i)}$, $R_j^{(1,i)}$, and $R_j^{(2,i)}$ quantify the cycle-to-cycle reproducibility of the carrier-referenced phase difference, first phase difference between adjacent comb teeth and the second phase difference, respectively. The corresponding median values across the analyzed comb teeth are denoted by $\widetilde{R^{(0)}}$, $\widetilde{R^{(1)}}$, and $\widetilde{R^{(2)}}$. The experimental results are shown in Fig. 4(b) whilst their numerical counterparts are reported in Supplementary Notes 5 and 6 for the tetramer and dimer, respectively. For a more detailed description please see Supplementary Note 13.

## Acknowledgements

T.K., A.S., K.J. acknowledge partial support from MURI ONR-N000142412548. T.K., A.S., K.J., Z. Li acknowledges partial support from the Simons Foundation SFI-MPS-EWP-00008530-08 and from DOE DE-SC0024223. L.J.F.-A. acknowledges the hospitality of Wesleyan University, where part of this work was developed, and partial support from CONICET and former MINCyT grant number CONVE-2023-10189190-FFFLASH. A.S. acknowledges Prof. Laureano Bulus-Rossini for useful discussions about experimental design and component characterization.

## Author Contributions

A.S. designed and constructed the electronic circuits and conducted the experiments, performed the data analysis for the experiments and for the NGSPICE simulations, and developed the Kirchhoff-based modelling for the circuit. A.S., Z. Li, K.J., and L.F.-A. developed the NGSPICE codes and built the Bayesian optimization pipeline. A.S and K.J. conducted the NGSPICE simulations. Z. Li, L.F.-A., Z. Lin and T.K. developed the original optimization protocol for limit cycles. T.K. and Z. Lin conceived the idea. A.S and T.K. wrote the manuscript with input from all authors. T.K. supervised the project.

# Supplementary Information:

# Model-free in situ discovery of limit cycles in high-dimensional spaces for frequency comb design

Arunn Suntharalingam[1], Zheming Li[1], Krishna Joshi[1], Lucas J. Fernández-Alcázar[1,2,3], Zin Lin[4], Tsampikos Kottos[1, *]

[1]Wave Transport in Complex Systems Lab, Department of Physics, Wesleyan University, Middletown, CT 06459, United States

[2]Institute for Modeling and Innovative Technology, IMIT (CONICET - UNNE), W3404AAS, Corrientes, Argentina

[3]Physics Department, Natural and Exact Science Faculty, Northeastern University of Argentina, W3404AAS, Corrientes, Argentina

[4]Bradley Department of Electrical and Computer Engineering, Virginia Tech, Blacksburg, VA 24061, United States

[*]Corresponding Author: Tsampikos Kottos (tkottos@wesleyan.edu)

## Table of Contents

# Supplementary Note 1: Electronic Circuit Design and Fabrication

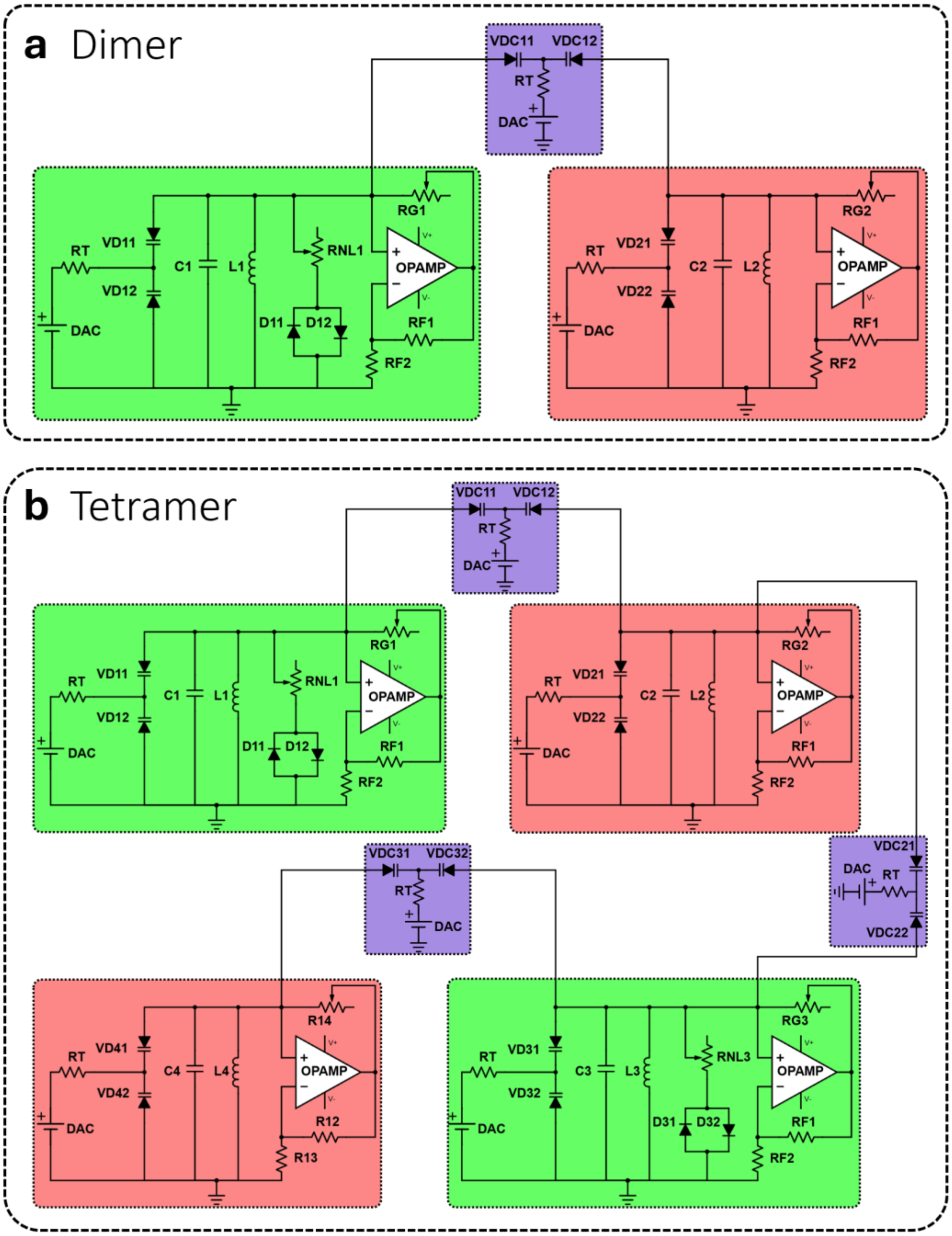

Figure S1. Reconfigurable electronic circuit schematics. **a** Circuit diagram for a coupled nonlinear $RLC$ dimer and **b** chain coupled nonlinear $RLC$ tetramer. In both **a** and **b**, negative impedance converters (NICs) are present in every $RLC$ resonator, providing linear gain via current injection. Simultaneously, every other $RLC$ resonator contains a nonlinear element in the form of anti-parallel pair of diodes – providing explicit nonlinear dissipation. The purely amplifying resonators are shown in red whilst the resonators with nonlinear lossy elements are marked in green. The $RLC$ resonators in the dimer and the tetramer are coupled via a pair of varactor diodes (purple).

## *Electronic Circuit Design*

Two circuit architectures were investigated numerically: (I) a coupled nonlinear $RLC$ dimer and (II) a coupled nonlinear $RLC$ tetramer (see Fig. S1). In both designs (I) and (II), the individual $RLC$ resonators are capacitively coupled through nearest-neighbor interactions. The network consists of a repeating arrangement of nonlinear $RLC$ dimers where both resonators contain linear gain, with one additionally containing nonlinear dissipation. Linear gain is supplied using a negative impedance converter (NIC) whilst the nonlinear dissipation is provided by a resistor connected in series to a pair of anti-parallel diodes.

Each $RLC$ resonator consists of an in-parallel inductor $L_i$, capacitor $C_i$ and effective resistance $R_i$ where $i \in [\{1,2\}, \{1,2,3,4\}]$ for designs (I) and (II), respectively. The NIC in both designs consists of an operational amplifier (op-amp) with both positive and negative feedback mechanisms for negative resistance (producing gain) and amplification, respectively. The negative feedback is provided by connecting a feedback resistor $R_f$ connecting op-amp output $V_{\text{out}}$ to its inverting input $V_{\text{in}}^{(-)}$, while another $R_{\text{F}}$ is connected from $V_{\text{in}}^{(-)}$ to ground – completing the voltage divider that provides a 2x amplification. Meanwhile, the positive feedback is provided by placing a single resistor $R_G^{(i)}$ that connects $V_{\text{out}}$ to the non-inverting input $V_{\text{in}}^{(+)}$, leading to current being injected back into the circuit. Taken altogether with a nodal voltage $V_i$ at $V_{\text{in}}^{(+)}$, this circuit provides a negative resistance $R_{\text{NIC}}^{(i)} \equiv \frac{V_i}{I_{\text{NIC}}} = -R_{\text{G}}^{(i)} \left(\frac{R_{\text{F}}}{R_{\text{F}}}\right) = -R_{\text{G}}^{(i)}$.

The nonlinear loss mechanism is produced by placing a resistor $R_{NL}^{(i=n_{\text{even}})}$ in series with a pair of grounded anti-parallel diodes. At small nodal voltages, the current flowing through these diodes is negligible, but as the voltage amplitudes in the resonators increase, the diodes reach the threshold voltage and begin conducting, introducing amplitude-dependent dissipation. The combined current contributions of these resistive elements provided by the NIC and the nonlinear dissipation can be described by the following current-voltage relationship:

$$I_R^{(i)} = \begin{cases} I_{\text{NIC}}^{(i)} = -\dfrac{V_i}{R_{\text{G}}^{(i)}}, & i = n_{\text{odd}} \\ I_{\text{NIC}}^{(i)} + I_{\text{NL}}^{(i)}(V_i), & i = n_{\text{even}} \end{cases} \tag{S1}$$

For a more detailed derivation, please see Supplementary Note 2.

*Experimental Electronic Circuit Fabrication*

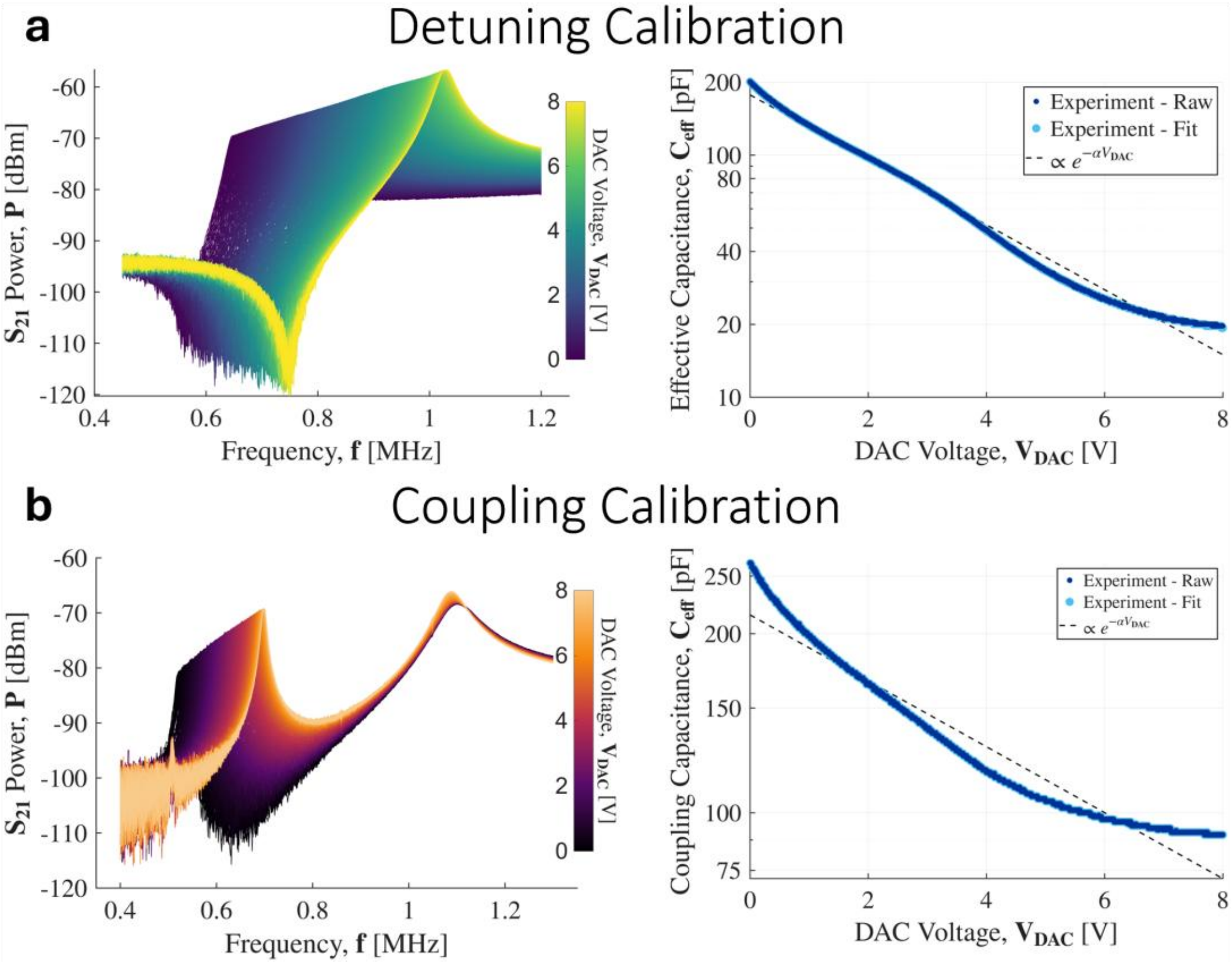

Figure S2. Onsemi MV1403 varactor diode characterization. **a** The resonant frequency of an $LC$ resonator is used to characterize the effective capacitance of the pair of varactor diodes when utilized as the resonant capacitor in an $LC$ circuit. Left: Overlays of power spectra is plotted with respect to applied digital-to-analog converter (DAC) voltage that is used to tune the capacitance of the varactor diodes. Right: The extracted effective capacitance from $2\pi f_0 = 1/\sqrt{L(C_F + C_{eff}^{(VD)}}$ where $L = 200\ \mu H$ and $C_F = 100\ pF$. **b** Similar to **a** but now the varactor diodes are used to couple to $LC$ resonators (identical resonance as in **a**). A fixed Mica capacitor of $100\ pF$ is added in parallel to the varactor diode pair used to couple the two $LC$ circuits to avoid overlapping peaks – enabling easier characterization of the effective capacitance of the varactor diodes. The power spectra (left) and the extracted effective capacitance (right) are reported. In both **a** and **b**, the effective capacitance of the varactor diodes has an exponential relationship with the applied DAC voltage $V_{DAC}$. Blue circles denote capacitances extracted from raw peak frequencies and light blue circle indicate capacitances extracted from fitted resonant peak frequencies.

The experimental platform utilized for the *in-situ* experiments was built following design (II) – a chain-coupled nonlinear $RLC$ tetramer. The tetramer comprises of two coupled nonlinear $RLC$ dimer units, with linear gain implemented at all four sites and nonlinear dissipation introduced at two alternating resonators. The resonant frequencies, gain strengths, nonlinear dissipation strengths and the coupling strengths are digitally tunable – enabling *in situ* reconfiguration of the nonlinear $RLC$ network without the alteration of circuit topology.

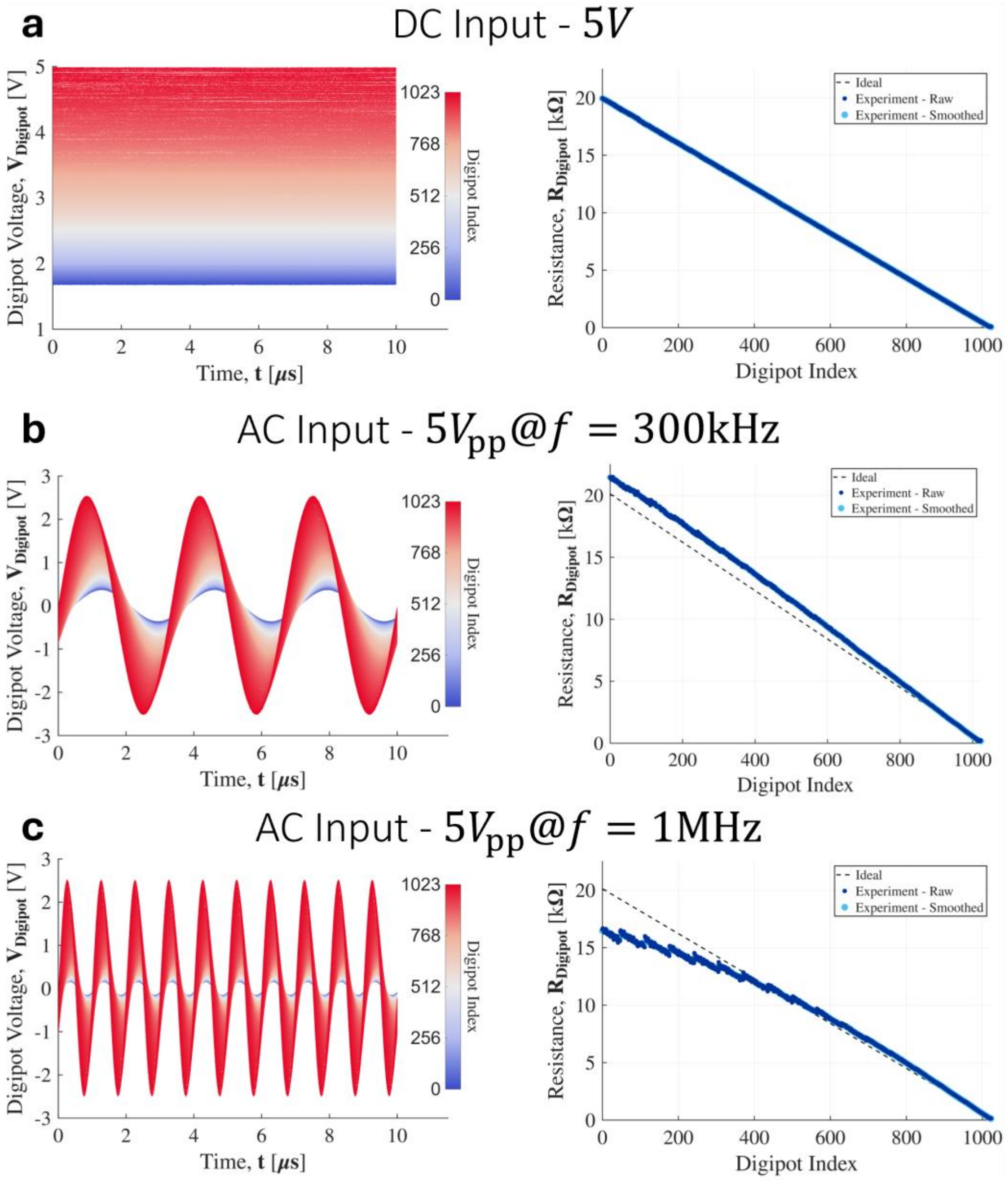

Figure S3. Analog Devices AD5293 digital potentiometer characterization. Extracted effective resistance of digital potentiometer under three conditions: **a** direct current (DC) input of $5\,V$, **b** alternating current (AC) input of $5\,V_{pp}$ (peak-to-peak voltage) at a frequency of $300\,kHz$ and in **c** an AC input of $5\,V_{pp}$ at a frequency of $1\,MHz$. In all cases **a**, **b**, and **c**, the resistance was extracted by using the digital potentiometer (digipot) in a voltage divider configuration. The digipot was placed in series to a known reference resistor $R_{ref} = 10\,k\Omega$. As the digipot index is scanned, the voltage in between these resistors vary (left column) and the effective digipot resistance is extracted (right column). In **a** (DC input) we recover the expected linearly varying digipot resistance. In the case of **b** and **c** (AC input) we see deviations from the expected digipot resistance at low indices but as the index increases, it aligns with the expected resistance in the datasheet. This is because the AD5293 is an integrated circuit whose terminal parasitic capacitances contribute toward the reactive component of the complex impedance. Nonetheless, the digipot still exhibits a good range in resistance in **b** and **c**.

In the tetramer, each $RLC$ resonator consists of an inductor $L_i$ and a capacitor $C_i$ (where $i = 1,2,3,4$). The inductor component used is a Delevan 1537R-90J with $L_i = 200\ \mu\text{H}$. The resonant capacitor $C_i$ consists of a fixed capacitor $C_{\text{F}}^{(i)}$ that is in-parallel with three variable capacitors $C_{\text{VD}}^{(i)}$. The fixed capacitor utilized is a Mica capacitor from Cornell Dubilier CD19FD821FO3F with $C_{\text{F}}^{(i)} = 820\ \text{pF}$. The variable capacitor in each resonator allows for $RLC$ resonant frequency $f_0^{(i)}$ detuning and it is constructed with a pair of Onsemi MV1403 reverse-bias varactor diodes in a cathode-to-cathode configuration. In the reverse-biased state, the capacitance range of these pair of varactor diodes are $C_{\text{VD}}^{(i)} \approx 20 - 200\ \text{pF}$ when the reverse bias voltage applied is $V_{\text{rev}} = 0 - 8\ \text{V}$ (see Fig. S2). The reverse bias voltage is supplied by an Analog Devices EVAL-AD5370EBZ digital-to-analog converter (DAC). The DAC is connected to the pair of varactor diodes at the junction at which the cathodes of each varactor diode meet are connected via a series resistor $R_{\text{DAC}} = 10\text{k}\Omega$ to for allow for the direct current (DC) tuning of $V_{\text{DAC}}$ while isolating the DAC from signals within the circuit. Experimentally, three independently biased varactor pairs $C_{\text{VD}}^{(i)}$ are connected in parallel to the fixed capacitor $C_{\text{F}}^{(i)}$ to extend the accessible range of resonant frequency detuning. This arrangement yields an effective resonant capacitance of $C_i = C_{\text{F}}^{(i)} + \sum_{m=1}^{3} C_{\text{VD},m}^{(i)} \approx 880 - 1420\ \text{pF}$.

A negative impedance converter (NIC) $R_{\text{NIC}}$ is present in each $RLC$ resonator to provide gain. It is experimentally realized using an Analog Devices ADA 4862-3 operational amplifier (op-amp) and an Analog Devices AD5293 digital potentiometer (digipot) $R_{\text{G}}^{(i)}$ was used to provide positive feedback. The op-amp used has a built-in negative feedback converter with two identical resistors $R_{\text{F}} = 550\ \Omega$ connecting the op-amp output to its inverting input and its inverting input to ground, respectively. This, by default, provides an amplification factor of two. The positive feedback digipot, that connects the op-amp output to its non-inverting input, has a range of $R_{\text{G}}^{(i)} = 120\ \Omega - 20\ \text{k}\Omega$ with 1024 steps in between, yielding a $\Delta R_{\text{G}}^{(i)} \approx 19.4\ \Omega$ (see Fig. S3). By tuning $R_{\text{G}}^{(i)}$, the strength of the NIC is controlled $R_{\text{NIC}}^{(i)} = -R_{\text{G}}^{(i)}$.

A nonlinear loss mechanism is implemented in the $RLC$ resonators that are even numbered with $i = n_{\text{even}} = 2,4$. A digital potentiometer (digipot) $R_{\text{NL}}^{(i)}$ is placed in series to a pair of anti-parallel diodes (SMC Diode Solutions BAV99) that are grounded. This forms a nonlinear dissipative branch that is in-parallel to the $LC$ resonator. The voltage dependent conduction of these switching diodes provides the principal source of nonlinearity within the circuit. This nonlinear dissipation mechanism, in conjunction with the positive feedback of the NIC, yields a nonlinear $I - V$ curve. Digital control over both $R_{\text{G}}^{(i)}$ and $R_{\text{NL}}^{(i)}$ is achieved by using an Arduino Nano microcontroller.

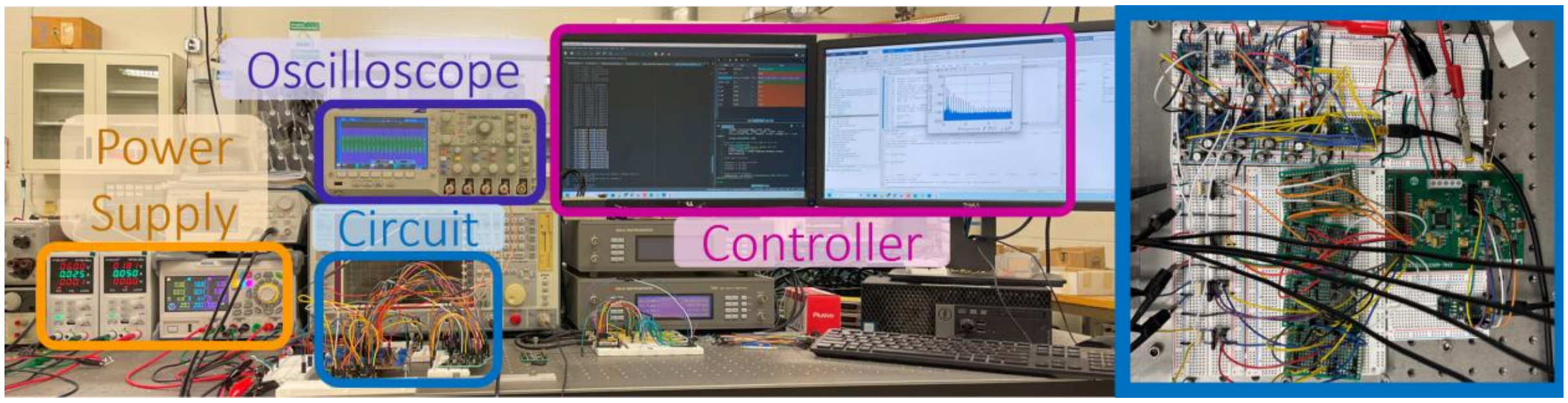

Figure S4. Experimental setup for the $RLC$ tetramer. The circuit (blue box) is powered by a power supply (orange box). A close-up of the circuit can be seen on the right (right blue box). The time-domain voltage data is recorded by a Tektronix DPO2014B oscilloscope (purple box) and this data is fed to the controller (pink box) that carries out the Bayesian optimization loop to find the ideal set of parameters to attain the desired frequency spectrum envelope.

The nearest neighbor couplings are controlled using the same configuration of varactor diodes for resonant frequency detuning. A single varactor pair is used to couple neighboring $RLC$ resonators, denoted by $C_{\mathrm{VD}}^{(\kappa_{ij})}$ where $ij = \{12, 23, 34\}$ represent the unordered pair of coupling with $i$ and $j$ denoting the $RLC$ resonators that $C_{\mathrm{VD}}^{(\kappa_{ij})}$ couple. The range of the coupling capacitances is $C_{\mathrm{VD}}^{(\kappa_{ij})} \approx 100 - 250\ \mathrm{pF}$ when the reverse bias voltage applied is $V_{\mathrm{rev}} = 0 - 8\ \mathrm{V}$ (see Fig. S2). This range yields the dimensionless $\kappa_{ij} = \frac{C_{\mathrm{VD}}^{(\kappa_{ij})}}{C_i} \approx 0.035 - 0.227$. The lower bound is reached when $C_{\mathrm{VD}}^{(\kappa_{ij})} = 50\ \mathrm{pF}$ and $C_i = 1420\ \mathrm{pF}$ and the upper bound is reached when $C_{\mathrm{VD}}^{(\kappa_{ij})} = 200\ \mathrm{pF}$ and $C_i = 880\ \mathrm{pF}$. The capacitances are controlled digitally with an Arduino Nano that tunes the reverse bias voltage $V_{\mathrm{rev}}$ applied to the varactor diodes pairs $C_{\mathrm{VD}}^{(i)}$ and $C_{\mathrm{VD}}^{(\kappa_{ij})}$.

Altogether, the experimental $RLC$ tetramer comprises of 21 digitally tunable quantities that control 13 effective circuit parameters: four resonant capacitances controlling the resonant frequency detuning, four resistances controlling the linear gain strengths, two resistances controlling the nonlinear dissipation strengths, and three coupling capacitances controlling the nearest neighbor interactions. Collectively, these parameters define the control space explored by the optimization protocol, enabling the dynamics of the $RLC$ tetramer to be reconfigured *in situ* without the modification of the circuit topology.

# Supplementary Note 2: Equations of Motion – Kirchhoff’s Laws

The realization of the designs (I) and (II), seen in the above section, can be explicitly described by Kirchhoff’s circuit laws. The state-space consists of the nodal voltage $V_i$ (voltage across the capacitor $C_i$) and the current $I_L^{(i)}$ through the inductor $L_i$ in each $RLC$ resonator. Together, these describe the $2N$-dimensional state vector $\boldsymbol{X} = [\boldsymbol{V}; \boldsymbol{I}_L]^T = \left[V_1, \ldots, V_N;, I_L^{(1)}, \ldots, I_L^{(N)}\right]^T \in \mathbb{R}^{2N}$ where $N$ is the total number of $RLC$ resonators. Due to the in-parallel configuration, we track the current flowing in each branch of the $RLC$ resonator. While most circuit elements have straightforward constitutive current-voltage relationships that define their operation, the nonlinear current through the antiparallel pair of diodes requires a more careful consideration.

Starting from the Shockley diode equation [1], we can define the diode $D_1^{(i)}$ of the anti-parallel pair as having the opposite orientations between the internal node $U_i$ to ground. For positive internal nodal voltages $U_i > 0$, the first diode is forward-biased (FB) while the other is reverse-biased (RB). When $U_i < 0$, the roles of the two diodes are flipped. Assigning the positive current direction to be from the internal node to ground, the net current $I_{\text{diodes}}^{(i=n_{\text{even}})}$ through the anti-parallel pair of diodes is given as

$$
\begin{aligned}
I_{\text{diodes}}^{(i=n_{\text{even}})} &= I_{\text{FB}} + I_{\text{RB}} \\
&= \left[I_{\text{sat}}\left\{\exp\left(\frac{U_i}{nV_{\text{thermal}}}\right) - 1\right\}\right] + \left[-I_{\text{sat}}\left\{\exp\left(-\frac{U_i}{nV_{\text{thermal}}}\right) - 1\right\}\right] \\
&= I_{\text{sat}}\left\{\exp\left(\frac{U_i}{nV_{\text{thermal}}}\right) - \exp\left(-\frac{U_i}{nV_{\text{thermal}}}\right)\right\} \\
&= 2I_{\text{sat}} \sinh\left(\frac{U_i}{nV_{\text{thermal}}}\right).
\end{aligned}
\tag{S2}
$$

Here in Eq. (S2), $U_i$ is the intermediary node between the resistor $R_{NL}^{(i=n_{\text{even}})}$ and the anti-parallel pair of diodes. In addition, from the Shockley diode equation [1]: $n$ is the ideality factor; $V_{\text{thermal}}$ is the thermal voltage defined by $V_{\text{thermal}} = k_B T/q$, where $q$ is the elementary value of a unit charge; $I_{\text{sat}}$ is the reverse-bias saturation current. Now, we can list all the individual circuit component constitutive relations that define the respective operations of designs (I) and (II):

a) Capacitor, $C_i$: $I_C^{(i)} = C_i \frac{dV_i}{dt}$

b) Inductor, $L_i$: $V_i = L_i \frac{dI_L^{(i)}}{dt}$

c) Negative Impedance Converter, $R_{\text{G}}^{(i)}$: $I_{\text{NIC}}^{(i)} = -\frac{V_i}{R_{\text{G}}^{(i)}}$

d) Resistor, $R_{\text{NL}}^{(i=n_{\text{even}})}$: $I_{\text{NL}}^{(i=n_{\text{even}})} = \frac{V_i - U_i}{R_{\text{NL}}^{(i)}}$

(S3a-e)

e) Anti-parallel Diodes: $I_{\text{Diodes}}^{(i=n_{\text{even}})} = 2I_{\text{sat}} \sinh\left(\frac{U_i}{nV_{\text{thermal}}}\right)$

At the internal nodal point $U_i$ of the nonlinear branch, $I_{\text{NL}}^{(ii=n_{\text{even}})} = I_{\text{Diodes}}^{(ii=n_{\text{even}})}$ by current conservation. That results in the following algebraic expression:

$$\frac{V_i - U_i}{R_{\text{NL}}^{(i=n_{\text{even}})}} = 2I_{\text{sat}} \sinh\left(\frac{U_i}{nV_{\text{thermal}}}\right). \tag{S4a}$$

Eq. (S4a) is a transcendental equation for the internal nodal voltage $U_i$ and it is generally solved numerically. However, under a small-signal approximation, an analytical expression can be obtained by expanding the hyperbolic sine function to cubic order. When $|U_i| \ll nV_{\text{thermal}}$, we expand $\sinh(x) \approx x + x^3/3! + \mathcal{O}(x^5)$ to acquire

$$2I_{\text{sat}} \sinh\left(\frac{U_i}{nV_{\text{thermal}}}\right) \approx \alpha U_i + \beta U_i^3, \tag{S4b}$$

where $\alpha = \frac{2I_{\text{sat}}}{nV_{\text{thermal}}}$ and $\beta = \frac{I_{\text{sat}}}{3(nV_{\text{thermal}})^3}$. Plugging Eq. (S4b) into Eq. (S3d), we get

$$\frac{V_i - U_i}{R_{NL}^{(i=n_{\text{even}})}} \approx \alpha U_i + \beta U_i^3 \rightarrow V_i \approx aU_i + bU_i^3, \tag{S4c}$$

where $a = 1 + \alpha R_{\text{NL}}^{(i=n_{\text{even}})}$ and $b = \beta R_{\text{NL}}^{(i=n_{\text{even}})}$. Now, we can solve this problem perturbatively, in which we assume that solution of $U_i$ in terms of $V_i$, in which $U_i = U_i^{(0)} + U_i^{(1)} + \cdots$ where $U_i^{(n)}$ represent the $n$-th order corrections. Due to the small signal approximation, we will solve up to the first order correction only. The linear solution (zeroth order term) is found by taking $b \approx 0$, yielding $U_i^{(0)} = V_i/a$. The first-order correction employs our previous ansatz of the perturbation expansion onto Eq. (S4c): $V_i \approx a\left\{U_i^{(0)} + U_i^{(1)}\right\} + b\left\{U_i^{(0)} + U_i^{(1)}\right\}^3$. Ignoring higher order powers of the first-order correction, we get the expression $V_i = a\left\{U_i^{(0)} + U_i^{(1)}\right\} + b\left\{U_i^{(0)}\right\}^3$. Knowing that $U_i^{(0)} = V_i/a$, we can then reduce the previous expression to find that $U_i^{(1)} = -\frac{b}{a}\left\{U_i^{(0)}\right\}^3 = -\frac{b{V_i}^3}{a^4}$. Hence, we get a power series expression of $U_i$ in terms of $V_i$, that by symmetry features only odd powers as

$$U_i \approx \frac{1}{a}\left[V_i - b\left(\frac{V_i}{a}\right)^3\right]. \tag{S4d}$$

Plugging in the result from Eq. (S4d) into Eq. (S3d), we get that the current in the nonlinear branch of the circuit follows the algebraic expression

$$I_{NL}^{(i=n_{\text{even}})} \approx \frac{V_i - \frac{1}{a}\left[V_i - b\left(\frac{V_i}{a}\right)^3\right]}{R_{\text{NL}}^{(i)}} = \tilde{\alpha}V_i + \tilde{\beta}V_i^3, \tag{S4e}$$

where $\tilde{\alpha} = \left(\frac{\alpha}{1+\alpha R_{\text{NL}}^{(i=n_{\text{even}})}}\right)$ and $\tilde{\beta} = \frac{\beta}{\left(1+\alpha R_{\text{NL}}^{(i=n_{\text{even}})}\right)^4}$. Thus, Eq. (S4e) reveals the emergence of an effective linear conductance and a cubic nonlinear conductance in the current-voltage relationship of the diode branch of the $RLC$ resonator.

However, should $U_i$ no longer obey the small signal approximation, we need to solve this problem numerically by integrating the equation of motion. Following the results of Eq. (S2), and employing Kirchhoff’s current law (KCL), the current in each $RLC$ resonator of designs (I) and (II) must obey the following:

$$I_i = I_C^{(i)} + I_L^{(i)} + I_{\text{NIC}}^{(i)} + \sum_{j\in\mathcal{N}_i} I_C^{(\kappa_{ij})} + \left\{\begin{matrix} 0, & i = n_{\text{odd}} \\ I_{\text{NL}}^{(i)}, & i = n_{\text{even}} \end{matrix}\right\} = 0 \tag{S5}$$

where $I_C^{(\kappa_{ij})}$ is the current that leaves node $i$ and flows to node $j$ with $\{i,j\} \in [\{1,2\},\{1,2,3,4\}]$ for designs (I) and (II), respectively and $\mathcal{N}_i = \{i-1, i+1\} \cap \{1, \ldots, N\}$ denotes the set of resonators adjacent to $i$-th resonator. $I_C^{(\kappa_{ij})}$ is defined as the current leaving resonator $i$ that flows toward the neighboring resonator $j$ yielding $I_C^{(\kappa_{ij})} = C_\kappa^{(ij)}\left(\frac{dV_i}{dt} - \frac{dV_j}{dt}\right)$. By the reciprocal nature of the coupling, $I_C^{(\kappa_{ij})} = -I_C^{(\kappa_{ji})}$. Expanding Eq. (S5), using Eq. (S2), we will get the following equations of motion:

$$\text{Linear } RLC \text{ Unit } (i = n_{\text{odd}}): \left\{\begin{matrix} C_i\dot{V}_i + I_L^{(i)} - \frac{V_i}{R_{\text{G}}^{(i)}} + \sum_{j\in\mathcal{N}_i} C_\kappa^{(ij)}\left(\dot{V}_i - \dot{V}_j\right) = 0 \\ \dot{I}_L^{(i)} = \frac{V_i}{L_i} \end{matrix}\right. \tag{S6a}$$

Nonlinear $RLC$ Unit $(i = n_{\text{even}})$:

$$\left\{\begin{matrix} C_i\dot{V}_i + I_L^{(i)} - \dfrac{V_i}{R_{\text{G}}^{(i)}} + \dfrac{V_i - U_i}{R_{\text{NL}}^{(i)}} + \displaystyle\sum_{j\in\mathcal{N}_i} C_\kappa^{(ij)}\left(\dot{V}_i - \dot{V}_j\right) = 0 \\ \dot{I}_L^{(i)} = \dfrac{V_i}{L_i} \end{matrix}\right. \tag{S6b}$$

where Eq. (S4a) needs to be evaluated at every timestep to solve for Eq. (S6b) accurately. Despite this, these internal nodal voltages of the nonlinear dissipative branch are algebraic variables and do not introduce additional independent dynamical degrees of freedom – thus the dynamical state space remains characterized by the $2N$-dimensional state vector $\boldsymbol{X} = [\boldsymbol{V}; \boldsymbol{I}_L]^T = \left[V_1, \ldots, V_N;, I_L^{(1)}, \ldots, I_L^{(N)}\right]^T \in \mathbb{R}^{2N}$.

# Supplementary Note 3: NGSPICE Simulations

The *in-silico* (numerical) experiments were conducted using an open-source circuit simulator, NGSPICE (version 43). The nonlinear $RLC$ dimer and tetramer architectures describe in Supplementary Note 1 were described in NGSPICE through circuit netlists that specify the values, model and connectivity of individual circuit components. The temporal evolution of these designs was computed via transient analysis, and the resultant nodal voltages and inductor currents were recorded. The duration of the simulation and the temporal sampling interval were defined relative to the characteristic resonant frequency $f_0^{(1)} = \omega_0^{(1)}/(2\pi) = \left(1/\sqrt{L_1 C_1}\right)/(2\pi)$ of the first $RLC$ resonator. The simulation duration was set, nominally, to a total time of $\tau = 4000/f_0^{(1)}$ with a temporal sampling interval of $d\tau = 1/110 f_0^{(1)}$. The amplitude-dependent nonlinear dissipation in both the nonlinear $RLC$ dimer and tetramer architectures provide a gain saturating mechanism that settles the system into a steady-state response, after an initial transient. Thus, the initial $20\%$ of the time-domain voltage signal was discarded to minimize the contribution of transient dynamics to the spectral content evaluated during optimization (see Supplementary Note 4). Optimized comb states were then simulated over longer durations with finer timesteps to validate and characterize the spectral envelope, comb-tooth spacing distribution, phase space geometries, temporal recurrence and mutual phase coherence (see Supplementary Note 5 for the tetramer and Note 6 for the dimer results; Note 13 for a description of phase coherence). Additional simulations were performed at the optimized circuit parameters to study the resilience of comb states to initial condition variations (see Supplementary Note 7 for the tetramer and Note 8 for the dimer).

To quantify the robustness of the optimized comb states against broadband noise, NGSPICE simulations were repeated to incorporate Johnson-Nyquist noise. Independent, normally distributed (Gaussian), voltage noise sources were introduced in series with the resistive elements that control the linear gain and nonlinear dissipation of the dimer and tetramer circuits. This was achieved using the TRNOISE voltage sources available in NGSPICE. The root-mean-square amplitude of each noise source was determined by $V_{\text{Noise}}^{(\text{JN})} = \sqrt{4k_B T R_m B}$, where $k_B$ is Boltzmann’s constant; $R_m$ is the value of the resistive element the voltage source is connected in series to; $B$ is the bandwidth that was set to $B = 50 f_0^{(1)}$; $T$ is the effective noise temperature of the circuit. The noise update interval was set to $dt_{\text{noise}} = 1/100 f_0^{(1)}$. Three effective noise temperatures were investigated with $T = 300\text{K}, 10^5\text{K}$ and $10^7\text{K}$ that corresponds to $V_{\text{Noise}}^{(\text{JN})} \approx 1\ \mu\text{V}, 50\mu\text{V}$ and $1\text{mV}$, respectively. While the lowest temperature represents ambient thermal noise, the progressively larger effective temperatures provide progressively stronger broadband perturbations that capture experimental noise sources inadequately described by only thermal noise. 5,000 independent noise realizations were simulated for each optimized comb state at each effective temperature to construct the level and mean spacing distribution and the fractional Allan deviation statistics that collectively examines the spectral and temporal rigidity of the optimized comb states (see Supplementary Notes 11 for the tetramer and Note 12 for the dimer).

# Supplementary Note 4: Optimization Protocol for Shaping Comb Envelopes

In both the NGSPICE simulations and the experiment, Bayesian optimization is employed to identify the circuit parameters $\boldsymbol{p}$ that minimize the spectral mismatch between the generated comb spectrum and a target spectral envelope. For each candidate parameter set $\boldsymbol{p}$, the time-domain steady state voltage $\boldsymbol{V}(t;\boldsymbol{p}) = [V_1(t;\boldsymbol{p}), \ldots, V_N(t;\boldsymbol{p})]^T$ is acquired and transformed into power spectra. The spectra are then reduced to sets of detected comb peaks from which a node-wise spectral mismatch $\mathcal{L}_i(\boldsymbol{p})$ is evaluated. The exact same optimization pipeline is utilized for both the NGSPICE simulations and the experiments. In NGSPICE, the tunable parameters are $\boldsymbol{p}_{\mathbf{NGSPICE}} = \left\{\boldsymbol{C}_i; \boldsymbol{C}_{\kappa}^{(ij)}; \boldsymbol{R}_{\mathrm{G}}^{(i)}, \boldsymbol{R}_{\mathrm{NL}}^{(i=n_{\mathrm{even}})}\right\}$ and the experimental the tunable parameters are $\boldsymbol{p}_{\mathbf{exp}} = \left\{\boldsymbol{C}_{VD}^{(i)}; \boldsymbol{C}_{VD}^{(\kappa_{ij})}; \boldsymbol{R}_{\mathrm{G}}^{(i)}, \boldsymbol{R}_{\mathrm{NL}}^{(i=n_{\mathrm{even}})}\right\}$. The detailed optimization protocol is as follows:

1. Identification of a recurrent steady-state segment. For each candidate parameter set $\boldsymbol{p}$, we search for recurrences in $\boldsymbol{V}(t;\boldsymbol{p})$ between a particular time index $t_k$ to a reference time index $t_0$. This is achieved by calculating the Chebyshev norm $\|\boldsymbol{V}(t_k;\boldsymbol{p}) - \boldsymbol{V}(t_0;\boldsymbol{p})\|_\infty < \varepsilon_V = 0.05$ V. If more than one return index is found, then maximum of these return indices is chosen to define the repeating segment of $N_{\mathrm{seg}}$ as long as the size of $N_{\mathrm{seg}} \geq N_{\mathrm{min}} = 500$. The value for $N_{\mathrm{min}}$ is chosen empirically for our simulations and experiment, but as a rule of thumb, it should represent a number of points that exceed the natural timescale of the system of choice, which for us was chosen to be $T_1 = 1/f_0^{(1)}$ where $f_0^{(1)}$ is the resonant frequency of the first $RLC$ resonator in our system. If no recurring return is found according to the above criterion, full recorded signal $\boldsymbol{V}(t;\boldsymbol{p})$ is utilized, allowing the optimization to proceed without requiring a recurrent solution at every iteration.
2. Construction of the augmented voltage record. When the selected recurrent segment contains more than $N_{\mathrm{min}} = 500$ samples, it is periodically concatenated $N_{\mathrm{stitch}} = 50$ times to form an augmented voltage record $\boldsymbol{V}_{\mathrm{aug}}(t;\boldsymbol{p})$. If a recurrence is not found or if it contains less than $N_{\mathrm{min}}$ samples, the full acquire voltage trace is retained without any concatenation, i.e., $N_{\mathrm{stitch}} = 1$. Periodic concatenation of the temporal signal provides a finer discrete Fourier frequency grid for the evaluation of the spectral content present in the selected recurrent segment without requiring additional voltage acquisitions.
3. Power spectrum calculation. The fast Fourier transform (FFT) is applied onto the augmented signal $\boldsymbol{V}_{\mathrm{aug}}(t;\boldsymbol{p})$. For a voltage at node $i = 1, \ldots, N$, the normalized Fourier amplitude is $\hat{V}_i(f;\boldsymbol{p}) = \frac{1}{N_{\mathrm{FFT}}}\left(\mathcal{F}\left[V_{\mathrm{aug}}^{(i)}(t;\boldsymbol{p})\right]\right)$ where $N_{\mathrm{FFT}} = N_{\mathrm{seg}}N_{\mathrm{stitch}}$. The corresponding power spectrum $P_i(f;\boldsymbol{p}) = \left|\hat{V}_i(f;\boldsymbol{p})\right|^2$. Only the one-sided frequency spectrum is retained.
4. Carrier normalization and spectral filtering. A preliminary peak search is first performed on $P_i(f;\boldsymbol{p})$ and the dominant spectral component is identified, and it defines the carrier frequency $f_{c,i} = \arg\max P_i(f;\boldsymbol{p})$. This in turn is used to normalize the frequency axis as $\tilde{f} = f/f_{c,i}$ and to define the target frequency window $\mathcal{W}_{\text{opt}} = [f_{\text{min}}, f_{\text{max}}] \equiv [af_{c,i}, bf_{c,i}]$ where $a, b \in \mathbb{R}^+$ is target envelope specific. A secondary peak search is done within $\mathcal{W}_{\text{opt}}$ to identify the total number of coarse-grained peaks $N_{\text{coarse}}$. A smoothing function, defined by $N_{\text{smooth}} < N_{\text{coarse}}$ is then utilized to estimate the slowly varying spectral background by smoothing the amplitudes of these preliminarily detected peaks. This procedure suppresses weak spectral features associated with the local background and spectral leakage, allowing the dominant spectral components to be retained. The smoothed background is then subtracted from the preliminary peak amplitudes and if the remainder is sufficiently above the local background, the peak is retained for the final target envelope fit. This data set is denoted as $P_i^{(\text{clean})}(f; \boldsymbol{p})$.

5. Comb peak extraction. The cleaned power spectrum $P_i^{(\text{clean})}(f; \boldsymbol{p})$ is then reduced to a set of detected comb peaks $\mathcal{C}_i(\boldsymbol{p}) = \left\{\left(\tilde{f}_{\text{peak}}^{(i,n)} \equiv \frac{f_{\text{peak}}^{(i,n)}}{f_{c,i}}, P_{\text{peak}}^{(i,n)}\right)\right\}_{n=1}^{N_{\text{peak}}^{(i)}}$. Here, $f_{\text{peak}}^{(i,n)}$ are the unique frequency components (from $n = 1, \ldots, N_{\text{peak}}^{(i)}$) that is normalized to the carrier frequency $f_{c,i}$. While the carrier frequency itself defines the target window $\mathcal{W}_{\text{opt}}$, it is excluded from the set $\mathcal{C}_i(\boldsymbol{p})$ to not bias the target envelope fit due to its prominence above the remainder of detected peaks.

6. Target envelope fitting and node-wise spectral loss. The target envelope $\Theta_{\text{target}}(\tilde{f}_{\text{peak}}^{(i,n)}; \boldsymbol{\theta})$ is chosen and set prior to the optimization loop. For each candidate parameter set $\boldsymbol{p}$ and node $i$, the envelope parameters $\boldsymbol{\theta}$ are fitted to the detected comb powers by least squares:

$$\boldsymbol{\theta}_i^{\star} = \arg\min_{\boldsymbol{\theta}} \left( \sum_{n=1}^{N_{\text{peak}}^{(i)}} \left[ P_{\text{peak}}^{(i,n)} - \Theta_{\text{target}}(\tilde{f}_{\text{peak}}^{(i,n)}; \boldsymbol{\theta}) \right]^2 \right). \tag{S7}$$

The target spectrum is then set as $P_{\text{target}}^{(i.n)} = \Theta_{\text{target}}(\tilde{f}_{\text{peak}}^{(i,n)}; \boldsymbol{\theta}_i^{\star})$ Now, we evaluate the normalized residual loss function which is performed for each node $i$ at each iteration of the Bayesian optimization routine:

$$\mathcal{L}_i(\boldsymbol{p}) = \frac{\sum_{n=1}^{N_{\text{peak}}^{(i)}} \left[ P_{\text{peak}}^{(i,n)} - P_{\text{target}}^{(i.n)} \right]^2}{\sum_{n=1}^{N_{\text{peak}}^{(i)}} \left[ P_{\text{peak}}^{(i,n)} - \bar{P}_{\text{peak}}^{(i,n)} \right]^2} \tag{S8}$$

where $\bar{P}_{\text{peak}}^{(i,n)} = \sum_{n=1}^{N_{\text{peak}}^{(i)}} \tilde{P}_{\text{peak}}^{(n)}(\boldsymbol{p}) / N_{\text{peak}}^{(i)}$. If set of comb peaks $\eta_i$ perfectly matches the target spectral envelope, the loss functions $\mathcal{L}$ evaluates to zero and it evaluates to unity if the identified comb peaks $\eta_i$ yield fit parameters $\boldsymbol{\theta}_i^{\star}$ that fare no better than the mean power in the target window $\mathcal{W}_{\text{opt}}$ . There are no added penalties for the spacing between the comb peaks, nor the number of comb peaks beyond the imposition that there exist a minimum number of comb peaks $N_{\text{peak}}^{(\text{minimum})} = 3$. If a given set of parameters $\boldsymbol{p}$ fail to generate the minimum number of comb peaks in the target window $\mathcal{W}_{\text{opt}}$, the loss functions $\mathcal{L}$ evaluates to a large value to discourage the optimization from exploring such regions of parameter space.

7. Node selection and Bayesian optimization. Because the output node is not prescribed a priori, the scalar objective returned for each candidate parameter set $\boldsymbol{p}$ is the minimum node-wise spectral mismatch, $\mathcal{L}(\boldsymbol{p}) = \min_{i=1,\ldots,N} \mathcal{L}_i(\boldsymbol{p})$. Steps 1-6 are repeated for $M$ iterations until the optimal set of parameters $\boldsymbol{p}_{\text{opt}} = \underset{\boldsymbol{p} \in \mathcal{P}_M}{\arg\min}\, \mathcal{L}(\boldsymbol{p})$ is obtained by the smallest observed objective loss. Here, $\mathcal{P}_M$ denotes the $M$ parameter sets evaluated throughout the optimization.

# Supplementary Note 5: NGSPICE – Tetramer: Optimized Envelopes

The optimization protocol described in Supplementary Note 4 was applied to the chain coupled nonlinear $RLC$ tetramer to realize the three distinct envelopes shown in Fig. 1(d) of the main text – exponential, flat and W-shaped. The respective target windows $\mathcal{W}_{\text{opt}} = [0.4, 1.6], [1,3]$ and $[1, 3]$ span more than an octave and are defined in reference to the dominant spectral peak $f_c$ of $443\text{ kHz}, 276\text{ kHz}$ and $267\text{ kHz}$. In each of the following cases, the optimizer identifies the ideal parameter set $\boldsymbol{p}_{\text{NGSPICE}}$ that minimizes the spectral mismatch between the simulated power spectrum and the prescribed target envelope $\Theta_{\text{target}}(\tilde{f})$ where $\tilde{f} = f/f_c$. The results for these three envelopes are shown in Figs S5-7. The power spectra are normalized to the second tallest spectral peak $\tilde{P} = P/P_{\text{2nd}}$ and are plotted with respect to the normalized frequency $\tilde{f}$ (see panels (a) of Figs. S5-7). Furthermore, all three optimized comb states exhibit well-defined frequency grids. The observed spacing between consecutive comb-teeth $\Delta f_{\text{peak}}^{(n)} = f_{\text{peak}}^{(n+1)} - f_{\text{peak}}^{(n)}$ are shown in panels (b) of Figs. S5-7 where $n = 1, \ldots, N_{\text{peak}} - 1$ represents the unique frequency components in the comb. The mean comb spacings are $\overline{\Delta f} = 23.3\text{ kHz}, 21.2\text{ kHz}$ and $33.3\text{ kHz}$, respectively.

The optimization accomplishes the task of realizing these unique and distinct envelopes by identifying the limit cycle attractor that generates the necessary distribution of spectral weights that realize $\Theta_{\text{target}}(\tilde{f})$. Panels (c) of Figs. S5-7 shows the phase space projections of the eight-dimensional state vector $\boldsymbol{X}(t; \boldsymbol{p}_{\text{NGSPICE}})$ that are constructed from the simulated nodal voltages $\boldsymbol{V}(t; \boldsymbol{p}_{\text{NGSPICE}})$ and resonant inductor currents $\boldsymbol{I}_L(t; \boldsymbol{p}_{\text{NGSPICE}})$. The exponential, flat and W-shaped envelopes demonstrate unique trajectories that have different geometries and traverse distinct regions in phase space. These trajectories repeat after a given period and thus possess a frequency. To identify this period, we evaluate the temporal recurrence of the nodal voltage vector $\boldsymbol{V}(t; \boldsymbol{p}_{\text{NGSPICE}})$ by calculating $\eta$, the time-segment reproducibility factor (see Supplementary Note 13). The period that maximizes this quantity is identified as the limit cycle period $T_{LC} = f_{LC}^{-1}$. The recovered periods for the three envelopes are $T_{LC} = 42.9\ \mu\text{s}, 47.1\ \mu\text{s}$ and $30.0\ \mu\text{s}$ and partitioning the voltage signal according to these periods yield $\eta = 0.999, 0.999$ and $0.999$, respectively (see panels (d) of Figs. S5-7). Concordantly, the recovered limit cycle frequencies $f_{LC}$ from the dynamics are $f_{LC} = 23.3\text{ kHz}, 21.2\text{ kHz}$ and $33.3\text{ kHz}$, respectively, that are in perfect agreement with the identified mean comb spacings $\overline{\Delta f}$.

The mutual phase coherence of the optimized comb states is evaluated by studying the phase relationships between the spectral components present in the time domain voltage signal of the length of the limit cycle period $T_{\text{LC}}$ (see Supplementary Note 13). Three order parameters $R^{(0)}, R^{(1)}$, and $R^{(2)}$ are calculated and the correspond to the time-segment reproducibility of the carrier-referenced, first, and second phase difference, respectively (see panels (e) of Figs. S5-7). Their corresponding median values are $(\widetilde{R^{(0)}}, \widetilde{R^{(1)}}, \widetilde{R^{(2)}}) = (0.999, 0.999, 0.999), (0.999, 0.999, 0.999),$ and $(0.999, 0.999, 0.999)$, respectively, for the exponential, flat and W-shaped envelopes. These indicate that the optimization has identified highly coherent frequency combs. Taken altogether, the well-defined frequency grids, distinct phase space projections, time-segment reproducibility factor and the mutual phase coherence establish the organized nature of the optimized comb states.

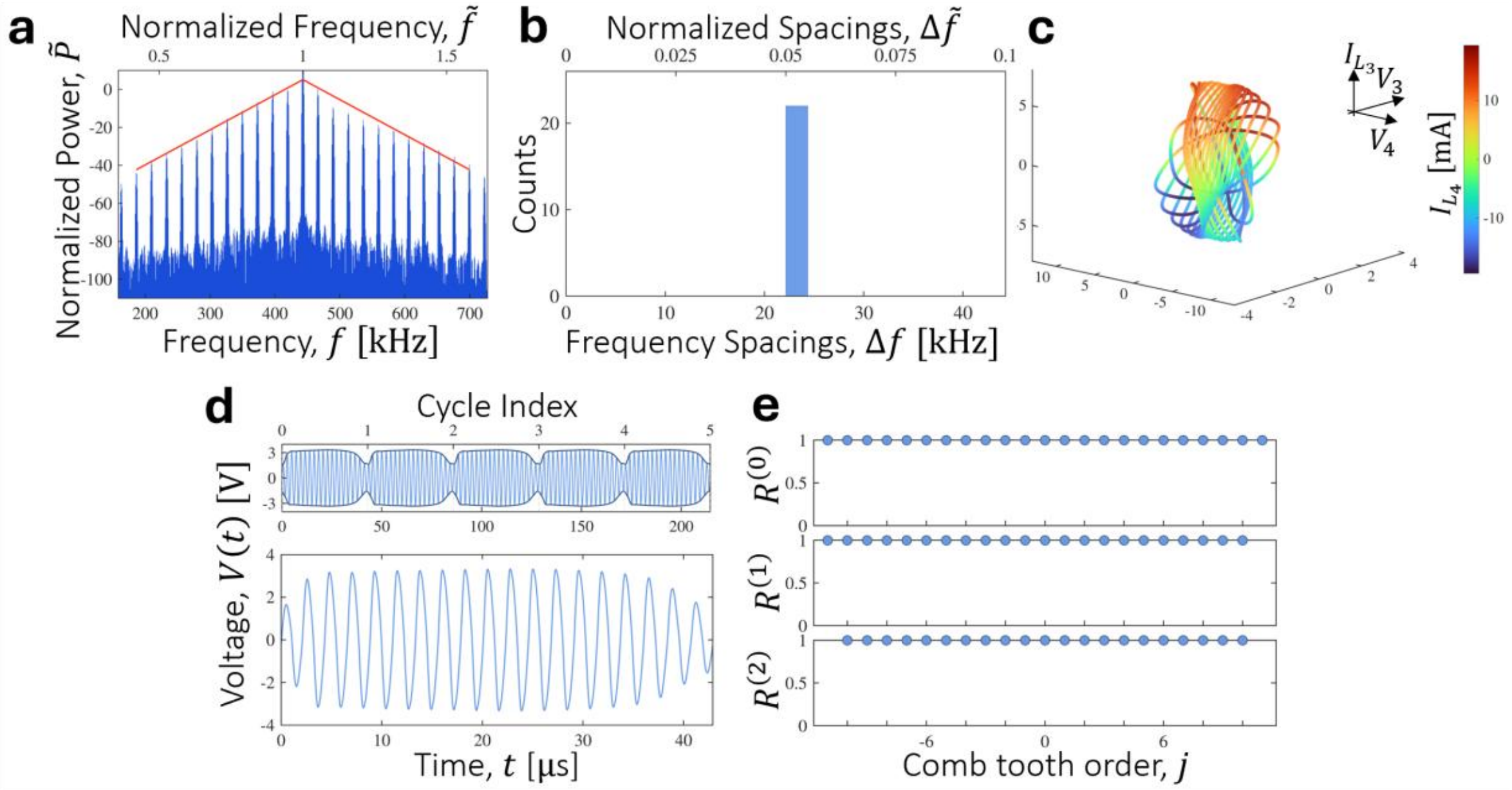

Figure S5. NGSPICE exponential envelope in the nonlinear $RLC$ tetramer. **a** Simulated power spectrum with the target exponential envelope in red. **b** Distribution of frequency spacings between consecutive comb teeth. **c** Four-dimensional phase space projection constructed from the simulated nodal voltages and resonant inductor currents of $RLC$ resonators 3 and 4. **d** Top: five consecutive recurrence periods of the recorded nodal voltage. Dark blue line indicates the waveform envelope. Bottom: The simulated voltage signal is partitioned into successive intervals of $T_{LC}$ and folded onto each other. Individual cycles are shown in light gray while their average is shown in blue. **e** Phase coherence order parameters as a function of comb-tooth order $j$ that characterizes the reproducibility of the carrier-referenced, first and second phase differences, respectively. The shaded blue region represents the 95% confidence intervals.

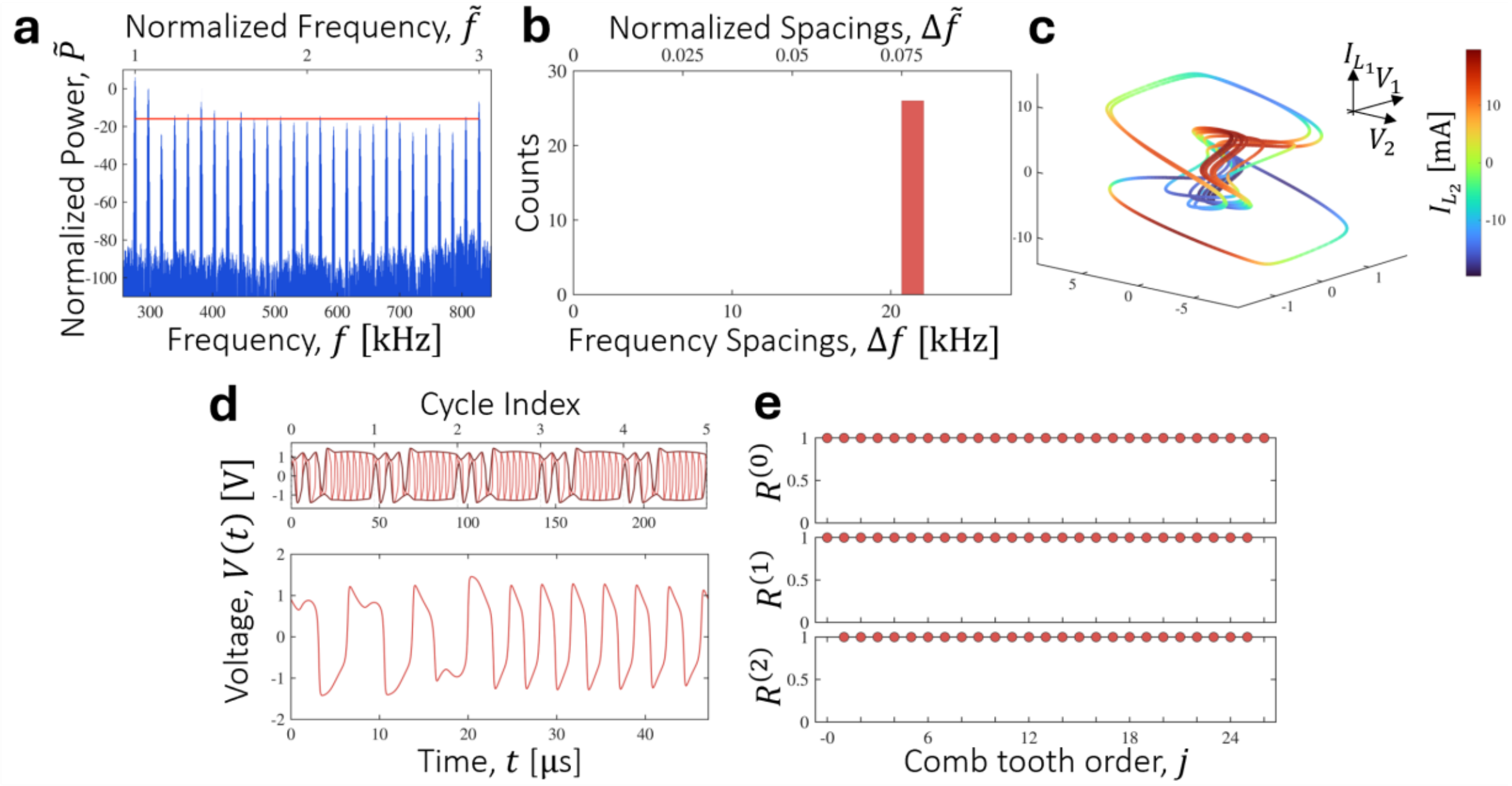

Figure S6. NGSPICE flat envelope in the nonlinear $RLC$ tetramer. **a** Simulated power spectrum with the target flat envelope in red. **b** Distribution of frequency spacings between consecutive comb teeth. **c** Four-dimensional phase space projection constructed from the simulated nodal voltages and resonant inductor currents of $RLC$ resonators 1 and 2. **d** Top: five consecutive recurrence periods of the recorded nodal voltage. Dark red line indicates the waveform envelope. Bottom: The simulated voltage signal is partitioned into successive intervals of $T_{LC}$ and folded onto each other. Individual cycles are shown in light gray while their average is shown in red. **e** Phase coherence order parameters as a function of comb-tooth order $j$ that characterizes the reproducibility of the carrier-referenced, first and second phase differences, respectively. The red region represents the 95% confidence intervals.

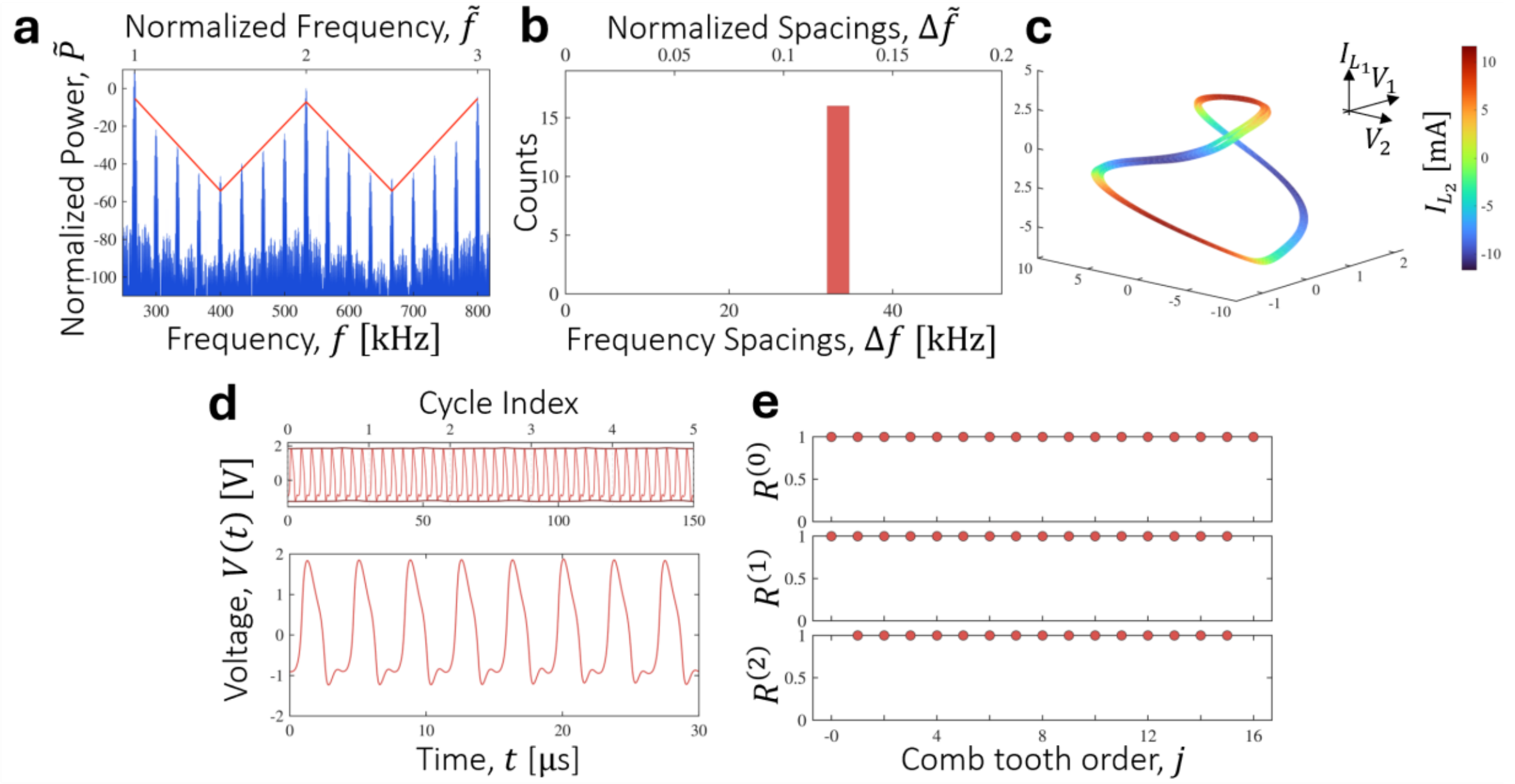

Figure S7. NGSPICE W-shaped envelope in the nonlinear $RLC$ tetramer. **a** Simulated power spectrum with the target W-shaped envelope in red. **b** Distribution of frequency spacings between consecutive comb teeth. **c** Four-dimensional phase space projection constructed from the simulated nodal voltages and resonant inductor currents of $RLC$ resonators 1 and 2. **d** Top: five consecutive recurrence periods of the recorded nodal voltage. Dark red line indicates the waveform envelope. Bottom: The simulated voltage signal is partitioned into successive intervals of $T_{LC}$ and folded onto each other. Individual cycles are shown in light gray while their average is shown in red. **e** Phase coherence order parameters as a function of comb-tooth order $j$ that characterizes the reproducibility of the carrier-referenced, first and second phase differences, respectively. The shaded red region represents the 95% confidence intervals.

## Supplementary Note 6: NGSPICE – Dimer: Optimized Envelopes

The optimization protocol implemented for the nonlinear $RLC$ tetramer described in the previous section is repeated for the nonlinear $RLC$ dimer targeting the same exponential, flat and W-shaped spectral envelopes (see Supplementary Notes 4 and 5). The results are shown in Figs. S8-10, respectively, with the identical panel structure as in Supplementary Note 5. The respective target windows $\mathcal{W}_{\text{opt}} = [0.4, 1.6], [0.1,3]$ and $[0.5, 1.5]$, span more than an octave and are defined in reference to the dominant spectral frequencies of $f_c = 226 \text{ kHz}, 248 \text{ kHz}$ and $154 \text{ kHz}$. The mean comb spacings are $\overline{\Delta f} = 10.7 \text{ kHz}, 35.4 \text{ kHz}$ and $9.1 \text{ kHz}$, respectively. The state vector $\boldsymbol{X}(t; \boldsymbol{p}_{\text{NGSPICE}})$ is four-dimensional in the case of the dimer, and the complete phase space trajectories are shown in panels (c) of Figs. S8-10. The identified limit cycle periods are $T_{LC} = 93.1 \text{ μs}, 28.2 \text{ μs}$ and $110.1 \text{ μs}$ that yielded $\eta = 0.999, 0.999$ and $0.999$, respectively. These limit cycle frequencies identified from the time-domain agree exactly with the mean comb spacings with $f_{LC} = 10.7 \text{ kHz}, 35.4 \text{ kHz}$ and $9.1 \text{ kHz}$, respectively. Lastly, the median phase coherence order parameters are found to be $\left(\widetilde{R^{(0)}}, \widetilde{R^{(1)}}, \widetilde{R^{(2)}}\right) = (0.999, 0.999, 0.999), (0.999, 0.999, 0.999),$ and $(0.999, 0.999, 0.999)$, respectively. Just as in the case of the nonlinear $RLC$ tetramer, the nonlinear $RLC$ dimer supports equally organized comb states despite featuring different optimization windows and control parameter spaces.

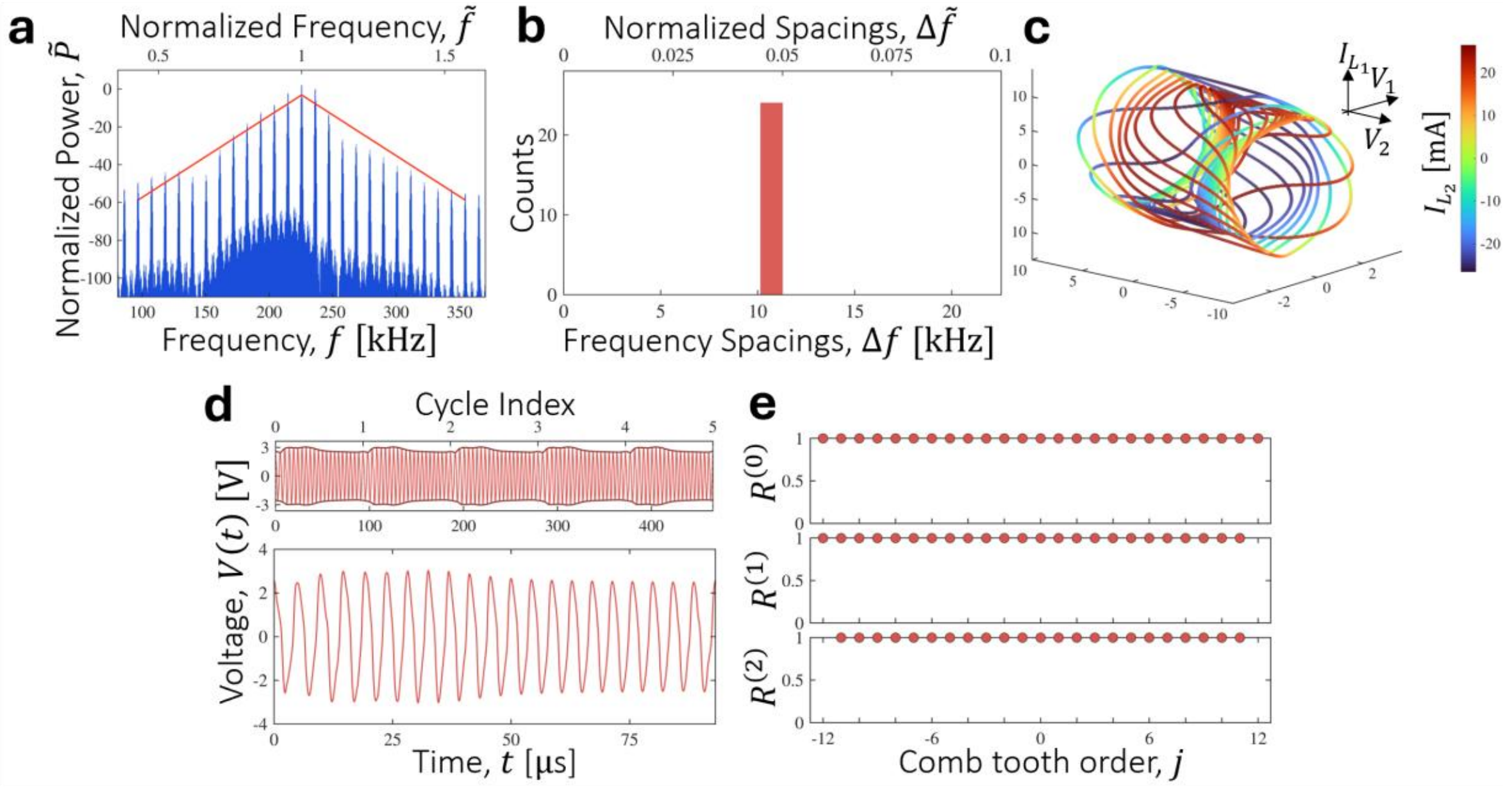

Figure S8. NGSPICE exponential envelope in the nonlinear $RLC$ dimer. **a** Simulated power spectrum with the target exponential envelope in red. **b** Distribution of frequency spacings between consecutive comb teeth. **c** Four-dimensional phase space trajectory constructed from the simulated nodal voltages and resonant inductor currents. **d** Top: five consecutive recurrence periods of the recorded nodal voltage. Dark red line indicates the waveform envelope. Bottom: The simulated voltage signal is partitioned into successive intervals of $T_{LC}$ and folded onto each other. Individual cycles are shown in light gray while their average is shown in red. **e** Phase coherence order parameters as a function of comb-tooth order $j$ that characterizes the reproducibility of the carrier-referenced, first and second phase differences, respectively. The shaded blue region represents the 95% confidence intervals.

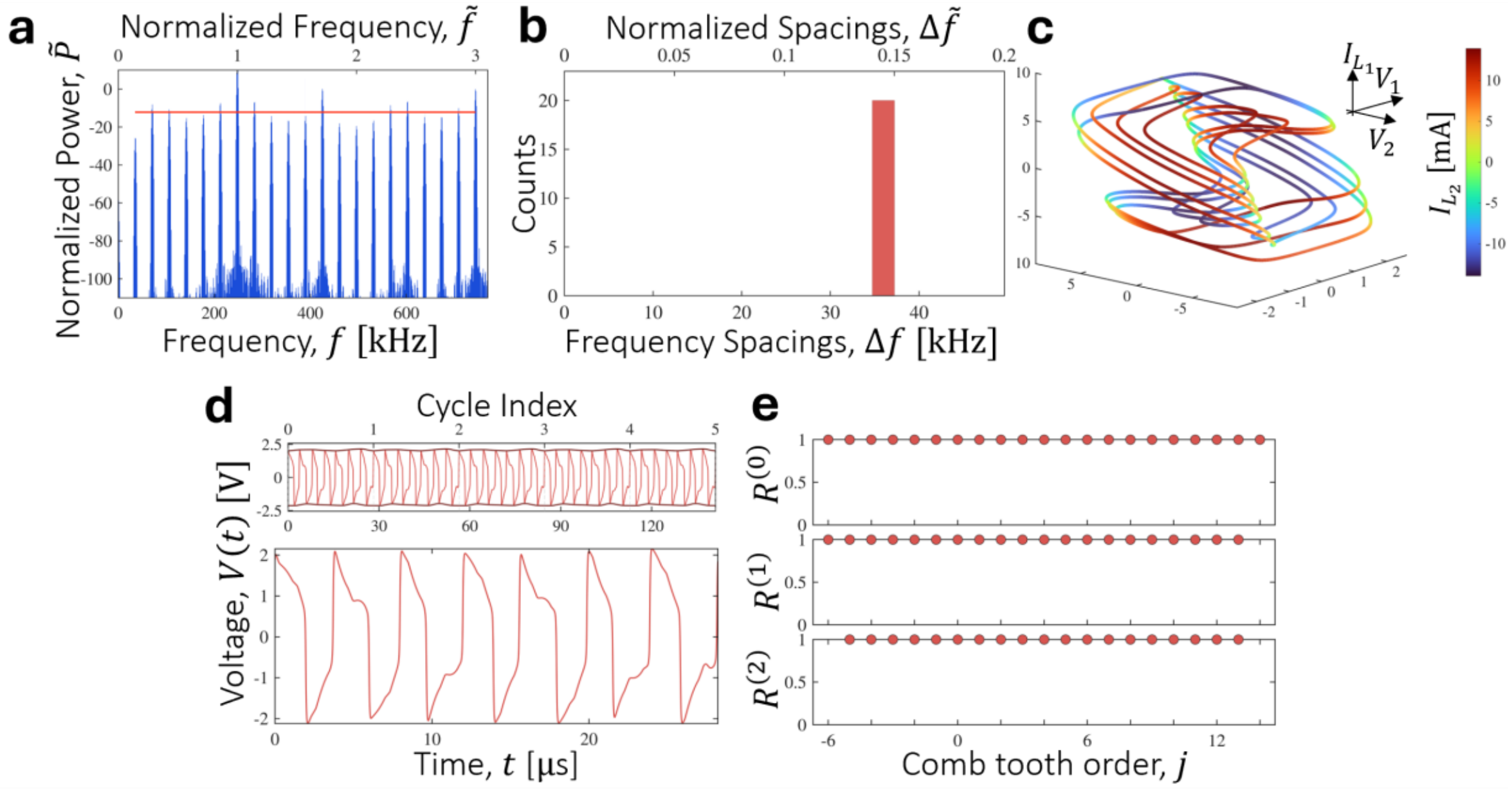

Figure S9. NGSPICE flat envelope in the nonlinear $RLC$ dimer. **a** Simulated power spectrum with the target flat envelope in red. **b** Distribution of frequency spacings between consecutive comb teeth. **c** Four-dimensional phase space trajectory constructed from the simulated nodal voltages and resonant inductor currents. **d** Top: five consecutive recurrence periods of the recorded nodal voltage. Dark red line indicates the waveform envelope. Bottom: The simulated voltage signal is partitioned into successive intervals of $T_{LC}$ and folded onto each other. Individual cycles are shown in light gray while their average is shown in red. **e** Phase coherence order parameters as a function of comb-tooth order $j$ that characterizes the reproducibility of the carrier-referenced, first and second phase differences, respectively. The shaded blue region represents the 95% confidence intervals.

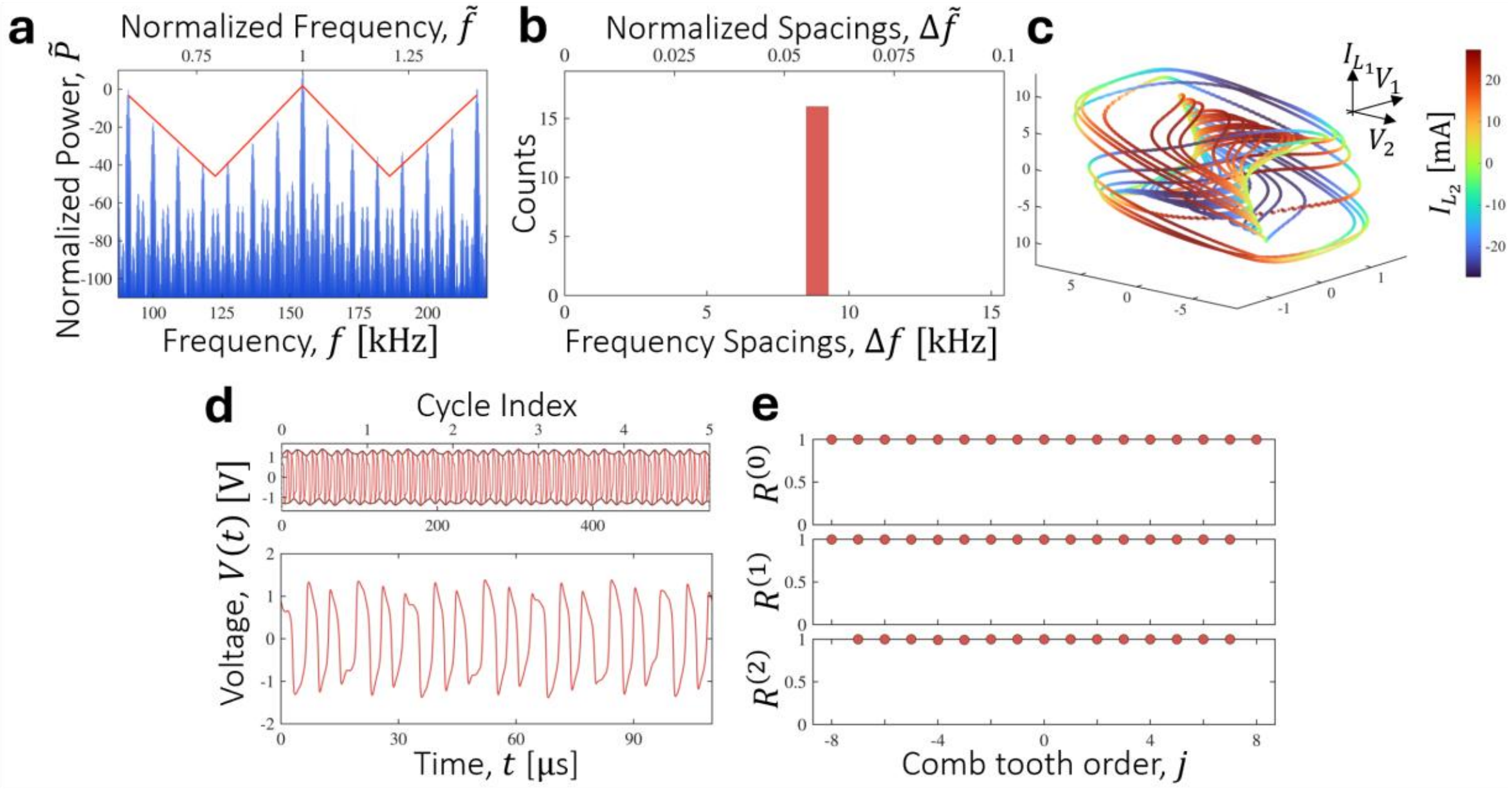

Figure S10. NGSPICE W-shaped envelope in the nonlinear $RLC$ dimer. **a** Simulated power spectrum with the target W-shaped envelope in red. **b** Distribution of frequency spacings between consecutive comb teeth. **c** Four-dimensional phase space trajectory constructed from the simulated nodal voltages and resonant inductor currents. **d** Top: five consecutive recurrence periods of the recorded nodal voltage. Dark red line indicates the waveform envelope. Bottom: The simulated voltage signal is partitioned into successive intervals of $T_{LC}$ and folded onto each other. Individual cycles are shown in light gray while their average is shown in red. **e** Phase coherence order parameters as a function of comb-tooth order $j$ that characterizes the reproducibility of the carrier-referenced, first and second phase differences, respectively. The shaded blue region represents the 95% confidence intervals.

# Supplementary Note 7: NGSPICE – Tetramer: Initial Condition Analysis

The optimized comb states of the nonlinear $RLC$ tetramer shown in both Fig. 1(d) of the main text and Supplementary Note 5 correspond to distinct phase space geometries associated with the exponential, flat, and W-shaped spectral envelopes. These phase space projections are representative of the full eight-dimensional state space $\boldsymbol{X}(t; \boldsymbol{p}_{\mathrm{NGSPICE}})$. To examine the attracting nature of these trajectories and their robustness to initial condition variations, we repeat the NGSPICE simulations at each optimized parameter configuration $\boldsymbol{p}_{\mathrm{NGSPICE}}$ whilst initializing the nonlinear $RLC$ tetramer at different points of $\boldsymbol{X}(t = 0; \boldsymbol{p}_{\mathrm{NGSPICE}})$. The differently colored shapes in Fig. S11(a) denote the differing starting points and the initial state vector is defined as $\boldsymbol{X}(0) = \left[V_1(0), \ldots, V_4(0); I_{L_1}(0), \ldots, I_{L_4}(0)\right]^T$.Despite their differing initial conditions, the trajectories collapse onto the same phase space geometry for each of the three optimized spectral envelopes. This behavior demonstrates that the periodic attractors seen in Fig. 1(d) and in Supplementary Note 5 represent attracting limit cycle states.

Subsequently, we examine how variations in the initial conditions affect the spectral mismatch $\mathcal{L}(\boldsymbol{p}_{\mathrm{NGSPICE}})$ with the prescribed target envelopes $\Theta_{\mathrm{target}}(\tilde{f})$ described in Supplementary Note 4. Keeping the optimized circuit parameters $\boldsymbol{p}_{\mathrm{NGSPICE}}$ fixed, we sample a three-dimensional volume of $N_{\mathrm{volume}} = 11^3 = 1331$ points of initial conditions within the eight-dimensional state space $\boldsymbol{X}(t; \boldsymbol{p}_{\mathrm{NGSPICE}})$ of the nonlinear $RLC$ tetramer. The values of $V_1, V_2 \in [-2,2]\ \mathrm{V}$ and $I_{L_1} \in [-10,10]\ \mathrm{mA}$ were sampled with 11 points each while every other initial condition value was held constant at zero. At each sampled initial state, the evolution of the system is integrated within NGSPICE, and the resulting steady state is transformed into the frequency domain, and its spectral envelope is evaluated for its spectral mismatch $\mathcal{L}(\boldsymbol{p}_{\mathrm{NGSPICE}})$ with the prescribed target envelope $\Theta_{\mathrm{target}}(\tilde{f})$. To quantify the variation in spectral mismatch $\mathcal{L}(\boldsymbol{p}_{\mathrm{NGSPICE}})$ across the sampled initial condition volume, we calculate the relative spectral loss as $\tilde{\mathcal{L}}^{(r)}(\boldsymbol{p}_{\mathrm{NGSPICE}}) = \mathcal{L}^{(r)}(\boldsymbol{p}_{\mathrm{NGSPICE}})/\mathcal{L}_{\mathrm{volume}}$ where $\mathcal{L}_{\mathrm{volume}}$ is the mean spectral mismatch across the $N_{\mathrm{volume}}$ sampled initial conditions. This quantity is defined as $\mathcal{L}_{\mathrm{volume}} = (1/\mathrm{N}_{\mathrm{volume}}) \sum_{r=1}^{N_{\mathrm{volume}}} \mathcal{L}^{(r)}(\boldsymbol{p}_{\mathrm{NGSPICE}})$ and $r = 1, \ldots, N_{\mathrm{volume}}$ is the voxel number. A value of $\tilde{\mathcal{L}}^{(r)}(\boldsymbol{p}_{\mathrm{NGSPICE}}) = 1$ indicates that the $r$-th initial condition coincides with the mean spectral loss value $\mathcal{L}_{\mathrm{volume}}$ of the cube. Consequently, a spatially uniform distribution of the relative spectral loss around unity indicates that the spectral mismatch is largely insensitive to variations in initial conditions within the sampled volume. These results are shown in Fig. S11(b). The W-shaped envelope features spatial uniformity across the cube whereas the exponential and flat envelopes feature a mostly uniform cube with certain regions in which the initial conditions alter the evaluated spectral loss $\mathcal{L}(\boldsymbol{p}_{\mathrm{NGSPICE}})$. All in all, the convergence of the phase space trajectories and the characterization of the spectral mismatch over the initial condition cube indicate the robustness of the optimized tetramer comb states.

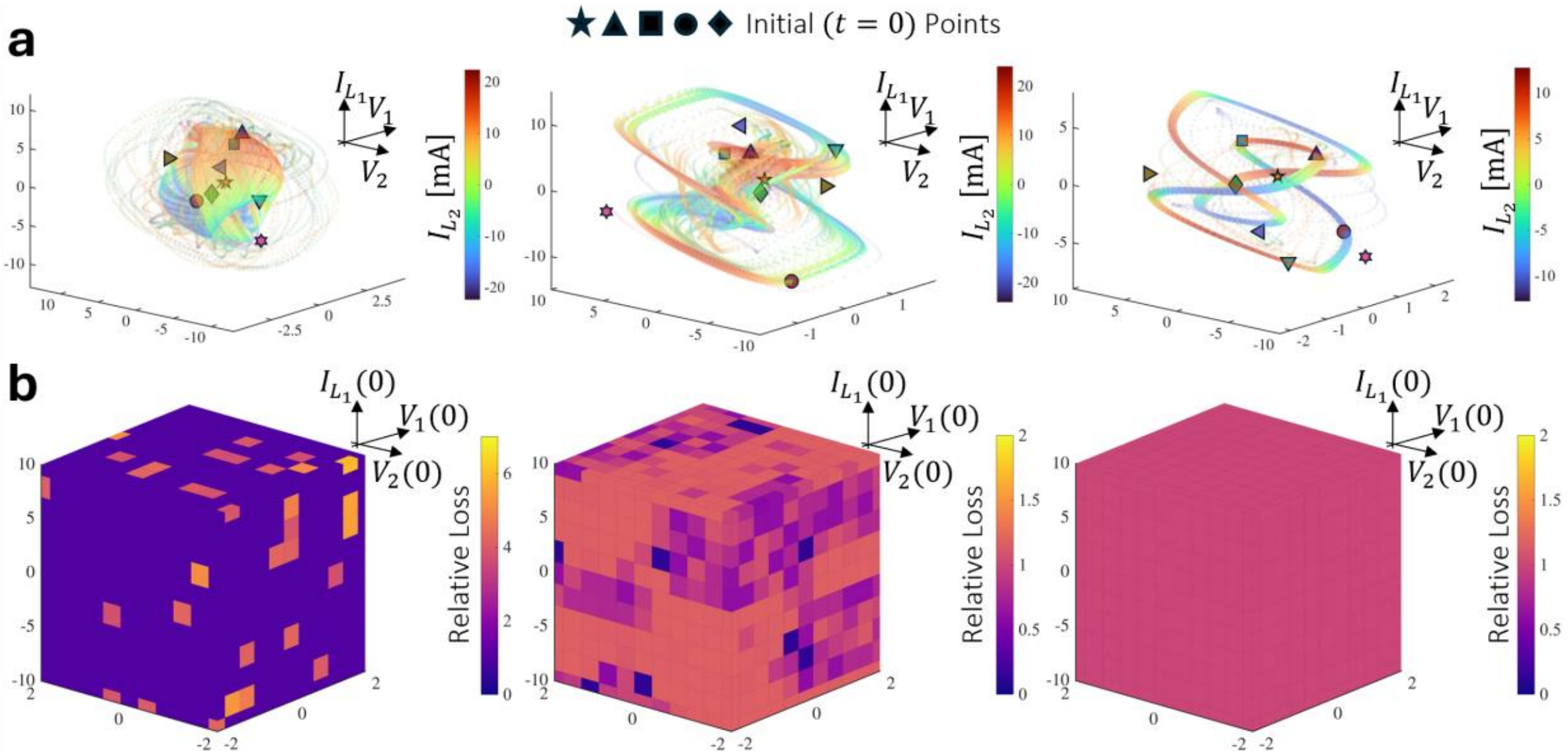

Figure S11. Initial condition robustness of the optimized comb states in the nonlinear $RLC$ tetramer. The columns correspond to the exponential, flat and W-shaped envelopes shown in Supplementary Note 5, respectively. **a** Phase space projection of trajectories obtained from NGSPICE simulations initialized at ten different points in phase space at $t = 0$, indicated by differently shaped markers. The circuit parameters are held constant at the optimized comb state values. **b** Relative spectral mismatch volumes obtained by varying the initial conditions while keeping the circuit parameters constant. Each voxel of the cube corresponds to a sampled initial condition value at $t = 0$ that has the relative spectral mismatch represented by the color.

# Supplementary Note 8: NGSPICE – Dimer: Initial Condition Analysis

The initial condition analysis described in Supplementary Note 7 is repeated for the optimized comb states of the nonlinear $RLC$ dimer shown in Supplementary Note 6 (see Figs. S8-10). Unlike the tetramer, the state space of the nonlinear $RLC$ dimer is four-dimensional. Therefore, the complete phase space dynamics can be observed. Fig. S12 shows the initial condition analysis performed for the exponential, flat and W-shaped envelopes, respectively. The phase space trajectories in Fig. S12(a) are obtained from ten different initial conditions of $\boldsymbol{X}(0) = \left[V_1(0), V_2(0); I_{L_1}(0), I_{L_2}(0)\right]^T$ at the optimized parameter configurations of $\boldsymbol{p}_{\mathrm{NGSPICE}}$. Like the nonlinear $RLC$ tetramer, trajectories initialized at different points in phase space approach their respective limit cycle states. Fig. S12(b) shows the complementary initial condition volume analysis performed in Supplementary Note 7. Notably, the optimized comb states in the dimer demonstrate greater spatial uniformity in the relative spectral loss $\tilde{\mathcal{L}}^{(r)}(\boldsymbol{p}_{\mathrm{NGSPICE}})$ across the sampled initial condition volume as compared to the tetramer comb states. This indicates a reduced sensitivity of the spectral mismatch to variations of initial conditions. Altogether, these indicate that, like the optimized tetramer comb states, the comb states of the dimer correspond to attracting limit cycles and they are robust to initial condition variations for both the phase space dynamics and the spectral mismatch evaluation.

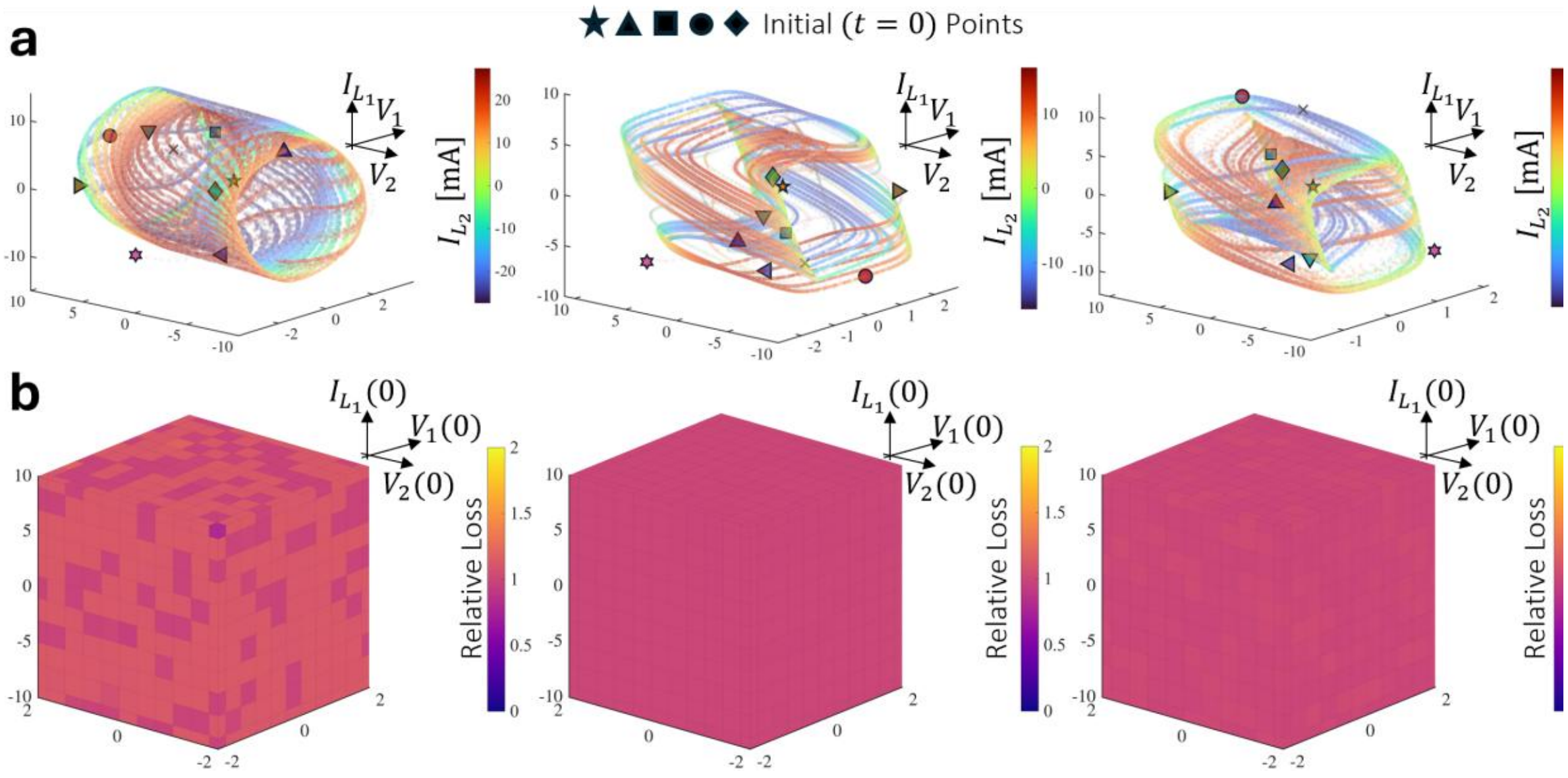

Figure S12. Initial condition robustness of the optimized comb states in the nonlinear $RLC$ dimer. The columns correspond to the exponential, flat and W-shaped envelopes shown in Supplementary Note 6, respectively. **a** Phase space projection of trajectories obtained from NGSPICE simulations initialized at ten different points in phase space at $t = 0$, indicated by differently shaped markers. The circuit parameters are held constant at the optimized comb state values. **b** Relative spectral mismatch volumes obtained by varying the initial conditions while keeping the circuit parameters constant. Each voxel of the cube corresponds to a sampled initial condition value at $t = 0$ that has the relative spectral mismatch represented by the color.

# Supplementary Note 9: Experiment – Tetramer: U-shaped Envelope

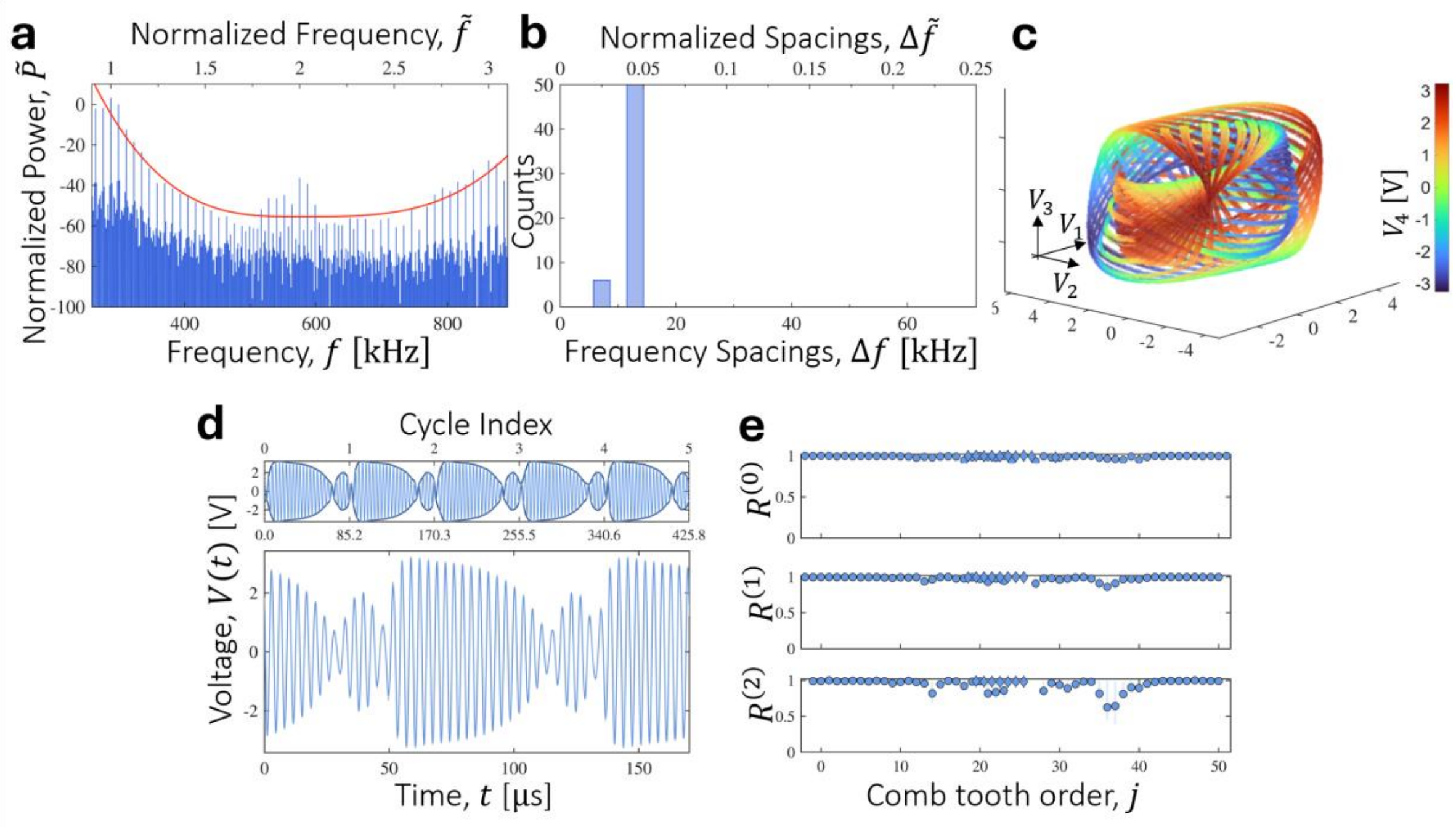

Figure S13. Experimental U-shaped envelope in the nonlinear $RLC$ tetramer. **a** Experimentally measured power spectra with the target U-shaped envelope in red. **b** Distribution of comb teeth spacing. **c** Voltage-only phase space projections constructed directly from the measured nodal voltages of the nonlinear $RLC$ tetramer, $\boldsymbol{V}(t)$ **d** Top: five consecutive recurrence periods of the measured nodal voltage. Dark blue line indicates the waveform envelope. Bottom: The full $T = 1\ ms$ measured voltage is partitioned into successive intervals of $T_{LC}$ and folded onto each other. Individual cycles are shown in light gray while their average is shown in blue. **e** Phase coherence order parameters as a function of comb-tooth order $j$ that are averaged across many limit cycle periods. From top to bottom, $R^{(0)}$ describes the cycle-to-cycle reproducibility of each comb tooth’s phase relative to the carrier, $R^{(1)}$ describes the reproducibility of the adjacent comb teeth phase differences, and $R^{(2)}$ describes the reproducibility of the second phase difference across three neighboring comb teeth. Values that approach unity indicate stable phase relationships across limit cycle periods. The shaded blue region represents the 95% confidence intervals. Blue circles denote the primary spectral family, and the blue diamonds denote the secondary spectral family.

Aside from the exponential, flat and W-shaped spectral envelopes reported in Fig. 2 of the main text, other frequency envelopes were realized as well. Fig. S13(a), shows an optimized U-shaped envelope, from $RLC$ node 3 that is centered at $2f_c$ in the target window $\mathcal{W}_{\text{opt}} = [1,3]$ that spans 1.5 octaves where $f_c$ is the dominant spectral frequency. As shown in Fig. S13(a), this target directly contrasts with the W-shaped envelope reported in the right column of Fig. 2(a): whereas the W-shaped envelope enhances spectral weight near the central region of $2f_c$, the U-shaped envelope suppresses it while increasing spectral power near the lower and upper edges of the target window. The voltage-only phase space projection confirms a distinct phase space geometry as shown in Fig. S13(c). Additionally, the U-shaped target was designed with a power-law envelope, in contrast to the exponential slopes used for the W-shape envelope.

Fig. S13 (b) shows the comb tooth spacing observed. Interestingly, this U-shaped comb features two distinct spacings. The primary comb spacing population occurs and $\overline{\Delta f_p} = 11.74 \text{ kHz}$ whlist the secondary spacing population is approximately half of that at $\overline{\Delta f_s} = 5.87 \text{ kHz}$. These secondary components correspond to approximately half-integer sites of the primary comb lattice $f_j = f_c + j\Delta f$ where now $j$ appears to be no longer restricted to $\mathbb{Z}$. This can be seen in Fig. S13(d) where the top panel shows $5$ successive periods in terms that correspond to the primary comb spacing with period $T_p = 1/\Delta f_p$. However, the waveform only reproduces itself perfect every $2T_p$ as shown in the bottom panel, producing $\eta = 0.9906$ (see Supplementary Note 13) and it explains the presence of the half-integer of $j$ peaks as $\Delta f_s = T_s^{-1} = \left(2T_p\right)^{-1}$. The phase coherence order parameters shown in Fig. S13(e) are divided into their integer (blue circles) and half-integer spectral populations (blue diamonds) of the limit cycle period. In the optimized target window, we have that $\left(\tilde{R}_p^{(0)}, \tilde{R}_p^{(1)}, \tilde{R}_p^{(2)}\right) = (0.995, 0.993, 0.981)$ and $\left(\tilde{R}_s^{(0)}, \tilde{R}_s^{(1)}, \tilde{R}_s^{(2)}\right) = (0.996, 0.996, 0.983)$, for the integer and half-integer families, respectively. Altogether, these results demonstrate the U-shaped envelope, like those reported in the main text, represents a highly organized comb state.

# Supplementary Note 10: Experiment – Tetramer: Hyperbolic Secant Envelope

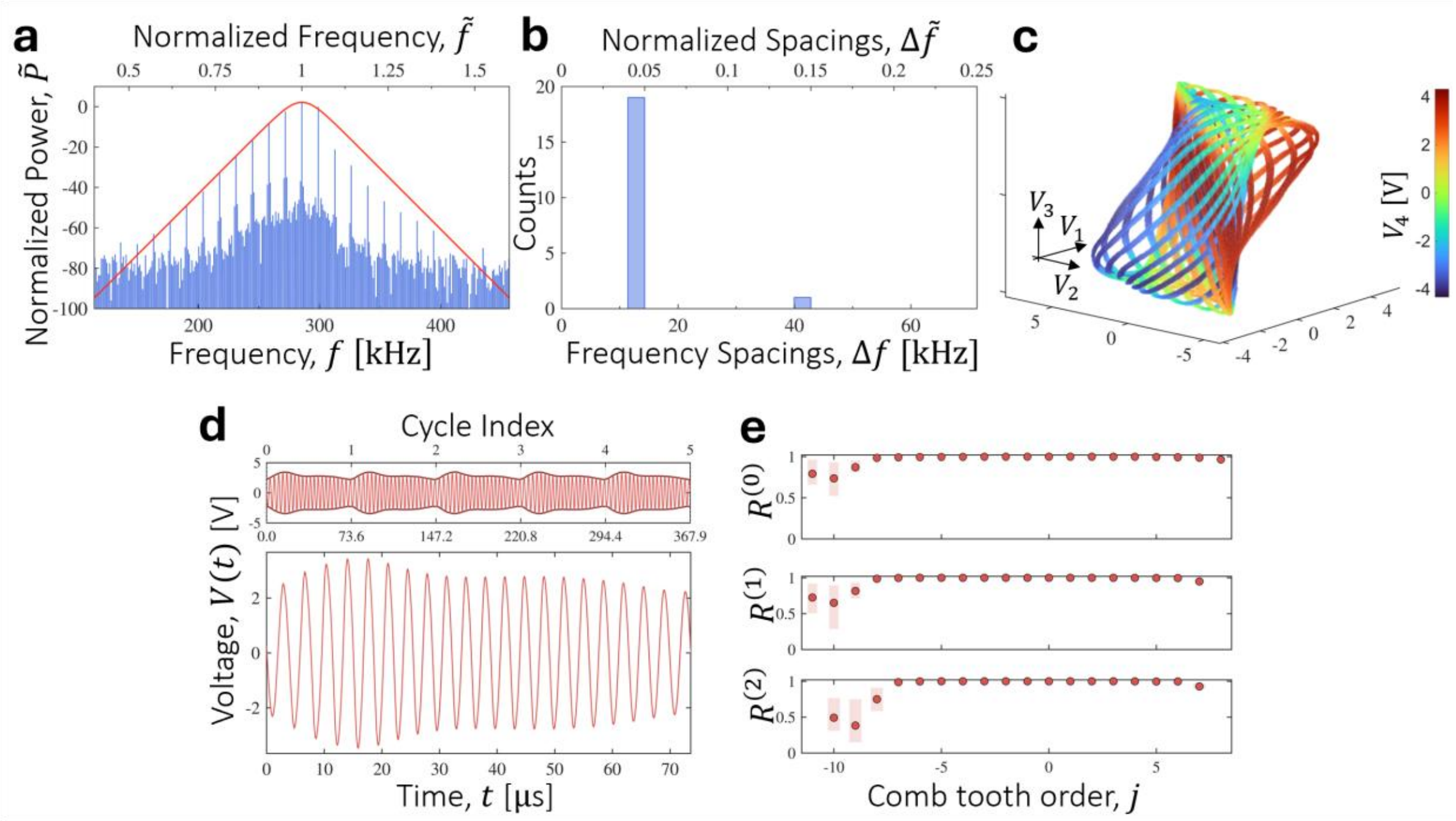

Figure S14. Experimental hyperbolic secant-squared envelope in the nonlinear $RLC$ tetramer. **a** Experimentally measured power spectra with the target hyperbolic secant-squared envelope in red. **b** Distribution of comb teeth spacing. **c** Voltage-only phase space projections constructed directly from the measured nodal voltages of the nonlinear $RLC$ tetramer, $\boldsymbol{V}(t)$ **d** Top: five consecutive recurrence periods of the measured nodal voltage. Dark red line indicates the waveform envelope. Bottom: The full $T = 1\ ms$ measured voltage is partitioned into successive intervals of $T_{LC}$ and folded onto each other. Individual cycles are shown in light gray while their average is shown in red. **e** Phase coherence order parameters as a function of comb-tooth order $j$ that are averaged across many limit cycle periods. From top to bottom, $R^{(0)}$ describes the cycle-to-cycle reproducibility of each comb tooth’s phase relative to the carrier, $R^{(1)}$ describes the reproducibility of the adjacent comb teeth phase differences, and $R^{(2)}$ describes the reproducibility of the second phase difference across three neighboring comb teeth. Values that approach unity indicate stable phase relationships across limit cycle periods. The shaded red region represents the 95% confidence intervals.

A hyperbolic secant-squared target spectral envelope of the experimental $RLC$ tetramer from node 1 is shown in Figure S14(a) over the target window $\mathcal{W}_{\text{opt}} = [0.5,1.5]$ that spans $1.5$ octaves where $f_c$ is the carrier frequency. This is the same target window utilized for the exponential envelope in Fig. 2(a) but now it features a faster decline from the central $f_c$ as opposed to the exponential fall off to the noise floor at $-80$ dB. This comb state features uniform spacing between the spectral components as shown in Fig. S14(b). The resulting voltage-only phase space geometry (Fig S14(c)) is distinct from the exponential envelope as it now features distinct orbiting trajectories as opposed to the tubular phase space object observed in Fig. 2(b). Unlike the U-shaped envelope, this hyperbolic secant-squared envelope features no half-integer spacing as its frequency lattice determined from $f_j = f_c + j\Delta f$ features only integer values of $j$. The recovered limit cycle frequency, determined by both the comb spacing and the recurrent period of the time domain signal occurs at $\Delta f = 13.58$ kHz and $T_{LC} = 73.6$ μs is slightly different from the exponential envelope. This further demonstrates that this comb state is a distinct nonlinear state from the exponential comb state. Furthermore, the reproducibility factor, shown in Fig. S14(d) of the time-domain signal is $\eta = 0.9987$ indicates that there are almost no fluctuations in the time-domain signal between various cycles $k$ that are partitioned according to $T_{LC}$. Within the target window $\mathcal{W}_{\text{opt}}$ the phase coherence metrics (see Fig. S14(e)) recover a highly coherent comb state as $\left(\widetilde{R^{(0)}}, \widetilde{R^{(1)}}, \widetilde{R^{(2)}}\right) = (0.997, 0.999, 0.999)$. While the spectral plot resembles the exponential comb state reported in the left column of Figure 2(a) of the main text, the distinct spacing, phase space geometry and the phase coherence order parameters collectively establish that this envelope represents another highly organized comb state.

# Supplementary Note 11: NGSPICE – Tetramer: Noise Analysis

To assess how broadband, additive noise affects the optimized comb states of the nonlinear $RLC$ tetramer reported in Fig. 1(d) of the main text, Johnson-Nyquist noise $V_{\text{Noise}}^{(\text{JN})} = \sqrt{4k_BTR_mB}$ is incorporated (see Supplementary Note 3). The effective root-mean square (RMS) amplitudes simulated for each optimized comb state were $V_{\text{Noise}}^{(\text{JN})} \approx 1\ \mu\text{V}, 50\ \mu\text{V}$ and $1\ \text{mV}$. The methods of noise analysis via the level spacing statistics and the Allan deviation (see Methods) follow the experimental methodology with $N_{\text{acq}} = 5{,}000$, $N_b = 5$, and $N_q = 1{,}000$. The results for the optimized parameter sets $\boldsymbol{p}_{\text{NGSPICE}}$ associated with the exponential, flat and W envelopes are shown in Figs. S15-17, respectively.

We find that across all three optimized comb states, increasing the effective noise temperature raises the spectral background, whilst the dominant spectral components and their characteristic target envelopes remain identifiable (left columns of Figs. S15-17). Across all noise strengths for all spectral envelopes, the level spacing distribution $P(s)$ (see Methods) remain predominantly concentrated across $s = 1$ indicating spectral rigidity of the frequency grid (see middle columns of Figs. S15-S17). As seen in the experimental results reported in Fig. 3(a) of the main text, the departure from the ideal equidistant spacing is quantified by the RMS deviation of the normalized spacing from unity $\sigma_s = \sqrt{\langle (s-1)^2 \rangle}$. As the noise amplitude increases from $1\ \mu\text{V}$ to $1\ \text{mV}$, $\sigma_s$ increases minimally for the exponential and flat comb states from $\sigma_s = 2.24 \times 10^{-4}$ to $2.37 \times 10^{-4}$ and from $\sigma_s = 4.12 \times 10^{-6}$ to $5.45 \times 10^{-5}$, respectively. Meanwhile the value of $\sigma_s$ stays approximately constant at a higher relative value of $2 \times 10^{-2}$ for the W-shaped envelope. The mean comb spacing distribution $P(\overline{\Delta f})$ also remains highly concentrated across $N_{\text{acq}} = 5{,}000$ noisy realizations (see insets of the middle columns of Figs. S15-S17). The distribution remains centered at approximately $\overline{\Delta f} = 23.3\ \text{kHz}, 21.2\ \text{kHz}$ and $33.3\ \text{kHz}$, respectively for the exponential, flat and W-shaped envelopes – the observed mean spacings in the noiseless simulations reported in Supplementary Note 5. While the characteristic mean comb spacing remains unchanged, the standard deviations of the distributions $\sigma_{\overline{\Delta f}}$ increase from $0.093\ \text{Hz}$ to $1.223\ \text{Hz}$, $0.001\ \text{Hz}$ to $0.029\ \text{Hz}$, and $2.343\ \text{Hz}$ to $2.956\ \text{Hz}$, respectively between the smallest and largest RMS noise amplitude.

The corresponding fractional Allan deviations $\sigma_A(\tau)$ as a function of averaging time $\tau$ are shown in the right columns of Figs. S15-S17 (see Methods). This quantity quantifies the temporal stability of the frequency comb upon subsequent temporal acquisitions. The stability of the mean comb spacing associated with each target spectral envelope is tracked, and we find that the fluctuations of the mean comb spacing $\overline{\Delta f^{(r)}}$ averages down with increasing averaging intervals for all noise amplitudes. This $\tau^{-1/2}$ behavior of $\sigma_A(\tau)$ is characteristic of white frequency noise – which is also observed in the experimental results seen in Fig. 3(b) of the main text. Whilst the fractional Allan deviation values obtained numerically are generally smaller than those observed experimentally, suggesting that additional noise sources such as instrumentation noise are not fully captured by the incorporation of Johnson–Nyquist noise, the numerical and experimental results exhibit similar scaling behavior. Taken altogether, the level spacing distributions, mean comb spacing fluctuations and fractional Allan deviation analysis support the spectral rigidity of the optimized comb states and demonstrate that the temporal fluctuations in their characteristic comb spacings continue to average down with increasing averaging intervals.

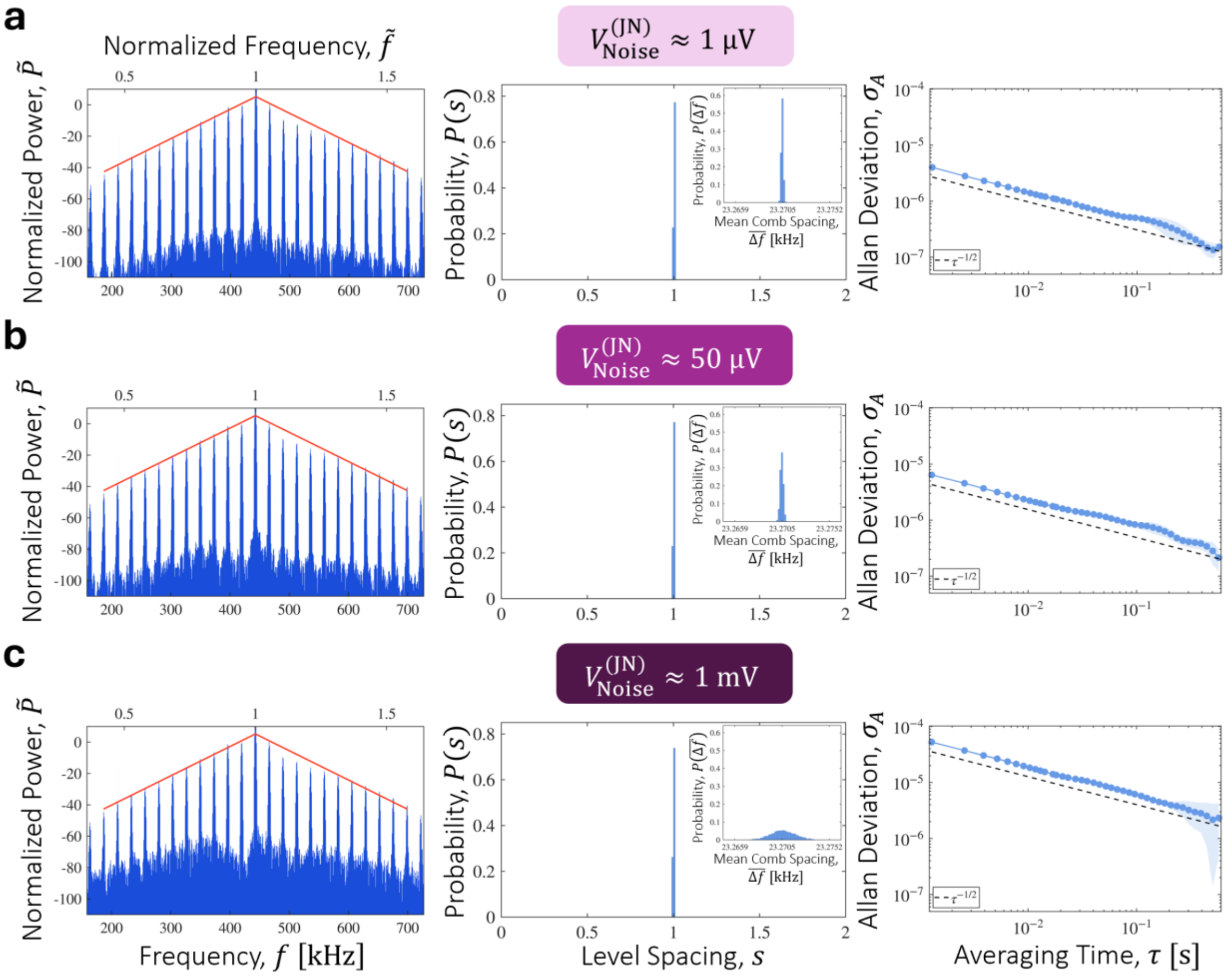

Figure S15. Noise analysis of the exponential envelope in the nonlinear $RLC$ tetramer. Left: Rows **a-c** corresponds to increasing effective noise temperatures of $300K, 10^5K$ and $10^7K$ that yield Johnson-Nyquist noise amplitudes of $V_{Noise}^{(JN)} \approx 1\ \mu V, 50\ \mu V$ and $1\ mV$, respectively. Left column: representative power spectra normalized to the second tallest spectral peak within the target window $\mathcal{W}_{opt}$ with $\tilde{P} = P/P_{2nd}$. The target envelope is shown in red. Middle column: level spacing distribution $P(s)$ of the detected comb spacings obtained from $N_{acq} = 5{,}000$ repeated acquisitions at the optimized parameter set $\boldsymbol{p}_{NGSPICE}$. Inset shows the corresponding distribution of the mean comb spacing $P(\overline{\Delta f})$ across repeated acquisitions $N_{acq}$. Right column: fractional Allan deviation $\sigma_A(\tau)$ of the mean comb spacing reported versus the averaging time $\tau$. It is calculated from the same acquisition ensemble $N_{acq}$, partitioned into $N_b = 5$ sequential measurement batches of $N_q^{(NGSPICE)} = 1{,}000$ acquisitions. The black dashed line indicates a $\tau^{-1/2}$ reference scaling and the shaded region indicate a $\pm 1$ standard deviation.

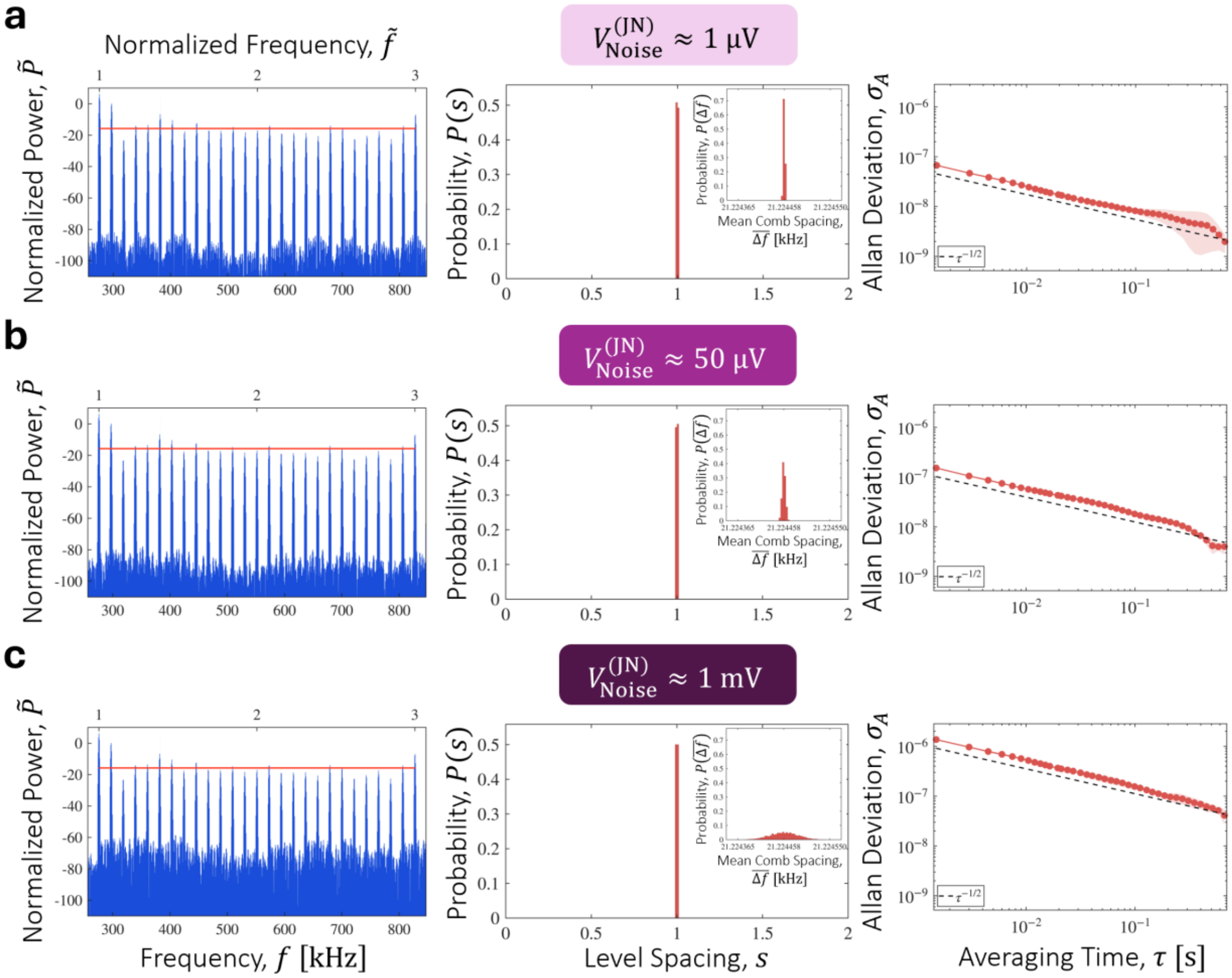

Figure S16. Noise analysis of the flat envelope in the nonlinear $RLC$ tetramer. Left: Rows **a-c** corresponds to increasing effective noise temperatures of $300K, 10^5K$ and $10^7K$ that yield Johnson-Nyquist noise amplitudes of $V_{Noise}^{(JN)} \approx 1\ \mu V, 50\ \mu V$ and $1\ mV$, respectively. Left column: representative power spectra normalized to the second tallest spectral peak within the target window $\mathcal{W}_{opt}$ with $\tilde{P} = P/P_{2nd}$. The target envelope is shown in red. Middle column: level spacing distribution $P(s)$ of the detected comb spacings obtained from $N_{acq} = 5{,}000$ repeated acquisitions at the optimized parameter set $\boldsymbol{p}_{NGSPICE}$. Inset shows the corresponding distribution of the mean comb spacing $P(\overline{\Delta f})$ across repeated acquisitions $N_{acq}$. Right column: fractional Allan deviation $\sigma_A(\tau)$ of the mean comb spacing reported versus the averaging time $\tau$. It is calculated from the same acquisition ensemble $N_{acq}$, partitioned into $N_b = 5$ sequential measurement batches of $N_q^{(NGSPICE)} = 1{,}000$ acquisitions. The black dashed line indicates a $\tau^{-1/2}$ reference scaling and the shaded region indicate a $\pm 1$ standard deviation.

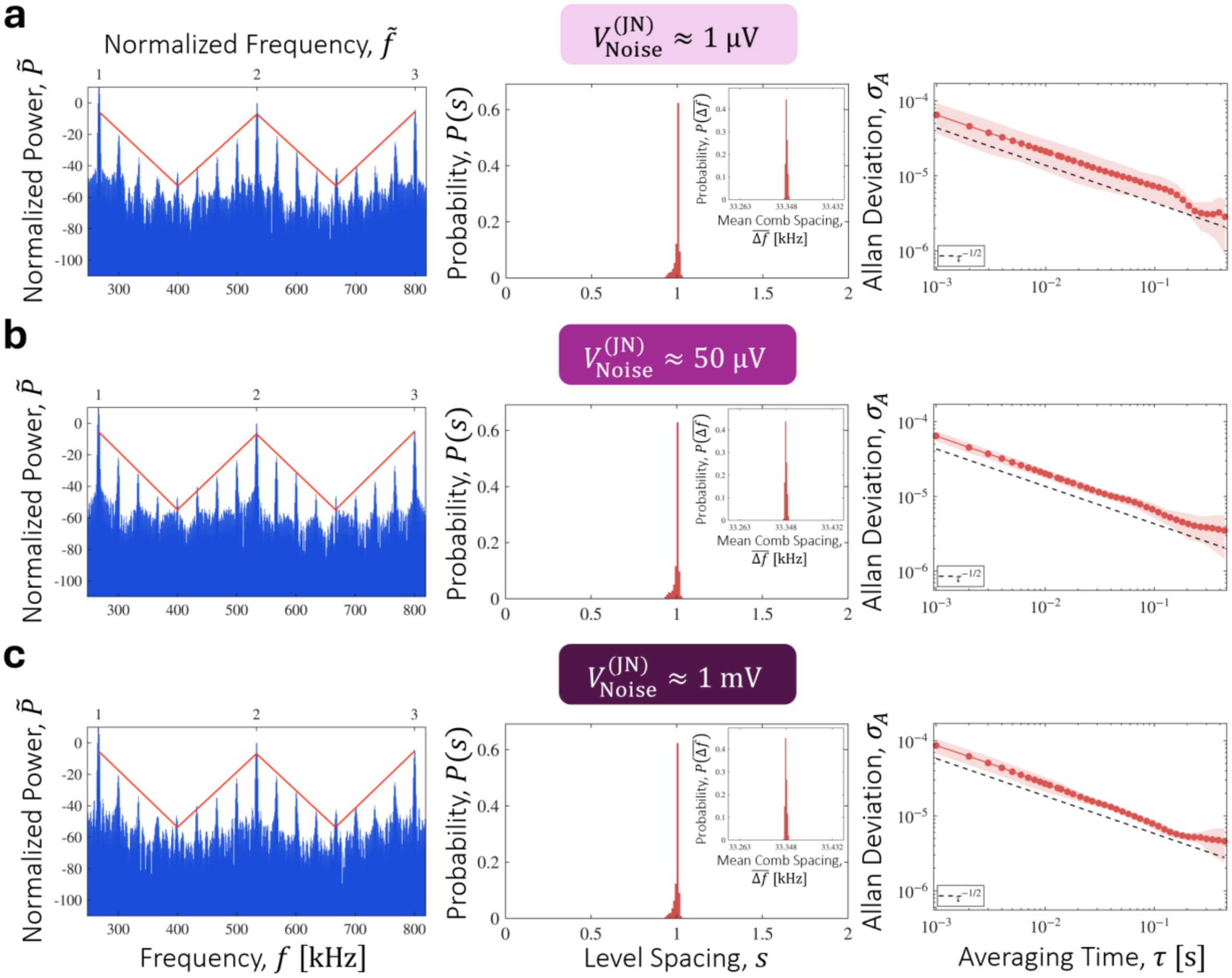

Figure S17. Noise analysis of the W-shaped envelope in the nonlinear $RLC$ tetramer. Left: Rows **a-c** corresponds to increasing effective noise temperatures of $300K, 10^5K$ and $10^7K$ that yield Johnson-Nyquist noise amplitudes of $V_{Noise}^{(JN)} \approx 1\ \mu V, 50\ \mu V$ and $1\ mV$, respectively. Left column: representative power spectra normalized to the second tallest spectral peak within the target window $\mathcal{W}_{opt}$ with $\tilde{P} = P/P_{2nd}$. The target envelope is shown in red. Middle column: level spacing distribution $P(s)$ of the detected comb spacings obtained from $N_{acq} = 5{,}000$ repeated acquisitions at the optimized parameter set $\boldsymbol{p}_{NGSPICE}$. Inset shows the corresponding distribution of the mean comb spacing $P(\overline{\Delta f})$ across repeated acquisitions $N_{acq}$. Right column: fractional Allan deviation $\sigma_A(\tau)$ of the mean comb spacing reported versus the averaging time $\tau$. It is calculated from the same acquisition ensemble $N_{acq}$, partitioned into $N_b = 5$ sequential measurement batches of $N_q^{(NGSPICE)} = 1{,}000$ acquisitions. The black dashed line indicates a $\tau^{-1/2}$ reference scaling and the shaded region indicate a $\pm 1$ standard deviation.

# Supplementary Note 12: NGSPICE – Dimer: Level Spacing and Noise Analysis

The noise analysis performed for the optimized comb states of the nonlinear $RLC$ tetramer in Supplementary Note 11 is repeated for the optimized comb states of the nonlinear $RLC$ dimer reported in Supplementary Note 6. The results are shown in Figs. S18–S20 for the exponential, flat and W-shaped spectral envelopes, respectively, with the identical panel structure as in Supplementary Note 11. Just as in the case of the nonlinear tetramer, increasing the effective noise strength raises the spectral background whilst the characteristic spectral envelopes remain identifiable. The level spacing distributions $P(s)$ remain predominantly concentrated around $s = 1$, with the RMS deviations of the normalized spacings from unity increasing from $\sigma_s = 1.37 \times 10^{-5}$ to $1.56 \times 10^{-4}$ and $\sigma_s = 6.56 \times 10^{-7}$ to $7.51 \times 10^{-3}$, for the exponential and flat envelopes, respectively. Similarly to the optimized comb states of the tetramer, the value of $\sigma_s$ remains approximately constant at $8.5 \times 10^{-2}$ for the W-shaped envelope.

The mean comb spacing distributions $P(\overline{\Delta f})$ remain centered at approximately $\overline{\Delta f} = 10.7 \text{ kHz}, 35.5 \text{ kHz}$ and $10.6 \text{ kHz}$, respectively for the exponential, flat and W-shaped envelopes. This agrees with the results shown in Supplementary Note 6 for the exponential and flat envelope. However, for the W-shaped envelope, the mean comb spacing shifts from $9.1 \text{ kHz}$ in the noiseless simulation to approximately $10.6 \text{ kHz}$ upon the incorporation of noise. One possible reason for this discrepancy is that the NGSPICE TRNOISE function which is used to incorporate Johnson-Nyquist noise introduced integration breakpoints that constrain the adaptive time-stepping of the solver that could influence the numerical evolution of this parameter configuration $\boldsymbol{p}_{\text{NGSPICE}}$ of the nonlinear $RLC$ dimer. Notably, this shifted mean comb spacing remains practically unchanged across increasing RMS noise amplitudes. Simultaneously, the W-shaped envelopes remain identifiable, and the peaks remain approximately equidistant as evidenced by the unimodular level spacings. No comparable shift is observed for the other optimized dimer or tetramer comb states. Thus, this shift is not indicative of an unstable comb state but rather a peculiarity of the numerical integration for a given point in parameter space. The corresponding standard deviations of the mean comb spacing distribution (inset of the middle columns of Fig. S18-S20) increase more substantially than the corresponding optimized tetramer comb states as $\sigma_{\overline{\Delta f}} = 0.022 \text{ Hz}$ to $3.874 \text{ Hz}$, $\sigma_{\overline{\Delta f}} = 0.001 \text{ Hz}$ to $9.894 \text{ Hz}$, and $\sigma_{\overline{\Delta f}} = 0.057 \text{ Hz}$ to $4.679 \text{ Hz}$, respectively between the smallest and largest RMS noise amplitude. Despite this, the optimized dimer comb states remain spectrally rigid.

The corresponding fractional Allan deviations $\sigma_A(\tau)$ increase in magnitude with increasing noise strength, whilst the fluctuations in the mean comb spacing continue to average down with increasing averaging intervals, broadly following the $\tau^{-1/2}$ reference scaling. Altogether, the optimized comb states of the nonlinear dimer, like those of the nonlinear tetramer, retain their characteristic spectral envelopes and predominantly near-equidistant frequency grids despite increasing fluctuations in their mean comb spacings.

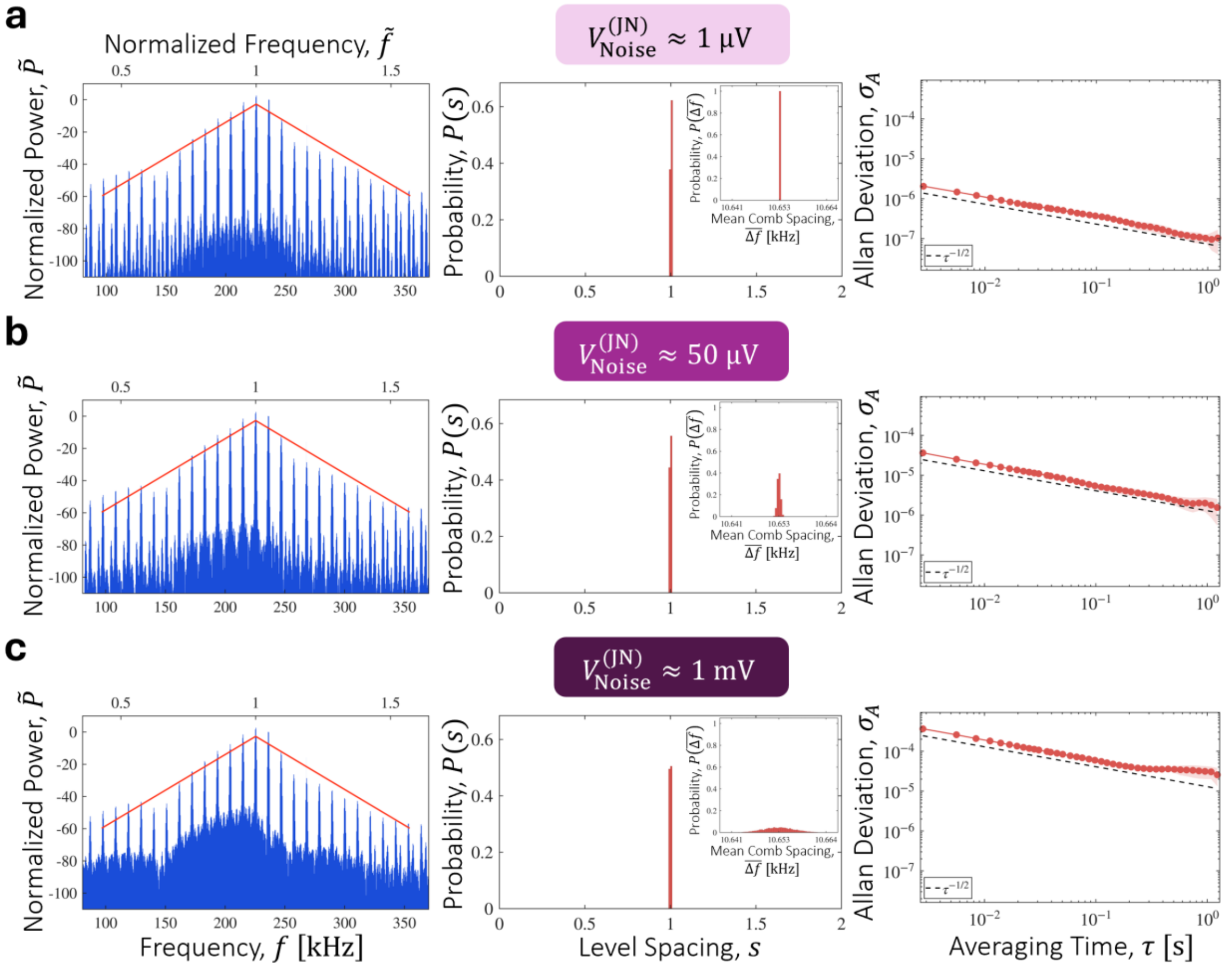

Figure S18. Noise analysis of the exponential envelope in the nonlinear $RLC$ dimer. Left: Rows **a-c** corresponds to increasing effective noise temperatures of $300K, 10^5K$ and $10^7K$ that yield Johnson-Nyquist noise amplitudes of $V_{Noise}^{(JN)} \approx 1\ \mu V, 50\ \mu V$ and $1\ mV$, respectively. Left column: representative power spectra normalized to the second tallest spectral peak within the target window $\mathcal{W}_{opt}$ with $\tilde{P} = P/P_{2nd}$. The target envelope is shown in red. Middle column: level spacing distribution $P(s)$ of the detected comb spacings obtained from $N_{acq} = 5{,}000$ repeated acquisitions at the optimized parameter set $\boldsymbol{p}_{NGSPICE}$. Inset shows the corresponding distribution of the mean comb spacing $P(\overline{\Delta f})$ across repeated acquisitions $N_{acq}$. Right column: fractional Allan deviation $\sigma_A(\tau)$ of the mean comb spacing reported versus the averaging time $\tau$. It is calculated from the same acquisition ensemble $N_{acq}$, partitioned into $N_b = 5$ sequential measurement batches of $N_q^{(NGSPICE)} = 1{,}000$ acquisitions. The black dashed line indicates a $\tau^{-1/2}$ reference scaling and the shaded region indicate a $\pm 1$ standard deviation.

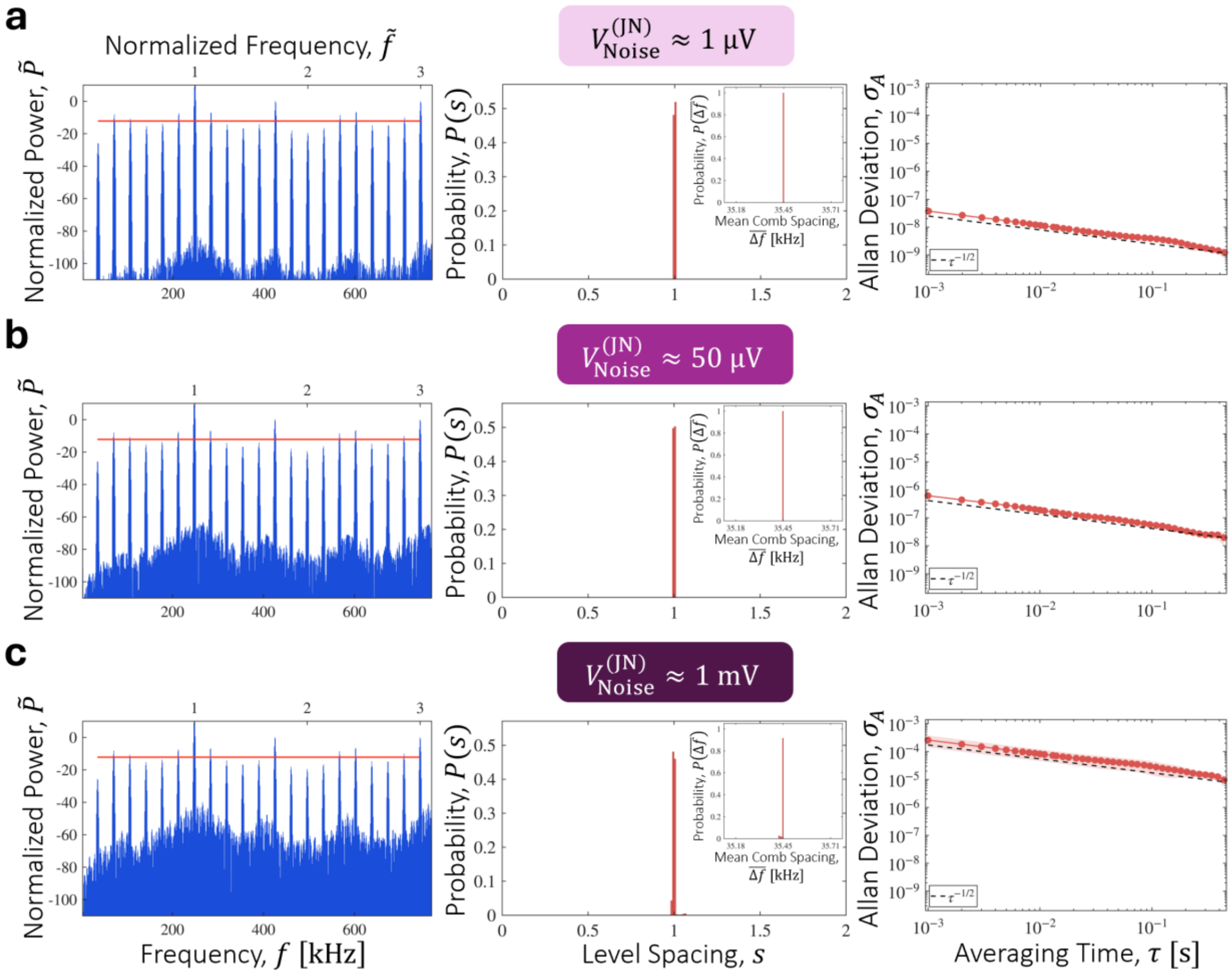

Figure S19. Noise analysis of the flat envelope in the nonlinear $RLC$ dimer. Left: Rows **a-c** corresponds to increasing effective noise temperatures of $300K, 10^5K$ and $10^7K$ that yield Johnson-Nyquist noise amplitudes of $V_{Noise}^{(JN)} \approx 1\ \mu V, 50\ \mu V$ and $1\ mV$, respectively. Left column: representative power spectra normalized to the second tallest spectral peak within the target window $\mathcal{W}_{opt}$ with $\tilde{P} = P/P_{2nd}$. The target envelope is shown in red. Middle column: level spacing distribution $P(s)$ of the detected comb spacings obtained from $N_{acq} = 5{,}000$ repeated acquisitions at the optimized parameter set $\boldsymbol{p}_{NGSPICE}$. Inset shows the corresponding distribution of the mean comb spacing $P(\overline{\Delta f})$ across repeated acquisitions $N_{acq}$. Right column: fractional Allan deviation $\sigma_A(\tau)$ of the mean comb spacing reported versus the averaging time $\tau$. It is calculated from the same acquisition ensemble $N_{acq}$, partitioned into $N_b = 5$ sequential measurement batches of $N_q^{(NGSPICE)} = 1{,}000$ acquisitions. The black dashed line indicates a $\tau^{-1/2}$ reference scaling and the shaded region indicate a $\pm 1$ standard deviation.

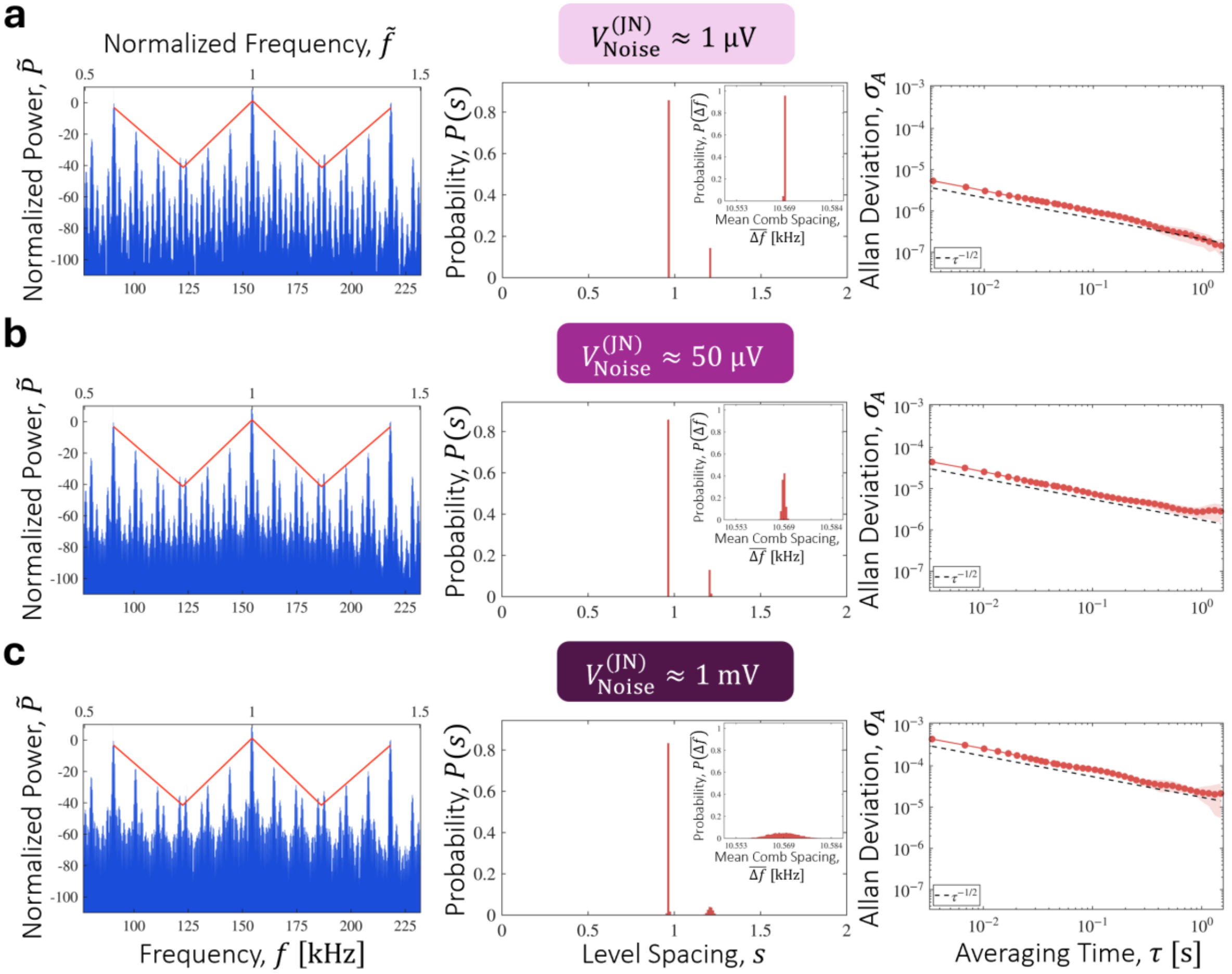

Figure S20. Noise analysis of the W-shaped envelope in the nonlinear $RLC$ dimer. Left: Rows **a-c** corresponds to increasing effective noise temperatures of $300K, 10^5K$ and $10^7K$ that yield Johnson-Nyquist noise amplitudes of $V_{Noise}^{(JN)} \approx 1\ \mu V, 50\ \mu V$ and $1\ mV$, respectively. Left column: representative power spectra normalized to the second tallest spectral peak within the target window $\mathcal{W}_{opt}$ with $\tilde{P} = P/P_{2nd}$. The target envelope is shown in red. Middle column: level spacing distribution $P(s)$ of the detected comb spacings obtained from $N_{acq} = 5{,}000$ repeated acquisitions at the optimized parameter set $\boldsymbol{p}_{NGSPICE}$. Inset shows the corresponding distribution of the mean comb spacing $P(\overline{\Delta f})$ across repeated acquisitions $N_{acq}$. Right column: fractional Allan deviation $\sigma_A(\tau)$ of the mean comb spacing reported versus the averaging time $\tau$. It is calculated from the same acquisition ensemble $N_{acq}$, partitioned into $N_b = 5$ sequential measurement batches of $N_q^{(NGSPICE)} = 1{,}000$ acquisitions. The black dashed line indicates a $\tau^{-1/2}$ reference scaling and the shaded region indicate a $\pm 1$ standard deviation.

# Supplementary Note 13: Time Domain Recurrence and Mutual Phase Coherence

## *Time Domain Recurrence*

Ascertaining the phase coherence of the optimized envelopes presented in Fig. 2 of the main text is essential in determining their utility as a frequency comb. To do so we analyze the recorded time domain voltages at the optimized parameters $\boldsymbol{p}_{\text{opt}}$. Firstly, the recorded voltage $\boldsymbol{V}(t; \boldsymbol{p}) = [V_1(t; \boldsymbol{p}), \dots V_N(t; \boldsymbol{p})]^T$ is utilized to identify a recurrent timescale $T$ that occurs globally within the physical platform such that $\boldsymbol{V}(t + T; \boldsymbol{p}) \approx \boldsymbol{V}(t; \boldsymbol{p})$. The main requirement of the recurrence time is that $T < T_{\text{total}}$ where $T_{\text{total}}$ is the length of the full voltage state. Due to the multi-nodal nature of the recorded voltage, we require all the nodes to return simultaneously to approximately the same state, rather than just the one node the optimized envelope is present in. To remove effects of one nodal voltage amplitude to dominate the multi-nodal recurrence measure between different nodes of the $RLC$ network, we calculate the mean $\mu_i = \frac{1}{N_{\text{pts}}} \sum_{n=1}^{N_{\text{pts}}} V_i(t_n)$ and the standard deviation $\sigma_i = \sqrt{\frac{1}{N_{\text{pts}}-1} \sum_{n=1}^{N_{\text{pts}}} [V_i(t_n) - \mu_i]^2}$ of the voltages present in each $RLC$ node $i$. Then we calculate a standardized voltage state of

$$\tilde{V}_i(t) = \frac{V_i(t) - \mu_i}{\sigma_i} \tag{S9}$$

that removes any possible offset and ensures that all oscillations and fluctuations in the voltages present across all $RLC$ nodes occur on the same statistical scale.

The recurrence measure can now search for candidate periods $T \in \mathcal{T}_{\text{rec}}$, for which all $RLC$ nodes return to the same state. It is important to note that this search requires no prior knowledge of the comb teeth spacing $\Delta f$ reported in Fig. 3(a) of the main text. $\tilde{\boldsymbol{V}}(t)$ is then partitioned into consecutive intervals of duration $T$ producing a set of folded voltage states $\tilde{\boldsymbol{V}}_k(t'; T)$ where $k = 1, \dots, K$ indexes the cycle number and $0 \leq t' < T$. If the candidate $T$ does indeed correspond to the true recurrent time of the signal, the waveform features at any given point $t'$ should overlap when comparing between cycles indexed by $k$. To quantify the degree of the overlap, we take the average over all cycles of $k$ with

$$\bar{\tilde{V}}_i(t'; T) = \frac{1}{K} \sum_{k=1}^{K} \tilde{V}_{i,k}(t'; T). \tag{S10}$$

If the waveform is recurrent at this period $T$, then during the averaging, then the values would reinforce leading to $\bar{\tilde{V}}_i(t'; T) \approx \tilde{V}_{i,k}(t; T)$ for every cycle $k$. The average, in a way, provides insight into the reproducible component of the waveform versus the deviations from it via $\tilde{V}_{i,k}(t'; T) = \bar{\tilde{V}}_i(t'; T) + \delta V_{i,k}(t'; T)$. In the ideal perfect overlapping case, $\delta V_{i,k}(t'; T) = 0$, but if they do not, then the differing values would diminish each other during averaging leading to $\delta V_{i,k}(t';T) \neq 0$. Thus, at every node and between cycles, the folded signal can be separated into the component that is reproduced cycle-to-cycle and then component that varies between them. To quantify the degree of overlap onto a single metric, we begin by taking the mean squared amplitude for all point of $t'_m$ for $m = 1,..,N_T$ within the candidate period $T$. Since the recurrence sought after is a global effect within the entire $RLC$ network, we add the corresponding contributions across all $N$ nodes and compute a global mean squared quantity with

$$E_{\text{sig}}^{(\text{ave})}(T) = \frac{1}{N_T}\sum_{m=1}^{N_T}\sum_{i=1}^{N}\bar{\tilde{V}}_i^2(t'_m;T) = \frac{1}{N_T}\sum_{m=1}^{N_T}\sum_{i=1}^{N}\left(\frac{1}{K}\sum_{k=1}^{K}\tilde{V}_{i,k}(t'_m;T)\right)^2. \tag{S11}$$

Here, $E_{\text{sig}}^{(\text{ave})}$ denotes the mean-squared signal that remains after the averaging – i.e., it is the square of the average of $K$ cycles for a given candidate period $T \in \mathcal{T}_{\text{rec}}$. Next, to find the differences due to the variation between cycles, we find the average of the mean-squared of the standardized signal over the same $K$ cycles. Doing so, we acquire

$$E_{\text{sig}}^{(\text{sq})}(T) = \frac{1}{K}\sum_{k=1}^{K}\frac{1}{N_T}\sum_{m=1}^{N_T}\sum_{i=1}^{N}\tilde{V}_{i,k}^2(t'_m;T). \tag{S12}$$

The primary difference between Eq. S11 and S12 is that given $\tilde{V}_{i,k}(t;T) = \bar{\tilde{V}}_i(t';T) + \delta V_{i,k}(t';T)$, and substituting it into Eq. S12, we recover

$$\begin{aligned} E_{\text{sig}}^{(\text{sq})}(T) = {} & \frac{1}{K}\sum_{k=1}^{K}\frac{1}{N_T}\sum_{m=1}^{N_T}\sum_{i=1}^{N}[\bar{\tilde{V}}_i^2(t'_m;T) + 2\,\bar{\tilde{V}}_i(t'_m;T)\delta V_{i,k}(t'_m;T) \\ & + \delta V_{i,k}^2(t'_m;T)]. \end{aligned} \tag{S13}$$

The cross term $2\bar{V}_{\boldsymbol{i}}(t'_m;T)\delta V_{i,k}(t'_m;T)$ vanishes by definition of Eq. S10. Expanding the term that is squared in Eq. S11

$$\frac{1}{K}\sum_{k=1}^{K}\tilde{V}_{i,k}(t'_m;T) = \frac{1}{K}\sum_{k=1}^{K}\bar{\tilde{V}}_i(t';T) + \delta V_{i,k}(t';T) = \frac{K}{K}\bar{\tilde{V}}_i(t';T) = \bar{\tilde{V}}_i(t';T) \tag{S14}$$

as the deviations average to zero. Therefore, we see from Eqs. S11 and S13 that

$$\begin{aligned} E_{\text{sig}}^{(\text{sq})}(T) &= E_{\text{sig}}^{(\text{ave})}(T) + \frac{1}{KN_T}\sum_{k=1}^{K}\sum_{m=1}^{N_T}\sum_{i=1}^{N}\delta V_{i,k}^2(t'_m;T) \\ &= E_{\text{sig}}^{(\text{ave})}(T) + E_{\text{sig}}^{(\text{var})}(T), \end{aligned} \tag{S15}$$

where the second term $E_{\text{sig}}^{(\text{var})}$ is precisely the mean-squared deviation, or the variance, between individual cycles in the total voltage record. Hence, a perfectly overlapping signal would have zero deviation. We thus define

$$\eta(T) = \frac{E_{\text{sig}}^{(\text{ave})}(T)}{E_{\text{sig}}^{(\text{sq})}(T)} = \frac{E_{\text{sig}}^{(\text{sq})}(T) - E_{\text{sig}}^{(\text{var})}(T)}{E_{\text{sig}}^{(\text{sq})}(T)} = 1 - \frac{E_{\text{sig}}^{(\text{var})}(T)}{E_{\text{sig}}^{(\text{sq})}(T)} \tag{S16}$$

as the single scalar signal reproducibility factor that quantifies how good the candidate $T \in \mathcal{T}_{\text{rec}}$ is in determining the exact time in which the measured voltage folds onto itself across all nodes of the $RLC$ network. Eq. S16 can also be rewritten in terms of the Euclidean norm by utilizing the fact that for $\widetilde{\boldsymbol{V}}_k(t;T) = \left[\tilde{V}_{1,k}(t;T), \ldots, \tilde{V}_{N,k}(t;T)\right]^T$ we can represent

$$\left\|\widetilde{\boldsymbol{V}}_k\right\|_2^2 = \sum_{i=1}^{N} \tilde{V}_{i,k}^2. \tag{S17}$$

Combining Eq. S17 with Eqs. S11 and S12, we can write the signal reproducibility factor $\eta$ as

$$\eta(T) = \frac{\langle \left\| \langle \widetilde{\boldsymbol{V}}_k(t';T) \rangle_k \right\|_2^2 \rangle_{t'}}{\langle \left\| \widetilde{\boldsymbol{V}}_k(t';T) \right\|_2^2 \rangle_{t',k}}. \tag{S18}$$

The candidate period that maximizes the reproducibility factor $\eta$ is identified as the limit cycle period $T_{LC} = \arg\max\limits_{T \in \mathcal{T}_{\text{rec}}} \eta(T)$, which, independently of the spectral spacing extraction, defines the limit cycle frequency $f_{LC} = 1/T_{LC}$.

### *Mutual Phase Coherence*

With the limit cycle frequency $f_{LC}$ known, the measured voltage $\boldsymbol{V}(t)$ is divided into successive recurrent cycles indexed by $k = 1, \ldots, K$, each of length $T_{LC}$. The goal is to identify whether the successive cycles of length $T_{LC}$ share mutual phase relationships that are reproducible through the whole recorded voltage $\boldsymbol{V}(t)$. From the numerical data in Fig. 1(d) and the experimental data in Fig. 2(a), we label the identified comb teeth as

$$f_j = f_c + j\Delta f \tag{S19}$$

where $f_c$ corresponds to the carrier frequency that is the most dominant peak in the spectrum and $j \in \mathbb{Z}$ represents the index of the comb teeth. $j = 0$ is set to the point in the spectrum occupied by the carrier frequency and a positive or negative $j$ value represents spectral components to the right and left of the carrier frequency, respectively. It is the phase relationships between the comb lattice sites that we wish to examine closely. The proceeding analysis is performed on the measured voltage at the optimized envelope’s $RLC$ node $i$ as is, without the concatenation of the recorded voltage for $N_{\text{stitch}}$ times, as described in Supplementary Note 4.

The complex Fourier transform naturally decomposes a signal $V_i(t)$ into its constituent frequency components by projecting $V_i(t)$ onto the complex oscillatory function $e^{-2\pi i f t}$ with

$$\mathcal{V}_i(f) = \mathcal{F}[V_i(t)] = \int_{-\infty}^{\infty} V_i(t) e^{-2\pi i f t} dt. \tag{S20}$$

Due to the complex nature of Eq. S20, $\mathcal{V}_i(f) = |\mathcal{V}_i(f)| e^{i\phi_i(f)}$ contains both the amplitude $|\mathcal{V}_i(f)|$ and phase information with $\phi_i(f) = \arg \mathcal{V}_i(f)$. However, Eq. S20 describes the Fourier transform across the entire voltage record of time $T_{\text{total}}$ and it will only provide one complex coefficient and phase per frequency component. Thus, we perform up to $K$ Fourier transforms corresponding to the intervals $\mathcal{I}_k = [(k-1)T_{LC}, kT_{LC}]$ where $k = 1, \ldots, K$. Consequently, the cycle-by-cycle Fourier transform for each unique frequency component $f_j$ is denoted by

$$C_{j,k}^{(i)} = \frac{1}{T_{LC}} \int_{(k-1)T_{LC}}^{kT_{LC}} V_i(t) e^{-2\pi i f_j t} dt = \left| C_{j,k}^{(i)} \right| e^{i\phi_{j,k}^{(i)}}. \tag{S21}$$

The phase of a specific comb tooth $j$ in each cycle $k$ is therefore extracted by $\phi_{j,k}^{(i)} = \arg C_{j,k}^{(i)}$. The phase of the carrier tooth $\phi_{j=0,k}^{(i)}$, is used as a reference point for all other comb teeth $j$. The phase difference relative to the carrier for the temporal signal from $RLC$ node $i$ in the cycle $k$ is thus defined as

$$\Delta\phi_{j,k}^{(0,i)} = \phi_{j,k}^{(i)} - \phi_{0,k}^{(i)} = \arg\left[ C_{j,k}^{(i)} C_{0,k}^{(i)*} \right]. \tag{S22}$$

The corresponding order parameter of the relative-to-carrier phase difference is quantified by

$$R_j^{(0,i)} = \left| \frac{1}{K} \sum_{k=1}^{K} e^{i\Delta\phi_{j,k}^{(0,i)}} \right|. \tag{S23}$$

While the values of $\Delta\phi_{j,k}^{(0,i)}$ can vary between $j$ values, a phase coherent signal would reproduce the same exact value between cycles $k$. If this occurs, then the direction of the unit phasor $e^{i\Delta\phi_{j,k}^{(0,i)}}$ would point in the same direction, reinforcing one another cycle-to-cycle. If the phases for all teeth are stable and reproducible, relative to the carrier, across all cycles $k$, the order parameter $R_j^{(0,i)}$ approaches unity, indicating phase organization. If $\Delta\phi_{j,1}^{(0,i)} = \Delta\phi_{j,2}^{(0,i)} = \cdots = \Delta\phi_{j,K_j}^{(0,i)}$ then the resultant length would be exactly unity as $R_j^{(0,i)} = \left| e^{i\Delta\phi_{j,k}^{(0,i)}} \right| = 1$. In the opposite case, if $\Delta\phi_{j,1}^{(0,i)} \neq \Delta\phi_{j,2}^{(0,i)} \neq \cdots \neq \Delta\phi_{j,K}^{(0,i)}$ and it were distributed in equal $K$ angles on the unit circle in the complex plane, then all of their phase contributions would cancel each other out leading to $R_j^{(0,i)} = 0$. Thus the order parameter would lie on $R_j^{(0,i)} \in [0,1]$ for a given comb tooth order $j$ and a $RLC$ node $i$. Next, we will define the order parameter $R_j^{(1,i)}$ for adjacent comb teeth. For neighboring comb teeth, we have the complex coefficients $C_{j,k}^{(i)}$ and $C_{j+1,k}^{(i)}$ within a given cycle. Their complex product is given by

$$C_{j+1,k}^{(i)} C_{j,k}^{(i)*} = \left| C_{j+1,k}^{(i)} \right| e^{i\phi_{j+1,k}^{(i)}} \left| C_{j,k}^{(i)} \right| e^{-i\phi_{j,k}^{(i)}} = \left| C_{j+1,k}^{(i)} \right| \left| C_{j,k}^{(i)} \right| e^{i\left(\phi_{j+1,k}^{(i)} - \phi_{j,k}^{(i)}\right)}. \tag{S24}$$

The argument of $C_{j+1,k}^{(i)} C_{j,k}^{(i)*}$ defines the adjacent comb teeth phase relationship

$$\Delta\phi_{j,k}^{(1,i)} = \phi_{j+1,k}^{(i)} - \phi_{j,k}^{(i)} = \arg\left[ C_{j+1,k}^{(i)} C_{j,k}^{(i)*} \right], \tag{S25}$$

where we index as the lower comb tooth order $j$ for the two comb teeth. The resulting order parameter is defined as

$$R_j^{(1,i)} = \left| \frac{1}{K} \sum_{k=1}^{K} e^{i\Delta\phi_{j,k}^{(1,i)}} \right|. \tag{S26}$$

However, this quantity $\Delta\phi_{j,k}^{(1,i)}$, also known as the first phase difference, is susceptible to a spectral phase that varies linearly to temporal shifts. This makes it sensitive to the exact temporal origin of the record. Following Eq. S19, should $V_i(t) \rightarrow V_i(t-\tau)$, then $\mathcal{V}_i(f) \rightarrow \mathcal{V}_i(f)e^{-2\pi i f\tau}$ which in turn affects $\phi_j \rightarrow \phi_j - 2\pi f_j\tau$. Consequently, $\Delta\phi_{j,k}^{(1,i)} \rightarrow \Delta\phi_{j,k}^{(1,i)} - 2\pi\left(f_{j+1} - f_j\right)\tau = \Delta\phi_{j,k}^{(1,i)} - 2\pi\Delta f\tau$. Whilst a common temporal shift across all cycles does not affect the magnitude of the corresponding order parameter $R_j^{(1,i)}$, variations in the temporal shifts between individual cycles can reduce its value. Thus, we consider the second phase difference in which we remove the linear dependence of the first phase difference on a temporal shift $\tau$ by comparing two adjacent comb teeth differences across three comb teeth. Thus, we utilize

$$\begin{aligned} \Delta\phi_{j,k}^{(1,i)} - \Delta\phi_{j-1,k}^{(1,i)} &= \left(\phi_{j+1,k}^{(i)} - \phi_{j,k}^{(i)}\right) - \left(\phi_{j,k}^{(i)} - \phi_{j-1,k}^{(i)}\right) \\ &= \phi_{j+1,k}^{(i)} - 2\phi_{j,k}^{(i)} + \phi_{j-1,k}^{(i)}. \end{aligned} \tag{S27}$$

Thus, for any equidistant comb lattice of Eq. (S19), any temporal shift affecting $\Delta\phi_{j,k}^{(1,i)}$ would be exactly cancelled out by the same shift occurring to $\Delta\phi_{j-1,k}^{(1,i)}$. Since the phase is a cyclic quantity defined up to $2\pi$, we define the time-invariant second phase difference as

$$\Delta\phi_{j,k}^{(2,i)} = \arg\left[ e^{i\left(\phi_{j+1,k}^{(i)} - 2\phi_{j,k}^{(i)} + \phi_{j-1,k}^{(i)}\right)} \right]. \tag{S28}$$

The corresponding order parameter is defined as

$$R_j^{(2,i)} = \left| \frac{1}{K} \sum_{k=1}^{K} e^{i\Delta\phi_{j,k}^{(2,i)}} \right|. \tag{S29}$$

Hence, $R_j^{(0,i)}, R_j^{(1,i)}$ and $R_j^{(2,i)}$ quantify the segment-to-segment reproducibility of the carrier referenced phase difference, the relative phase difference between adjacent teeth and the second phase difference, respectively. Each satisfies $R_j^{(p,i)} \in [0,1]$ for $p = 0,1,2$. For a contiguous frequency comb with a total number of $N_{\text{peak}}$ comb teeth, there will be $N_{\text{peak}}$ values of $R_j^{(0,i)}$, $N_{\text{peak}} - 1$ values of $R_j^{(1,i)}$, and $N_{\text{peak}} - 2$ values of $R_j^{(2,i)}$. Their corresponding median values are denoted by $\widetilde{R^{(0)}}, \widetilde{R^{(1)}}$ and $\widetilde{R^{(2)}}$, respectively.

## Supplementary Note 14: Experiment – Tetramer: Limit Cycle Frequency Comparison

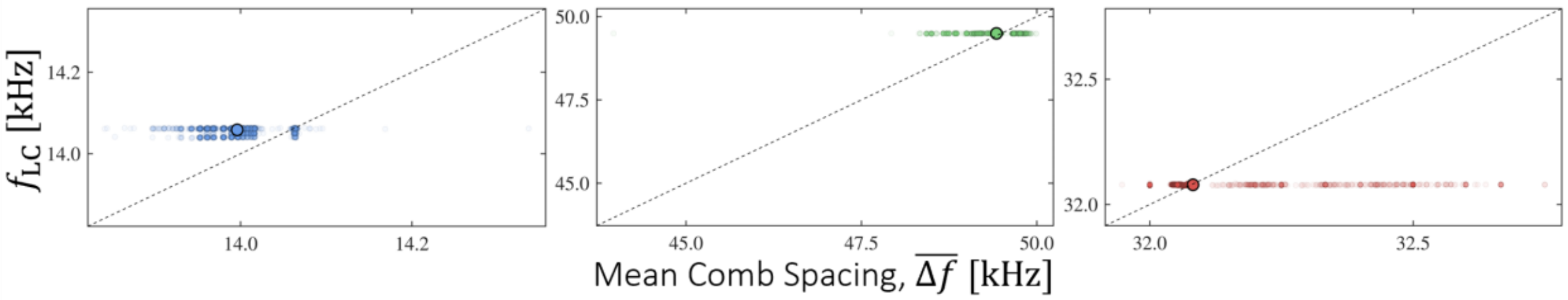

Figure S21. Limit cycle frequency extraction. The three columns correspond to exponential, flat, and W-shaped envelopes shown in Fig. 2, from left to right. The results for each envelope are acquired from the $RLC$ node $i = 3,2,1$ that are colored by blue, green and red, respectively. Comparison of the independently extracted limit cycle frequency $f_{LC}$ versus the mean spectral comb spacing $\overline{\Delta f}$ across the $N_{acq} = 5,000$ repeated acquisitions shown in Fig. 3(a). Light blue, green and red circles represent the individual extractions for a given acquisition $r$ and the large circle represents their ensemble mean. The dashed line indicates $f_{LC} = \overline{\Delta f}$.

Figure S21 compares the mean comb spacing $\overline{\Delta f^{(r)}}$ extracted from the $r$-th acquisition in $N_{\text{acq}}$ seen in Fig. 3(a) to the independently recovered limit cycle frequency $f_{LC}^{(r)} = 1/T_{LC}^{(r)}$, extracted via the recurrence of time-domain voltage signals (see Supplementary Note 13). Across all $N_{\text{acq}} = 5,000$ repeated acquisitions for each optimized experimental comb state, we find that the extracted limit cycle frequencies and the mean comb spacing $\overline{\Delta f}$ agree closely with each other. This agreement between the methods shown in Figure 3 and 4 of the main text indicates that the periodic nonlinear dynamics shown in Fig. 4 of the main text set the spectral lattice observed and characterized by Figs. 2 and 3, respectively.